\documentclass[11pt, a4paper, copyright, gdm]{google}

\usepackage[numbers, sort&compress, square]{natbib}

\usepackage{mathtools}
\usepackage{bm}
\usepackage{multirow}
\usepackage{array}
\usepackage{tikz}
\usepackage{enumitem}
\usepackage{amsmath}
\usepackage{microtype}
\usepackage{xurl}
\IfFileExists{bbm.sty}{\usepackage{bbm}}{\usepackage{amssymb}\let\mathbbm\mathbb}
\numberwithin{equation}{section}
\usetikzlibrary{arrows.meta, positioning, calc, fit, backgrounds}

\newcommand{\cA}{\mathcal{A}}
\newcommand{\cC}{\mathcal{C}}
\newcommand{\cD}{\mathcal{D}}
\newcommand{\cE}{\mathcal{E}}

\newcommand{\cJ}{\mathcal{J}}
\newcommand{\cK}{\mathcal{K}}
\newcommand{\cL}{\mathcal{L}}
\newcommand{\cM}{\mathcal{M}}
\newcommand{\cN}{\mathcal{N}}
\newcommand{\cO}{\mathcal{O}}

\newcommand{\cV}{\mathcal{V}}
\newcommand{\cW}{\mathcal{W}}

\newcommand{\PP}{\mathbbm{P}}
\newcommand{\CC}{\mathbbm{C}}
\newcommand{\RR}{\mathbbm{R}}
\newcommand{\ZZ}{\mathbbm{Z}}
\newcommand{\dd}{\mathrm{d}}
\newcommand{\ii}{\mathrm{i}}
\DeclareMathOperator{\rk}{rank}
\DeclareMathOperator{\Res}{Res}

\DeclareMathOperator{\im}{im}

\DeclareMathOperator{\diag}{diag}
\newcommand{\thead}[1]{\begin{tabular}{@{}c@{}}#1\end{tabular}}
\keywords{Heterotic String Theory, String Phenomenology, Calabi--Yau Manifolds, Yukawa Couplings, Fermion Masses, CKM Mixing, PMNS Mixing, Neutrino Masses}

\uselogo{gdm}

\title{A Top-Down Approach to Quark and Lepton Masses in Heterotic String Theory}

\correspondingauthor{Yuri Chervonyi (cyuri@google.com), Fabian Ruehle (ruehlef@google.com)}

\author[1,*]{Yuri Chervonyi}
\author[1,2,*]{Fabian Ruehle}

\affil[1]{Google DeepMind}
\affil[2]{Northeastern University}
\affil[*]{Equal contribution. Corresponding authors.\protect\\Work done at Google DeepMind.}

\newcommand{\valEssEval}{1.09 \times 10^{5}}
\newcommand{\valTanBeta}{27.56}

\newcommand{\valRmsNN}{0.195}

\newcommand{\valMasseyRevDiff}{2.6 \times 10^{-12}}
\newcommand{\valNuRuniv}{0.9620}
\newcommand{\valNuEtaTau}{0.0084}
\newcommand{\valNuChiSqA}{2.27}
\newcommand{\valNuChiSqAMean}{0.0019}
\newcommand{\valNuChiSqAGUT}{2.50}
\newcommand{\valNuChiSqB}{2.68}
\newcommand{\valNuChiSqBMean}{0.016}
\newcommand{\valNuChiSqAIO}{26.1}
\newcommand{\valNuChiSqAIOGUT}{149.5}
\newcommand{\valNuChiSqBIO}{256.7}
\newcommand{\valNuSigBIOFloor}{16}
\newcommand{\valNuSsqTwThBIO}{0.734}
\newcommand{\valNuSumA}{59.3}
\newcommand{\valNuSumAIO}{99.0}

\newcommand{\valNuSumBIO}{114.2}
\newcommand{\valNuMOneA}{0.46}
\newcommand{\valNuMTwoA}{8.66}
\newcommand{\valNuMThreeA}{50.13}
\newcommand{\valNuJpmnsA}{-0.0103}
\newcommand{\valNuDeltaA}{198}

\newcommand{\valNuLamA}{2.36 \times 10^{-3}}
\newcommand{\valNuLamMedA}{3.47 \times 10^{-2}}
\newcommand{\valNuLamCYHYM}{7.7 \times 10^{-6}}
\newcommand{\valNuChiSqCYHYM}{2{,}501}
\newcommand{\valNuEpsA}{1.28 \times 10^{-10}}
\newcommand{\valNuEpsB}{8.75 \times 10^{-10}}

\newcommand{\valNuRandNoPct}{92\%}
\newcommand{\valNuDropRange}{46{\times}\text{--}91{\times}}

\begin{abstract}
The quarks and leptons of the Standard Model span more than twelve orders of magnitude in mass, accompanied by hierarchical quark mixing, large leptonic mixing, and weak CP violation. We show that \emph{all} of these observables can arise in smooth heterotic Calabi--Yau compactifications within the weakly coupled supergravity regime, with direct computational control over the Yukawa couplings. Extending our earlier search~[\href{https://arxiv.org/abs/2611.21751}{arXiv:2611.21751}] to favorable complete intersection Calabi--Yau threefolds with up to seven K\"ahler moduli, we find a \emph{unique} smooth quotient admitting full-rank tree-level Yukawa matrices for all charged fermions. Combining exact algebraic integration of the superpotential couplings with neural network approximations of the Ricci-flat metric, Hermitian Yang--Mills bundle metrics, and harmonic forms, we obtain realistic hierarchies for all nine charged-fermion masses, the CKM matrix, and quark CP violation after two-loop running, while neutrinos remain massless at the renormalizable level as in the Standard Model. Quartic couplings with bundle moduli yield exact Dirac neutrino masses, the PMNS matrix, and leptonic CP violation. Combined with generic instanton prefactors, they also drive a natural seesaw mechanism producing normal-ordered meV neutrinos. In addition, a massive extra \emph{U(1)} symmetry enforces matter R-parity, forbidding dimension-four and suppressing dimension-five proton decay. Thus, forty years after the first heterotic Calabi--Yau compactifications, this provides the first quantitative, first-principles demonstration that the full fermion sector of the MSSM can be realized directly from string theory.
\end{abstract}

\begin{document}
\maketitle

\newpage
\begingroup
\setlength{\parskip}{0pt}
\hrule
\vspace{0.25em}
\tableofcontents
\vspace{1em}
\hrule
\endgroup
\newpage

\section{Introduction}
\label{sec:intro}

Whether string theory can reproduce the Standard Model of particle physics, including its fermion masses, quark and lepton mixing angles, and weak CP violation, has remained one of the main open problems in theoretical high-energy physics for four decades. The challenge is especially acute in the flavor sector: across the three generations of quarks and charged leptons, the measured masses span more than five orders of magnitude, from the electron at $511\text{ keV}$ to the top quark at $173\text{ GeV}$, while including the meV-scale neutrinos extends this span past twelve orders of magnitude. This is accompanied by hierarchical Cabibbo--Kobayashi--Maskawa (CKM) mixing, large Pontecorvo--Maki--Nakagawa--Sakata (PMNS) mixing, and weak CP violation~\cite{Jarlskog:1985ht,PDG:2024,Maki:1962mu,Pontecorvo:1967fh,Esteban:2024eli}. To derive these observables in ten-dimensional $E_8 \times E_8$ heterotic string theory compactified on a smooth Calabi--Yau (CY) threefold $\hat{X} = X/\Gamma$~\cite{candelas1985vacuum,green2012superstring}, one must compute the four-dimensional physical Yukawa couplings, which arise at tree level from overlap integrals of internal zero-mode wavefunctions~\cite{Strominger:1985ks,Candelas:1987rx}. They combine holomorphic superpotential couplings (which depend on the complex structure moduli $C$ and bundle moduli and can often be evaluated algebraically~\cite{Candelas:1987rx,Blesneag_2016,Blesneag_2017}) with the matter field K\"ahler metric. Computing the latter requires solving a coupled system of differential equations on $\hat{X}$: the Monge--Amp\`ere equation for the Ricci-flat CY metric $g_{\mathrm{CY}}$, the Donaldson--Uhlenbeck--Yau Hermitian Yang--Mills (HYM) equations~\cite{Donaldson:1985,Uhlenbeck:1986} for polystable bundle metrics, and the Laplace equations for bundle-valued harmonic $(0,1)$-forms~\cite{Douglas:2020hpv,anderson2021modulidependentcalabiyausu3structuremetrics,Jejjala:2020wcc,larfors2022numericalmetricscompleteintersection,Berglund:2022gvm,constantin2024computationquarkmassesstring,berglund2024precision,Lust:2026warped}.

In a companion paper~\cite{Chervonyi:2026yukawa1}, we studied tree-level quark mass hierarchies in heterotic line bundle models on free quotients $\hat{X} = X/\Gamma$ of complete intersection Calabi--Yau (CICY) threefolds~\cite{Candelas:1987kf,Braun:2010,Anderson:2011ns,Anderson:2012yf,Anderson:2013xka}. We found two mechanisms by which complex structure moduli can generate large hierarchies at the split locus $V = \bigoplus_{a=1}^5 L_a$: destructive interference in the holomorphic integrals entering the Yukawa couplings, which we called Mechanism~I, and suppression by localizing the K\"ahler metric onto factorized polynomial loci, which we called Mechanism~II. Scanning the upstairs $SU(5)$ database of~\cite{Anderson:2013xka} and the downstairs Standard Model database of~\cite{Anderson:2012yf} for CICYs with $h^{1,1}(X) \le 6$ showed that no known line bundle model can reproduce realistic Yukawa textures at tree level, including the most-studied tetra-quadric models~\cite{Buchbinder_2014,Blesneag_2016,constantin2024computationquarkmassesstring}. The reason is not that these mechanisms fail; in fact, Mechanism~II can be applied. However, none of the line bundle models have full-rank Yukawas at tree level. In~\cite{Chervonyi:2026yukawa1}, we identified a unique model on CICY~5273 which has at least a rank-three up-quark Yukawa matrix $Y^u$ at tree level, while its down-quark and lepton Yukawa matrices are rank one. Solving the coupled differential equations on this manifold and running the couplings at two loops reproduced realistic hierarchies for the four tree-level massive quarks $(t, c, u, b)$.

The obstruction to full-rank Yukawa couplings comes from the selection rules originating from $S(U(1)^5)$ line bundle charges: across all strictly chiral models in the $h^{1,1}(X) \le 6$ databases with $\rk Y^u = 3$, the down-quark and charged-lepton Yukawa matrices satisfy $\rk Y^d = \rk Y^e \le 1$~\cite{Chervonyi:2026yukawa1}. On CICY~5273 the strange and down quarks as well as the muon and electron therefore remained massless at the split line bundle locus. Recent work~\cite{Constantin:2024fn,Constantin:2025fn} addressed this by moving away from the split locus to build heterotic Froggatt--Nielsen models with postulated bundle-moduli VEVs and estimated bounds on the unknown matter field K\"ahler metrics. These models generate hierarchies from non-renormalizable couplings with multiple singlet insertions. Whether all nine charged-fermion masses, the full CKM matrix, and weak CP violation can arise simultaneously at tree level from renormalizable Yukawa couplings, calculated from explicit numerical CY metrics, bundle metrics, and harmonic forms on a smooth manifold, remained open.

In this paper, we answer this question by extending both our classification of CICY line bundle models and our numerical calculation. We first derive the $S(U(1)^5)$ selection rules for simultaneous full-rank Yukawa matrices $Y^u$, $Y^d$, $Y^e$ with minimal Higgs content. In terms of their $SU(5)$ GUT representations, requiring all three $\mathbf{10}$ families to couple to the same three Higgs pairs without extra $\mathbf{5} + \overline{\mathbf{5}}$ Higgs sectors forces all three $\overline{\mathbf{5}}$ families into a single shared line bundle $L_{12} = L_1 \otimes L_2$ with index $\chi(X, L_{12}) = -3|\Gamma|$, while the three $\mathbf{10}$ families sit in distinct bundles $L_3, L_4, L_5$. Scanning all $138$ free quotients of CICY threefolds with $h^{1,1}(X) \le 7$ (arising from $103$ covering manifolds)~\cite{Candelas:1987kf,Braun:2010,Constantin:2016xlj,Anderson:2017aux} over bounded line bundle charges\footnote{We perform a brute-force box scan where each line bundle charge is scanned over the range $[-5,5]$.} gives two main findings. First, no model in this class supports three triplet-free Higgs pairs at generic complex structure; all candidates require a cohomology jumping locus $\cJ_{\mathrm{Higgs}}$, where the number of Higgs pairs is increased. Second, requiring full tree-level rank across all charged sectors without mirror exotics singles out a unique smooth compactification up to ambient $\PP^1$ permutations: a freely acting $\ZZ_2$ quotient of CICY~2544 in $(\PP^1)^5 \times (\PP^2)^2$.

This line bundle model on CICY~2544 / $\ZZ_2$ also has several appealing phenomenological features:
\begin{itemize}[nosep]
  \item The down-type quark singlets $d^c_I$ and lepton doublets $L_I$ sit in opposite parity eigenspaces of the hypercharge Wilson line inside $L_{12}$. This lifts the tree-level $SU(5)$ equality between the down-quark and charged-lepton Yukawa matrices across all three generations, allowing Georgi--Jarlskog splittings~\cite{Georgi:1979df} without higher-dimensional Higgs representations.
  \item A Green--Schwarz anomalous $U(1)_\chi \subset S(U(1)^5)$ acquires a heavy St\"uckelberg mass while remaining an exact perturbative global symmetry. It induces a perturbative matter R-parity that forbids dimension-four baryon- and lepton-number violation and keeps all three neutrinos strictly massless at the renormalizable level, as expected in the pure Standard Model. Built-in right-handed neutrino singlets $(S_{41}, S_{51})$ then acquire rank-three quartic Dirac Yukawa couplings with the six bundle singlets $S_{32}$, while even-charge worldsheet instantons generate Majorana masses for a Type-I seesaw mechanism, as discussed in Sections~\ref{subsec:2544_rparity_proton} and~\ref{subsec:2544_neutrinos}.
  \item Charge conservation under $S(U(1)^5)$ forbids all same-generation dimension-five proton-decay operators at tree level, restricting leading contributions to the three-generation operator $\mathbf{10}_3 \mathbf{10}_4 \mathbf{10}_5 \overline{\mathbf{5}}_{12}$.
  \item Placing the quark doublets $Q_{3,4,5}$ in three distinct line bundles keeps their K\"ahler metric diagonal and aligns $Y^u$ and $Y^d$ to produce small CKM mixing angles, whereas placing all three lepton doublets $L_{1,2,3}$ in $L_{12}$ removes this Abelian alignment and naturally accommodates large PMNS mixing angles.
\end{itemize}

To generate CP violation and all flavor observables on CICY~2544 / $\ZZ_2$, we move the complex structure coefficients onto the complexified Higgs jumping locus $\cJ_{\mathrm{Higgs}}(\CC)$ and work along a slope-zero K\"ahler ray where worldsheet instanton corrections are small. We combine exact algebraic integration of the holomorphic cubic and quartic superpotential couplings with neural network approximations of the CY metric, HYM bundle metrics, and all $28$ harmonic $(0,1)$-forms ($18$ charged/Higgs modes and $10$ neutrino-sector singlets), and evolve $(Y^u, Y^d, Y^e, Y^\nu)$ at two loops to low energies.
\begin{quote}
  \textbf{Main result.} \emph{From a single smooth Calabi--Yau compactification (CICY~2544 / $\ZZ_2$), we compute the renormalizable Yukawa couplings exactly without assuming $\cO(1)$ prefactors, obtaining realistic hierarchies for all nine charged-fermion masses, the full CKM matrix, and the quark Jarlskog invariant $J_{\mathrm{CKM}}$, with neutrinos strictly massless at renormalizable level as in the Standard Model. Evaluating the quartic couplings with bundle moduli exactly yields normal-ordered Dirac neutrino masses, the PMNS matrix, and leptonic CP violation (requiring small singlet VEVs), while combining these exact Dirac couplings with generic $\cO(1)$ worldsheet-instanton Majorana masses realizes a Type-I seesaw at the Higgs-decoupling singlet scale.}
\end{quote}

Both the extended scan and the numerical benchmarks were developed using an interactive human--AI discovery loop~\cite{Chervonyi:2026lehmer} powered by internal versions of Gemini~\cite{geminiteam2023gemini,geminiteam2024gemini15,geminiteam2025gemini25}, including Gemini~4 Carbon~\cite{gemini4carbon2026} and Neon~\cite{gemini4neon2026} in Google Antigravity~\cite{antigravity2026}. As in~\cite{Chervonyi:2026lehmer,Chervonyi:2026yukawa1}, our setup combines fast algebraic integration and reference-metric optimization on $\cJ_{\mathrm{Higgs}}$ with global smoothness checks and multi-seed neural network training on Google Cloud.

The remainder of this paper is organized as follows. Section~\ref{sec:cicy_scan} derives the Yukawa rank bounds and presents the scan over favorable CICY quotients up to $h^{1,1}(X) = 7$. Section~\ref{sec:geometry} constructs the CICY~2544 / $\ZZ_2$ model, determines its slope-zero K\"ahler cone and gauge threshold corrections, analyzes Higgs decoupling, CP violation, R-parity, and proton stability, and discusses the Dirac and seesaw neutrino regimes. Section~\ref{sec:results} describes the numerical calculation and presents the renormalizable charged-fermion masses and CKM matrix, the exact quartic Dirac neutrino couplings and PMNS mixing, and the Type-I seesaw ensemble over generic $\cO(1)$ instanton Pfaffians. We conclude in Section~\ref{sec:conclusions}. Appendix~\ref{app:koszul} summarizes the Koszul cohomology, exact residue integration, and quartic Massey products, Appendix~\ref{app:benchmarks} collects the defining polynomials, benchmark data, singlet K\"ahler blocks, and RG running conventions, and Appendix~\ref{app:ml_setup} describes the neural network setup and training convergence across all $32$ networks per seed.

\section{Rank Bounds and CICY Scan}
\label{sec:cicy_scan}

In~\cite{Chervonyi:2026yukawa1}, we showed that obtaining a tree-level rank-three up-quark Yukawa matrix in line bundle models requires placing the three chiral $\mathbf{10}$ families in three distinct line bundles, keeping three up-type Higgs doublets massless (in all models at hand, this requires tuning a cohomology jumping locus $\cJ_{\mathrm{Higgs}}$), and breaking the $SU(5)$ GUT with a hypercharge Wilson line so that $Q_a$ and $u^c_a$ transform differently under $\Gamma$. Across the $h^{1,1}(X) \le 6$ databases~\cite{Anderson:2012yf,Anderson:2013xka}, these requirements singled out CICY~5273, Model~500, which has $\rk Y^u=3$ but $\rk Y^d = \rk Y^e = 1$. Here we extend this analysis to require full rank across all three charged sectors. We derive the $S(U(1)^5)$ bundle conditions in Section~\ref{subsec:rank_bounds}, scan all favorable CICY quotients with $h^{1,1}(X) \le 7$ and explain why the unique surviving model appears at $h^{1,1}(X) = 7$ in Section~\ref{subsec:scan_results}.

\subsection{Rank bounds}
\label{subsec:rank_bounds}

Consider a rank-five line bundle sum $V = \bigoplus_{a=1}^5 L_a$ with $c_1(V) = 0$ on $X$, descending to $\hat{X} = X/\Gamma$ for a freely acting finite group $\Gamma$ with a flat hypercharge Wilson line $\cW_Y$. Under $E_8 \to SU(5) \times S(U(1)^5)$, the chiral $\mathbf{10}_a = (Q, u^c, e^c)_a$ multiplets carry $S(U(1)^5)$ weight $e_a$ with $\sum_{a=1}^5 e_a = 0$. The $\overline{\mathbf{5}}_{pq} = (d^c, L)_{pq}$ matter fields and down-type Higgs multiplets $\overline{\mathbf{5}}^H_{de}$ carry weights $e_p + e_q$ and $e_d + e_e$, up-type Higgs multiplets $\mathbf{5}^H_{ab}$ carry weight $-e_a - e_b$, and bundle moduli singlets $S_{ab}$ carry weight $e_a - e_b$~\cite{Anderson:2011ns,Anderson:2012yf,Anderson:2013xka}.

As shown in~\cite{Chervonyi:2026yukawa1}, any split model with fewer than three distinct $\mathbf{10}$ line bundles or fewer than three light up-Higgs sectors has $\rk Y^u \le 2$ everywhere in moduli space. Without loss of generality, we place one chiral $\mathbf{10}$ family in each of $L_3, L_4, L_5$, fixing the chiral indices to
\begin{equation}
  \chi(X, L_a) = \big(0,\; 0,\; -|\Gamma|,\; -|\Gamma|,\; -|\Gamma|\big)\,, \qquad h^2(X, L_a) = 0\,,
  \label{eq:10_partition}
\end{equation}
and require the three up-type Higgs bundles $L_{H_{u,ab}} = L_a^* \otimes L_b^*$ for $ab \in \{34, 35, 45\}$ to support massless electroweak doublets $H_{u,34}, H_{u,35}, H_{u,45}$ along a jumping locus $\cJ_{\mathrm{Higgs}} \subset \cM_{\mathrm{CS}}(\hat{X})$ while projecting out all color triplets. To avoid the singular-value bound $m_t \le m_c + m_u$ of complex symmetric matrices with zeros on the diagonal, $\cW_Y$ must assign distinct $\Gamma$-representations to $Q_a$ and $(u^c_a, e^c_a)$.

By Serre duality on $X$, we have $H^1(X, L_d \otimes L_e) \cong H^2(X, L_d^* \otimes L_e^*)^*$. For any slope-zero Higgs bundle $L_{H_{u,ab}}$ with $\chi = 0$ and $h^0 = h^3 = 0$, Hirzebruch--Riemann--Roch and Serre duality on $\hat{X}$ give
\begin{equation}
  h^1(\hat{X}, L_{H_{u,ab}} \otimes \cW_Y) =
  h^2(\hat{X}, L_{H_{u,ab}} \otimes \cW_Y) =
  h^1(\hat{X}, L_{H_{d,ab}} \otimes \cW_Y^*)\,.
  \label{eq:lefschetz_higgs_trace}
\end{equation}
As a result, the three conjugate down-type Higgs bundles $L_{H_{d,de}} = L_d \otimes L_e$ for $de \in \{34, 35, 45\}$ automatically support massless doublets $H_{d,34}, H_{d,35}, H_{d,45}$ without color triplets along the same jumping locus $\cJ_{\mathrm{Higgs}}$.

Next consider the down-quark and charged-lepton couplings $\mathbf{10}_a\,\overline{\mathbf{5}}_{pq}\,\overline{\mathbf{5}}^H_{de}$, which carry total $S(U(1)^5)$ weight $e_a + (e_p + e_q) + (e_d + e_e)$. Since $\sum_{c=1}^5 e_c = 0$ is the unique linear relation among the five weights, gauge invariance holds if and only if all five indices are distinct:
\begin{equation}
  \{a, p, q, d, e\} = \{1, 2, 3, 4, 5\}\,.
  \label{eq:down_selection_rule}
\end{equation}
We require minimal Higgs content, meaning that $(H_{d,34}, H_{d,35}, H_{d,45})$ are the only massless down-type Higgs sectors in $\Lambda^2 V$, without additional vector-like $\mathbf{5} + \overline{\mathbf{5}}$ pairs. Then $a \in \{3, 4, 5\}$ and $de \in \{34, 35, 45\}$ must exhaust $\{3, 4, 5\}$ in every allowed coupling: $a = 3$ pairs with $H_{d,45}$, $a = 4$ with $H_{d,35}$, and $a = 5$ with $H_{d,34}$. In all three channels, Eq.~\eqref{eq:down_selection_rule} forces $\{p, q\} = \{1, 2\}$. Any $\overline{\mathbf{5}}$ family in another bundle $L_p \otimes L_q$ decouples from the light Higgs doublets and reduces $\rk Y^d$ and $\rk Y^e$ below three. Full rank across all three sectors with minimal Higgs content therefore fixes the $\Lambda^2 V$ chiral indices to
\begin{equation}
  \chi(X, L_1 \otimes L_2) = -3|\Gamma|\,, \qquad
  \chi(X, L_p \otimes L_q) = 0 \quad \text{for all } \{p, q\} \neq \{1, 2\}\,.
  \label{eq:5bar_partition}
\end{equation}

Labeling the three $\overline{\mathbf{5}}$ generations $(d^c_I, L_I)$ in $L_{12} := L_1 \otimes L_2$ by $I \in \{1, 2, 3\}$ and projecting onto the light down-type Higgs doublet\footnote{Two heavy Higgs combinations can be decoupled, see Section~\ref{subsec:2544_higgs}.} in the canonically normalized basis via $\hat{H}_{d,de} = \hat{v}^d_{de}\,\hat{H}_d$ with unit vector $\hat{v}^d = (\hat{v}^d_{45}, \hat{v}^d_{35}, \hat{v}^d_{34})$, each $H_{d,de}$ populates one full row of $Y^d$ and one full column of $Y^e$:
\begin{equation}
  Y^d \sim \begin{pmatrix}
    \hat{v}^d_{45} Y^d_{3,1} & \hat{v}^d_{45} Y^d_{3,2} & \hat{v}^d_{45} Y^d_{3,3} \\
    \hat{v}^d_{35} Y^d_{4,1} & \hat{v}^d_{35} Y^d_{4,2} & \hat{v}^d_{35} Y^d_{4,3} \\
    \hat{v}^d_{34} Y^d_{5,1} & \hat{v}^d_{34} Y^d_{5,2} & \hat{v}^d_{34} Y^d_{5,3}
  \end{pmatrix}\,, \qquad
  Y^e \sim \begin{pmatrix}
    \hat{v}^d_{45} Y^e_{1,3} & \hat{v}^d_{35} Y^e_{1,4} & \hat{v}^d_{34} Y^e_{1,5} \\
    \hat{v}^d_{45} Y^e_{2,3} & \hat{v}^d_{35} Y^e_{2,4} & \hat{v}^d_{34} Y^e_{2,5} \\
    \hat{v}^d_{45} Y^e_{3,3} & \hat{v}^d_{35} Y^e_{3,4} & \hat{v}^d_{34} Y^e_{3,5}
  \end{pmatrix}\,.
  \label{eq:yd_ye_textures}
\end{equation}
These matrices generically have rank three whenever all three components of $\hat{v}^d$ are non-zero. Moreover, for $|\Gamma| = 2$ with hypercharge Wilson line $\cW_Y = \diag(+1, +1, +1, -1, -1)$ in the fundamental of $SU(5)$, the $\ZZ_2$-even down quarks $d^c_I \in H^1_+(X, L_{12})$ and $\ZZ_2$-odd lepton doublets $L_I \in H^1_-(X, L_{12})$ sit in orthogonal parity eigenspaces $H^1_\pm(X, L_{12})$. Consequently, $Y^d$ and $Y^e$ are governed by independent cohomology classes and wavefunctions, removing tree-level $SU(5)$ GUT mass relations across all three generations.

\subsection{CICY scan}
\label{subsec:scan_results}

\begin{table}[t]
\centering
\scriptsize
\renewcommand{\arraystretch}{1.14}
\setlength{\tabcolsep}{0pt}
\begin{tabular*}{\textwidth}{@{\extracolsep{\fill}}lcccc@{}}
\toprule
Selection criterion & \thead{$\PP^n$-favorable\\$h^{1,1} \le 6$~\cite{Candelas:1987kf,Anderson:2013xka}} & \thead{$dP_n$-favorable \\$h^{1,1} \in \{5,6\}$~\cite{Anderson:2017aux}} & \thead{All favorable\\$h^{1,1} = 7$~\cite{Anderson:2017aux}} & \thead{Total\\($h^{1,1} \le 7$)} \\
\midrule
Irreducible $SU(3)$ CICYs ($138$ quotients)~\cite{Braun:2010,Constantin:2016xlj} & $67$ & $16$ & $20$ & $103$ \\
Stage 1: poly-stable $(0,0,1,1,1)$, $\chi(L_{12}) = -3|\Gamma|$, & \multirow{2}{*}{$8$} & \multirow{2}{*}{$4$} & \multirow{2}{*}{$22$} & \multirow{2}{*}{$34$} \\
\quad $E_1$ $3$-Higgs \& ambient degree selection & & & & \\
Individually $\Gamma$-equivariant ($g L_a \cong L_a$) & $1$ & $4$ & $22$ & $27$ \\
Stage 2: Koszul $E_2$ free of $\overline{\mathbf{10}}$ / $\mathbf{5}+\overline{\mathbf{5}}$ mirrors & $0$ & $0$ & $6 + 4^*$ & $10$ \\
Stage 3: Color-triplet projection ($h^1_{T_u}(L_{H_{u,ab}}) = 0$) & $0$ & $0$ & $4^*$ & $4^*$ \\
\midrule
Unique smooth models modulo $\PP^1$ permutations & $0$ & $0$ & $1$ & $1$ \\
\bottomrule
\end{tabular*}
\caption{Scan results for full-Yukawa-rank line bundle models on favorable CICY quotients with $h^{1,1}(X) \le 7$ and $|q_a^r| \le 5$. Asterisks denote the four equivalent embeddings on CICY~$2544 / \ZZ_2$.}
\label{tab:cicy_scan_census}
\end{table}

Using Eqs.~\eqref{eq:10_partition} and~\eqref{eq:5bar_partition}, we scanned all irreducible $SU(3)$-holonomy CICY threefolds admitting favorable embeddings~\cite{Candelas:1987kf,Anderson:2017aux} and freely acting symmetries $\Gamma$~\cite{Braun:2010,Constantin:2016xlj} up to $h^{1,1}(X) = 7$. This leaves $103$ threefolds and $138$ free quotients, grouped into the three columns of Table~\ref{tab:cicy_scan_census}: the $67$ standard favorable CICYs with $h^{1,1}(X) \le 6$~\cite{Candelas:1987kf,Anderson:2013xka}, the $16$ threefolds at $h^{1,1}(X) \in \{5, 6\}$ rendered favorable via $dP_3$ splittings~\cite{Anderson:2017aux} with their exact enlarged K\"ahler and Mori cones, and all $20$ favorable threefolds at $h^{1,1}(X) = 7$, which include positive-orthant K\"ahler cones such as CICY~2544, enlarged $dP_3$ cones, and the $dP_5$-fibered CICY~5449. Throughout the scan we impose five conditions:
\begin{enumerate}[label=(\roman*)]
  \item favorable embeddings in products of projective spaces $\cA = \prod_{r=1}^{h^{1,1}(X)} \PP^{n_r}$~\cite{Candelas:1987kf,Anderson:2017aux};
  \item strictly chiral matter spectra with $\chi(X, L_a) \le 0$ and $\chi(X, L_p \otimes L_q) \le 0$, free of generic $\overline{\mathbf{10}}$ or $\mathbf{5} + \overline{\mathbf{5}}$ vector-like exotics;
  \item minimal Higgs content~\eqref{eq:5bar_partition}, with no extra $\Lambda^2 V$ Higgs sectors;
  \item individually $\Gamma$-equivariant summands, $g L_a \cong L_a$ for all $g \in \Gamma$, so that $V$ descends to a line bundle sum on $\hat{X}$;
  \item bounded integer charges $|q_a^r| \le 5$, extended to $|q_a^r| \le 6$ on the re-embedded $dP_3$ cones where all solutions already satisfy $|q_a^r| \le 4$.
\end{enumerate}

Before imposing Eq.~\eqref{eq:5bar_partition}, we tested whether any three-Higgs $(0, 0, 1, 1, 1)$ model supports three triplet-free Higgs pairs at generic complex structure. At $h^{1,1}(X) = 7$, more than $2 \times 10^4$ poly-stable, anomaly-free bundles pass the $E_1$ three-Higgs filter, and $180$ keep $h^1(X, L_{H_{u,ab}}) \ge 1$ on all three Higgs bundles at the $E_2$ page for generic complex structure. Computing their $\Gamma$-equivariant cohomology shows that none is free of massless color triplets. By Eq.~\eqref{eq:lefschetz_higgs_trace}, getting a single massless doublet pair without color triplets on $X/\ZZ_2$ at generic moduli requires a one-dimensional pure eigenmode $h^\bullet(X, L_{H_{u,ab}}) = (0, 1_\epsilon, 1_\epsilon, 0)$ with $\epsilon \in \{\pm 1\}$. On $dP_3$-fibered CICYs, (linear combinations of) divisors on a single $dP_3$ base can furnish at most two such one-dimensional pairs; enforcing $h^1 \ge 1$ on the third Higgs bundle then yields a cohomology space of dimension $h^1 \ge 2$ (for example as $H^0(\PP^1, \cO(2)) \cong \CC^3$), which splits into both $\ZZ_2$-even and $\ZZ_2$-odd modes and therefore retains massless color triplets under any hypercharge Wilson line. Simultaneous masslessness of three triplet-free Higgs pairs therefore requires a cohomology jumping locus $\cJ_{\mathrm{Higgs}}$ everywhere up to $h^{1,1}(X) = 7$.

Imposing Eq.~\eqref{eq:5bar_partition} and allowing jumping loci in higher differentials $d_r$ ($r \ge 2$) of the Koszul spectral sequence $(E_r^{-p,q}, d_r)$ reviewed in Appendix~\ref{app:koszul}, we apply three sequential filters summarized in Table~\ref{tab:cicy_scan_census}:
\begin{enumerate}[label=(\roman*)]
  \item \emph{Topological and $E_1$ selection.} We require common zero-slope poly-stability in the K\"ahler cone, anomaly cancellation $c_2(V) \le c_2(TX)$ in the dual Mori cone, chiral indices~\eqref{eq:10_partition} and~\eqref{eq:5bar_partition}, non-zero $E_1$ support in total degree $1$ for all three Higgs bundles, and ambient degree saturation across all Yukawa couplings~\cite{Chervonyi:2026yukawa1} to obtain non-vanishing, moduli-dependent Yukawa couplings. These topological and $E_1$ conditions capture every candidate on any jumping locus, leaving $34$ models, or $27$ after requiring bundle equivariance $g L_a \cong L_a$.
  \item \emph{Generic $E_2$ mirrors and absent Higgs modes.} Evaluating $d_1 : E_1^{-p,q} \to E_1^{-p+1,q}$ at generic complex structure $C$ rules out all five equivariant candidates at $h^{1,1}(X) \le 6$: one model on CICY~7487 / $\ZZ_2 \times \ZZ_2$ has $\mathbf{10} + \overline{\mathbf{10}}$ exotics coming from $L_2$ and color triplets, and four models on CICY~7731 / $\ZZ_2$ lack a Higgs $E_2$ zero mode because that bundle restricts to $\cO_{dP_3}(E_2 - E_3)$, on which $d_1$ is an isomorphism for every smooth $dP_3$. At $h^{1,1}(X) = 7$, $12$ candidates on CICY~5248 / $\ZZ_2$ fail due to generic, vector-like $\mathbf{10} + \overline{\mathbf{10}}$ and $\mathbf{5} + \overline{\mathbf{5}}$ exotics, which leaves ten models: six on CICY~6173 / $\ZZ_2$ and four on CICY~2544 / $\ZZ_2$.
  \item \emph{Color-triplet projection.} Requiring absence of color triplets $T_u$, $h^1_{T_u}(L_{H_{u,ab}}) = 0$, removes all six models on CICY~6173 / $\ZZ_2$, where $E_\infty(L_{H_{u,35}}) = E_2(L_{H_{u,35}})$ has dimensions $(h^1_+, h^1_-) = (1, 2)$ everywhere in moduli space, and hence each model retains at least one massless color-triplet pair under either $\ZZ_2$-equivariant lift of $L_{H_{u,35}}$. Only the four models on CICY~2544 / $\ZZ_2$ survive. All four satisfy $|q_a^r| \le 2$ and are related by ambient $\PP^1$ permutations, yielding a single smooth physical compactification.
\end{enumerate}

The unique surviving geometry, CICY~2544 in the favorable representation of~\cite{Anderson:2017aux}, is a codimension $K = 6$ complete intersection in $\cA = (\PP^1)^5 \times (\PP^2)^2$ quotiented by a freely acting $\ZZ_2$ symmetry. Comparing it with CICY~5273 in $(\PP^1)^4 \times (\PP^2)^2$ shows why $\rk Y^d = \rk Y^e = 3$ opens at $h^{1,1}(X) = 7$. Moving from four to five ambient $\PP^1$ factors while keeping the swapped $\PP^2_6 \times \PP^2_7$ factors provides enough independent line bundle integers to balance the positive $\PP^1$ degrees of $(L_1, L_2)$ against the negative degrees of $(L_3, L_4, L_5)$. This satisfies $\chi(X, L_{12}) = -6$, $\chi(X, L_p \otimes L_q) = 0$ for all other pairs, $c_2(V) \le c_2(TX)$, and common zero slope without generic vector-like exotics, while keeping all five line bundles individually $\ZZ_2$-equivariant so that both hierarchy mechanisms of~\cite{Chervonyi:2026yukawa1} can be applied across all three charged sectors.
\section{The CICY 2544 Model}
\label{sec:geometry}

We now construct the heterotic line bundle model on CICY~2544 / $\ZZ_2$, find its slope-zero K\"ahler cone, evaluate the ten-dimensional heterotic and eleven-dimensional Ho\v{r}ava--Witten gauge thresholds, and analyze Higgs decoupling, CP violation, $U(1)_\chi$ matter R-parity, neutrino masses, and proton stability. Details of the Koszul spectral sequence and exact residue integration are collected in Appendix~\ref{app:koszul}, while the defining polynomials, benchmark coefficients, and RG running conventions appear in Appendix~\ref{app:benchmarks}.

\subsection{Geometry and spectrum}
\label{subsec:2544_geometry}

The covering threefold $X \subset \cA = \PP^1_1 \times \PP^1_2 \times \PP^1_3 \times \PP^1_4 \times \PP^1_5 \times \PP^2_6 \times \PP^2_7$ is defined as the zero locus of six homogeneous polynomials $P_1 = \dots = P_6 = 0$ with configuration matrix
\begin{equation}
  [X] = \left[\begin{array}{c|cccccc}
    \PP^1_1 & 1 & 1 & 0 & 0 & 0 & 0 \\
    \PP^1_2 & 0 & 0 & 1 & 0 & 1 & 0 \\
    \PP^1_3 & 0 & 0 & 1 & 0 & 1 & 0 \\
    \PP^1_4 & 0 & 0 & 0 & 1 & 0 & 1 \\
    \PP^1_5 & 0 & 0 & 0 & 1 & 0 & 1 \\
    \PP^2_6 & 1 & 0 & 1 & 0 & 0 & 1 \\
    \PP^2_7 & 0 & 1 & 0 & 1 & 1 & 0
  \end{array}\right]^{7,23}_{-32}\,.
  \label{eq:cicy2544_config}
\end{equation}
It has Hodge numbers $(h^{1,1}(X), h^{2,1}(X)) = (7, 23)$, Euler number $\chi(X) = -32$, and second Chern class $c_2(TX) = (24, 24, 24, 24, 24, 36, 36)$. In homogeneous coordinates $x_r = [x_{r,0} : x_{r,1}] \in \PP^1_r$ for $r = 1, \dots, 5$ and $z_s = [z_{s,0} : z_{s,1} : z_{s,2}] \in \PP^2_s$ for $s = 6, 7$, the freely acting $\ZZ_2$ generator acts as~\cite{Braun:2010,Constantin:2016xlj}
\begin{equation}
  g_{\mathrm{free}} : \quad x_r \mapsto [-x_{r,0} : x_{r,1}] \;\; (r = 1, \dots, 5)\,, \qquad z_6 \leftrightarrow z_7\,.
  \label{eq:g_free_2544}
\end{equation}
This pairs the defining polynomials via $P_2 = g_{\mathrm{free}}(P_1)$, $P_5 = g_{\mathrm{free}}(P_3)$, and $P_6 = g_{\mathrm{free}}(P_4)$. The six polynomials depend on $30$ complex coefficients $\{C_1, \dots, C_{30}\}$ written out in Appendix~\ref{app:benchmarks}. Modulo coordinate transformations commuting with~\eqref{eq:g_free_2544} and overall rescalings of the three polynomial pairs, these coefficients parameterize the $h^{2,1}(\hat{X}) = 14$ complex structure moduli of $\hat{X} = X/\ZZ_2$.

In the ambient space $\cA$, the fixed-point locus $\mathrm{Fix}(g_{\mathrm{free}})$ consists of $32$ copies of $\PP^2_{\mathrm{diag}} = \{z_6 = z_7\}$ at $x_r \in \{[1:0], [0:1]\}$. Whenever $X$ misses these $32$ loci, which reduces to $32$ non-vanishing $3 \times 3$ determinants, the quotient $\hat{X} = X/\ZZ_2$ is smooth with
\begin{equation}
  h^{1,1}(\hat{X}) = 6\,, \qquad h^{2,1}(\hat{X}) = 14\,, \qquad \chi(\hat{X}) = -16\,.
\end{equation}
Under~\eqref{eq:g_free_2544}, the five $\PP^1$ reflections flip the sign of the ambient volume form $\mu_{\cA}$, and the three polynomial pair transpositions flip the sign of $\dd P_1 \wedge \dots \wedge \dd P_6$. By the Poincar\'e residue formula 
\begin{equation}
\Omega = \Res_X(\mu_{\cA} / (P_1 \cdots P_6))\,,
\end{equation}
we find $g_{\mathrm{free}}\Omega = +\Omega$, confirming $SU(3)$ holonomy and $\cN = 1$ supersymmetry in four dimensions.

\begin{table}[t]
\centering
\scriptsize
\renewcommand{\arraystretch}{1.14}
\setlength{\tabcolsep}{0pt}
\begin{tabular*}{\textwidth}{@{\extracolsep{\fill}}llccccc@{}}
\toprule
Sector & Bundle & Multidegree $q$ & \thead{Generic $h^\bullet(X)$\\$(h^0, h^1_\pm, h^2_\pm, h^3)$} & \thead{On $\cJ_{\mathrm{Higgs}}$\\$(h^0, h^1_\pm, h^2_\pm, h^3)$} & Origin & \thead{Downstairs $\hat{X}$\\(on $\cJ_{\mathrm{Higgs}}$)} \\
\midrule
$\mathbf{10}_1$ & $L_1$ & $(0, 1, 1, 1, 0, -1, -1)$ & $(0, 0, 0, 0)$ & $(0, 0, 0, 0)$ & $E_1 = 0$ & $0$ \\
$\mathbf{10}_2$ & $L_2$ & $(1, 1, 1, 2, 1, -2, -2)$ & $(0, 0, 0, 0)$ & $(0, 0, 0, 0)$ & $E_2 = 0$ & $0$ \\
$\mathbf{10}_3$ & $L_3$ & $(-1, 0, 0, -1, -1, 1, 1)$ & $(0, 1_+ \!\oplus\! 1_-, 0, 0)$ & $(0, 1_+ \!\oplus\! 1_-, 0, 0)$ & $E_1^{-2,3}$ & $Q_3(-),\; u^c_3, e^c_3(+)$ \\
$\mathbf{10}_4$ & $L_4$ & $(0, -2, 0, -1, 0, 1, 1)$ & $(0, 1_+ \!\oplus\! 1_-, 0, 0)$ & $(0, 1_+ \!\oplus\! 1_-, 0, 0)$ & $E_1^{-2,3}$ & $Q_4(-),\; u^c_4, e^c_4(+)$ \\
$\mathbf{10}_5$ & $L_5$ & $(0, 0, -2, -1, 0, 1, 1)$ & $(0, 1_+ \!\oplus\! 1_-, 0, 0)$ & $(0, 1_+ \!\oplus\! 1_-, 0, 0)$ & $E_1^{-2,3}$ & $Q_5(-),\; u^c_5, e^c_5(+)$ \\
\midrule
$\overline{\mathbf{5}}_{12}$ & $L_{12}$ & $(1, 2, 2, 3, 1, -3, -3)$ & $(0, 3_+ \!\oplus\! 3_-, 0, 0)$ & $(0, 3_+ \!\oplus\! 3_-, 0, 0)$ & $E_2^{-3,4}$ & $3\, d^c(+),\; 3\, L(-)$ \\
$\overline{\mathbf{5}}_{sm}$ & $L_s \otimes L_m$ ($6\times$) & $s \!\in\! \{1,2\},\, m \!\in\! \{3,4,5\}$ & $(0, 0, 0, 0)$ & $(0, 0, 0, 0)$ & $E_1 = 0$ & $0$ \\
\midrule
$\mathbf{5}^H_{34}$ & $L_{H_{u,34}}$ & $(1, 2, 0, 2, 1, -2, -2)$ & $(0, 0, 0, 0)$ & $(0, 1_-, 1_-, 0)$ & $E_2^{-4,5}$ & $H_{u,34}(-),\; 0\, T_u$ \\
$\mathbf{5}^H_{35}$ & $L_{H_{u,35}}$ & $(1, 0, 2, 2, 1, -2, -2)$ & $(0, 0, 0, 0)$ & $(0, 1_-, 1_-, 0)$ & $E_2^{-4,5}$ & $H_{u,35}(-),\; 0\, T_u$ \\
$\mathbf{5}^H_{45}$ & $L_{H_{u,45}}$ & $(0, 2, 2, 2, 0, -2, -2)$ & $(0, 0, 0, 0)$ & $(0, 1_-, 1_-, 0)$ & $E_2^{-5,6}$ & $H_{u,45}(-),\; 0\, T_u$ \\
$\overline{\mathbf{5}}^H_{ab}$ & $L_a \otimes L_b$ ($3\times$) & $-q(L_{H_{u,ab}})$ & $(0, 0, 0, 0)$ & $(0, 1_-, 1_-, 0)$ & Serre dual & $H_{d,ab}(-),\; 0\, \bar{T}_d$ \\
\bottomrule
\end{tabular*}
\caption{Upstairs $SU(5)$ and downstairs Standard Model zero modes on CICY~2544 / $\ZZ_2$ with $\cW_Y = \diag(+1, +1, +1, -1, -1)$.}
\label{tab:2544_spectrum}
\end{table}

Up to the ambient permutations $\PP^1_4 \leftrightarrow \PP^1_5$ and $(\PP^1_2, \PP^1_3, \PP^2_6) \leftrightarrow (\PP^1_4, \PP^1_5, \PP^2_7)$, the unique surviving rank-five line bundle sum $V = \bigoplus_{a=1}^5 L_a$ with trivial $\ZZ_2$ equivariant actions is
\begin{equation}
\begin{aligned}
  L_1 &= \cO_X(0, 1, 1, 1, 0, -1, -1)\,, &\qquad
  L_2 &= \cO_X(1, 1, 1, 2, 1, -2, -2)\,, \\
  L_3 &= \cO_X(-1, 0, 0, -1, -1, 1, 1)\,, &\qquad
  L_4 &= \cO_X(0, -2, 0, -1, 0, 1, 1)\,, \\
  L_5 &= \cO_X(0, 0, -2, -1, 0, 1, 1)\,. & &
\end{aligned}
  \label{eq:2544_bundles}
\end{equation}
Swapping $\PP^1_2 \leftrightarrow \PP^1_3$ leaves $L_1, L_2, L_3$ invariant and exchanges $L_4 \leftrightarrow L_5$. Since $q_a^6 = q_a^7$ for every summand, each $L_a$ is individually $\ZZ_2$-equivariant; twisting the trivial lifts by discrete characters $\eta_a \in \{\pm 1\}$ with $\prod_{a=1}^5 \eta_a = +1$ gives further equivariant structures on the same bundle sum, such as $\eta = (-1, +1, -1, -1, -1)$ which exchanges $Q_a \leftrightarrow U_a$ and $d^c_I \leftrightarrow L_I$ while preserving $\cJ_{\mathrm{Higgs}}$. The five charge vectors span a rank-three sublattice of $\mathrm{Pic}(X)^\Gamma$ generated by $(L_1, L_3, L_4)$ and satisfy
\begin{equation}
  L_2 = L_1 \otimes L_3^*\,, \qquad L_5 = (L_1^*)^{\otimes 2} \otimes L_4^*\,.
  \label{eq:rank3_lattice}
\end{equation}
We find $c_1(V) = 0$ and $c_2(V) = (18, 20, 20, 20, 22, 30, 30) < c_2(TX)$, so heterotic anomaly cancellation holds with a trivial hidden $E_8$ bundle and five-branes wrapping the effective $\ZZ_2$-invariant class $[W] = c_2(TX) - c_2(V) = (6, 4, 4, 4, 2, 6, 6)$ upstairs. Denoting the ambient K\"ahler generators on $\cA$ by $J_1, \dots, J_7$, the invariant classes on the quotient $\hat{X}$ are $J_1, \dots, J_5$ and $\hat{J}_6 = J_6 + J_7$, giving quotient five-brane class $[\hat{W}] = (3, 2, 2, 2, 1, 6) \in H_2(\hat{X}, \ZZ)$. Adding the hypercharge Wilson line $\cW_Y = \diag(+1, +1, +1, -1, -1)$ projects out all color triplets and leaves the $18$ charged matter and Higgs zero modes in Table~\ref{tab:2544_spectrum}, with combined $g_{\mathrm{free}}$ parity $+1$ on every gauge-allowed Yukawa coupling. If $\cW_Y$ carries a $2$-torsion class $c_2(\cW_Y) = \tau^2 \in H^4_{\mathrm{tors}}(\hat{X}, \ZZ)$ (with $\tau$ generating $H^2_{\mathrm{tors}}(\hat{X}, \ZZ) \cong \ZZ_2$), integral anomaly cancellation from the Bianchi identity requires canceling this part as well. In our case, $H^2(X, \ZZ) \cong \ZZ_+^{\oplus 5} \oplus \ZZ[\ZZ_2]$ has $H^1(\ZZ_2, H^2(X, \ZZ)) = 0$, so the Cartan--Leray spectral sequence implies $H^3(\hat{X}, \ZZ) \hookrightarrow H^3(X, \ZZ)$. Assuming a trivial Brauer group $\mathrm{Br}(X) = H^3_{\mathrm{tors}}(X, \ZZ) = 0$ on the covering threefold $X$, Poincar\'e duality and the universal coefficient theorem give $H^4_{\mathrm{tors}}(\hat{X}, \ZZ) \cong H^3_{\mathrm{tors}}(\hat{X}, \ZZ) = 0$, so $c_2(\cW_Y)$ vanishes identically.

To track higher Koszul differentials and cohomology jumping loci~\cite{Buchbinder_2014,Buchbinder:2014sya,Blesneag_2016,Blesneag_2017,Gray:2019,Anderson:2021}, we apply homological perturbation~\cite{Crainic:2004} to the Koszul--Dolbeault complex as in~\cite{Chervonyi:2026yukawa1}, producing finite-dimensional effective differentials $D_{H_{u,ab}}(C)$ on the $E_2$ page (Appendix~\ref{app:koszul}). At generic complex structure, $L_{H_{u,34}}$ and $L_{H_{u,35}}$ map 
\begin{equation}
E_2^{-4,5} = 6_+ \oplus 6_- \xrightarrow{d_2} E_2^{-2,4} = 6_+ \oplus 6_-\,,
\end{equation}
while $L_{H_{u,45}}$ maps 
\begin{align}
    E_2^{-5,6} = 15_+ \oplus 12_- \xrightarrow{d_2 \,\oplus\, d_3}E_2^{-3,5} \oplus E_2^{-2,4} = (14_+ \oplus 10_-) \oplus (1_+ \oplus 2_-)\,,
\end{align}
where we denote the $\ZZ_2$-even and odd parts of the equivariant cohomology with $+$ and $-$, respectively. Requiring one $\ZZ_2$-odd zero mode in each doublet block cuts out a smooth codimension-three jumping locus $\cJ_{\mathrm{Higgs}} \subset \cM_{\mathrm{CS}}(\hat{X})$ of complex dimension $11$.

Since all three Higgs pairs jump via higher differentials $d_2$ and $d_2 \oplus d_3$ while $d_1$ keeps full rank, no extra massless exotics appear on $\cJ_{\mathrm{Higgs}}$. Specifically, $E_1$ vanishes identically on $L_1$ and on all six mixed bundles $L_s \otimes L_m$ for $s \in \{1, 2\}$ and $m \in \{3, 4, 5\}$, while $L_2$ has square $18_+ \oplus 18_-$ $d_1$ blocks whose $E_2$ cohomology vanishes away from a codimension-one wall. Even though $L_4$ and $L_5$ originate at the same bidegree $E_1^{-2,3}$, lifting $H_{u,45}$ mixes its $\bigwedge^4\cN^*$ component with parts descending from $L_4$ and $L_5$ to saturate $\bigwedge^6\cN^*$. This gives non-zero couplings between $H_{u,45}$ and $(Q_4, u^c_5)$ and $(Q_5, u^c_4)$, obeying the exact antisymmetry $I_{H_{u,45} Q_5 U_4}(C) = -I_{H_{u,45} Q_4 U_5}(C)$ since $L_{4,5} = \cO_{\PP^1_{2,3}}(-2) \otimes \cO_X(0,0,0,-1,0,1,1)$. Every Yukawa coupling in Table~\ref{tab:2544_spectrum} satisfies $p_I + p_J + p_K \in \{8, 9\} > K = 6$, so uncanceled defining polynomials (and with them complex-structure dependence) survive in the ambient lift and Mechanism~I of~\cite{Chervonyi:2026yukawa1} can be applied across all three charged sectors.

\subsection{K\"ahler cone and gauge couplings}
\label{subsec:2544_kahler}

Expanding the K\"ahler form as $J = \sum_{r=1}^7 t_r J_r$ with triple intersection numbers $d_{rsu} = \int_X J_r \wedge J_s \wedge J_u$, we restrict to the six-dimensional $\ZZ_2$-invariant K\"ahler cone where $t_6 = t_7 > 0$ and $t_1, \dots, t_5 > 0$. By Eq.~\eqref{eq:rank3_lattice}, the five slope-zero equations $\mu_t(L_a) = d_{rsu} q_a^r t_s t_u = 0$~\cite{Donaldson:1985,Uhlenbeck:1986} reduce to three independent quadratic constraints, leaving a three-dimensional supersymmetric slope-zero cone. Subtracting $\mu_t(L_5)$ from $\mu_t(L_4)$ yields $8(t_2 - t_3)(t_1 + t_4 + t_5 + 2t_6) = 0$, which enforces $t_2 = t_3 > 0$ everywhere inside the K\"ahler cone. Restricting to the symmetric slice $t_4 = t_5 = u\,t_6$ with $t_2 = t_3 = s\,t_6$ at $t_6 = t_7 = 1$, vanishing of $\mu_t(L_1)$ and $\mu_t(L_3)$ gives
\begin{equation}
  u^3 + (16s + 2)u^2 + (s^2 + 8s)u - (2s^2 + 8s + 4) = 0\,, \qquad
  t_1(s) = \frac{s^2 + 6su + 2s - 2u - 3}{u + 2}\,,
  \label{eq:kahler_cubic}
\end{equation}
which has a unique positive branch for $s > s_{\min} \approx 0.65$, where $t_1(s_{\min}) = 0$. Maximizing $\min_r t_r / \cV_X^{1/3}$ along this slice with covering volume $\cV_X = \frac{1}{6} d_{rsu} t_r t_s t_u$ selects $s_\star \approx 0.89$, where $t_1(s_\star) = u(s_\star) \approx 0.66$. This point remains the strict global maximum across the full three-dimensional slope-zero cone including $t_4 \neq t_5$. Rescaling the overall volume so that $\min_r t_r = 1$ defines our reference K\"ahler ray
\begin{equation}
  t_{\mathrm{SUGRA}} = (1.0000,\; 1.3361,\; 1.3361,\; 1.0000,\; 1.0000,\; 1.5058,\; 1.5058)\,,
  \label{eq:t_sugra_2544}
\end{equation}
with covering volume $\cV_X \approx 208$ and quotient volume $\cV_{\hat{X}} \approx 104$.

Consider now the rescaled ray $\hat{t}(\lambda) = \lambda\,\hat{t}_{\mathrm{SUGRA}}$ with quotient K\"ahler moduli $\hat{t} = (t_1,\dots,t_6)$ and $\lambda > 0$. Writing $\hat{V}$ for the visible bundle on $\hat{X}$ and splitting the five-brane class into effective components $[\hat{W}] = \sum_m [\hat{W}_m]$ at interval positions $z_m \in [0, 1]$, the visible and hidden gauge couplings are 
\begin{align}
    \alpha_{\mathrm{vis}}^{-1} = \alpha_{\mathrm{tree}}^{-1} + \Delta\alpha_{\mathrm{vis}}^{-1}\,,\qquad
    \alpha_{\mathrm{hid}}^{-1} = \alpha_{\mathrm{tree}}^{-1} + \Delta\alpha_{\mathrm{hid}}^{-1}\,,\qquad
    \alpha_{\mathrm{tree}}^{-1} = \cV_{\hat{X}} / g_s^2\,.
\end{align}
Here, $\alpha_{\mathrm{tree}}$ is the tree-level four-dimensional gauge coupling. The threshold corrections in string units $t_r = \int_{\cC_r} J / \ell_s^2$ with $\ell_s = 2\pi\sqrt{\alpha'}$ and complexified K\"ahler moduli $T^r = t_r + \ii b_r$ ($b_r \sim b_r + 1$) are~\cite{Horava:1995qa,Horava:1996ma,Witten:1996mz,Lukas:1998yy,Lukas:1998tt,Lukas:1998hk,Blumenhagen:2005ga}
\begin{equation}
\begin{aligned}
  \Delta\alpha_{\mathrm{vis}}^{-1}(\lambda) &= \frac{1}{2}\!\left[\hat{t}(\lambda)\cdot\!\Big(c_2(\hat{V}) - \tfrac{1}{2}c_2(T\hat{X})\Big) + \sum_m (1 - z_m)^2\,\hat{t}(\lambda)\cdot[\hat{W}_m]\right], \\
  \Delta\alpha_{\mathrm{hid}}^{-1}(\lambda) &= \frac{1}{2}\!\left[-\tfrac{1}{2}\,\hat{t}(\lambda)\cdot c_2(T\hat{X}) + \sum_m z_m^2\,\hat{t}(\lambda)\cdot[\hat{W}_m]\right].
\end{aligned}
  \label{eq:hw_thresholds}
\end{equation}
In eleven-dimensional Ho\v{r}ava--Witten M-theory on $\hat{X} \times S^1/\ZZ_2$~\cite{Witten:1996mz,Lukas:1998tt,Lukas:1998hk}, both the open-M2-brane action $S_{\mathrm{M2}}(\cC_r) = 2\pi\tilde{t}_r$ and the threshold difference $\Delta\alpha_{\mathrm{vis}}^{-1} - \Delta\alpha_{\mathrm{hid}}^{-1}$ depend on the same modulus 
\begin{equation}
\tilde{t}_r = \frac{1}{2\pi} T_{\mathrm{M2}} L_{11} \int_{\cC_r} J_{\mathrm{phys}}\,,    
\end{equation}
so Eq.~\eqref{eq:hw_thresholds} holds in both the ten- and eleven-dimensional regimes. Moreover, the quotient bundle charges satisfy
\begin{equation}
\hat{q}_a \cdot (c_2(\hat{V}) - \frac{1}{2}c_2(T\hat{X})) = \hat{q}_a \cdot [\hat{W}] = 0    
\end{equation} 
identically for all $a = 1, \dots, 5$, so the one-loop Fayet--Iliopoulos (FI) slope shifts to $\mu_t(\hat{L}_a) = 0$ vanish identically at $z_m = 1$ or any uniform five-brane position $z_m$.

Every entry of $c_2(\hat{V}) - \frac{1}{2}c_2(T\hat{X}) = (3, 4, 4, 4, 5, 12)$ is strictly positive, with 
\begin{equation}
\hat{t}_{\mathrm{SUGRA}}\cdot\left(c_2(\hat{V}) - \frac{1}{2}c_2(T\hat{X})\right) \approx 41\,,\qquad  \hat{t}_{\mathrm{SUGRA}}\cdot[\hat{W}] \approx 20\,.    
\end{equation}
The ray $t_{\mathrm{SUGRA}}$ also minimizes $\hat{t}\cdot(c_2(\hat{V}) - \frac{1}{2}c_2(T\hat{X})) / \min_r t_r$ across the entire three-dimensional slope-zero cone. Positivity of the hidden gauge coupling $\alpha_{\mathrm{hid}}^{-1} = \alpha_{\mathrm{vis}}^{-1} - (\Delta\alpha_{\mathrm{vis}}^{-1} - \Delta\alpha_{\mathrm{hid}}^{-1}) > 0$ at $\alpha_{\mathrm{vis}}^{-1}(M_{\mathrm{GUT}}) \approx 24$ then requires $\lambda < 0.60$ when five-branes sit on the hidden wall at $z_m = 1$ or are absorbed into a smooth hidden bundle with $c_2(\hat{V}_{\mathrm{hid}}) = [\hat{W}]$, and $\lambda < 0.40$ at $z_m = 0$. 

Both the geometric equations and the physical Yukawa couplings~\eqref{eq:sugra_yukawa} are strictly invariant under overall K\"ahler rescalings $t_r \mapsto \lambda t_r$~\cite{Chervonyi:2026yukawa1}, so all fermion masses and CKM angles computed at $t_{\mathrm{SUGRA}}$ apply identically at any rescaled point $t_{\mathrm{phys}} = \lambda\, t_{\mathrm{SUGRA}}$. Taking $\lambda = 0.50$ at $z_m = 1$ yields $\Delta\alpha_{\mathrm{vis}}^{-1} = -\Delta\alpha_{\mathrm{hid}}^{-1} \approx 10$, keeping both sectors perturbative with $\alpha_{\mathrm{tree}}^{-1} \approx 14$ and $\alpha_{\mathrm{hid}}^{-1} \approx 3.9$. At this point, $\cV_{\hat{X}} \approx 13$, $g_s = \sqrt{\cV_{\hat{X}} / \alpha_{\mathrm{tree}}^{-1}} \approx 0.96 < 1$, and the leading worldsheet instanton amplitude is $\max_r e^{-2\pi\lambda t_r} \approx 4\%$. Lowering $\lambda$ to $0.45$ widens the hidden-sector buffer to $\alpha_{\mathrm{tree}}^{-1} \approx 15$, $\alpha_{\mathrm{hid}}^{-1} \approx 6.0$, $\cV_{\hat{X}} \approx 9.5$, $g_s \approx 0.79$, and leading instantons around $6\%$, leaving room for small downward shifts in $\alpha_{\mathrm{vis}}^{-1}(M_{\mathrm{GUT}})$ from massive vector-like states discussed in Section~\ref{subsec:2544_numerical}.

\subsection{Higgs decoupling and CP violation}
\label{subsec:2544_higgs}

To recover the minimal one-Higgs MSSM below $M_{\mathrm{GUT}}$ from the three massless doublet Higgs pairs $(H_{u,ab}, H_{d,ab})$ on $\cJ_{\mathrm{Higgs}}$, we require a rank-two $3 \times 3$ Higgs mass matrix $M^{\mathrm{Higgs}}(\delta C_\perp, \langle S\rangle)$ whose null vectors define the light pair along unit directions $\hat{v}^u$ and $\hat{v}^d$. Projecting onto the light MSSM Higgs pair, we write
\begin{equation}
  \label{eq:HiggsProjection}
  \hat{H}_{u,ab} = \hat{v}^u_{ab}\,\hat{H}_u\,, \qquad
  \hat{H}_{d,de} = \hat{v}^d_{de}\,\hat{H}_d\,,
\end{equation}
with canonically normalized fields $\hat{H}_{u,ab} = \cK_{H_{u,ab}}^{1/2} H_{u,ab}$ and $\hat{H}_{d,de} = \cK_{H_{d,de}}^{1/2} H_{d,de}$. 

Complex structure deformations $\delta C_\perp$ normal to $\cJ_{\mathrm{Higgs}}$ can generate diagonal Higgs mass terms $\mu_{ab}(\delta C_\perp) H_{u,ab} H_{d,ab}$, while off-diagonal entries arise from VEVs of $\ZZ_2$-even bundle moduli singlets $S_{ab} \in H^1_+(X, L_a \otimes L_b^*)$~\cite{Anderson:2010tc,Anderson:2010}. Equivariant Koszul cohomology in the $\{3, 4, 5\}$ sector gives singlets
\begin{equation}
  h^1_\pm(X, L_3 \otimes L_{4,5}^*) = (0, 0)\,, \quad
  h^1_\pm(X, L_{4,5} \otimes L_3^*) = (2, 2)\,, \quad
  h^1_\pm(X, L_{4,5} \otimes L_{5,4}^*) = (1, 2)\,.
  \label{eq:singlet_cohomology}
\end{equation}
In the ordered basis $(H_{u,34}, H_{u,35}, H_{u,45})$ and $(H_{d,45}, H_{d,35}, H_{d,34})$, the cubic Higgs mass matrix therefore takes the form
\begin{equation}
  M^{\mathrm{Higgs}}_{\mathrm{cubic}}(\delta C_\perp, \langle S \rangle) =
  \begin{pmatrix}
    0 & \lambda_{34,35}\, \langle S_{45}\rangle & \mu_{34}(\delta C_\perp) \\
    0 & \mu_{35}(\delta C_\perp) & \lambda_{35,34}\, \langle S_{54}\rangle \\
    \mu_{45}(\delta C_\perp) & \sum_{\alpha=1}^2 \lambda_{45,35,\alpha}\,\langle S_{43,\alpha}\rangle & \sum_{\alpha=1}^2 \lambda_{45,34,\alpha}\,\langle S_{53,\alpha}\rangle
  \end{pmatrix}\,,
  \label{eq:higgs_mass_matrix_3x3}
\end{equation}
with singlet--Higgs trilinear couplings $\lambda_{ab,cd}$ listed in Appendix~\ref{app:benchmarks}. Within the $\{3, 4, 5\}$ sector alone, the $(1, 1)$ and $(2, 1)$ entries of the first column vanish at cubic order since there are no singlets $S_{34}$ or $S_{35}$, and $U(1)_3$ $D$-flatness forces $\langle S_{43}\rangle = \langle S_{53}\rangle = 0$ unless $U(1)_2$-charged singlets are also turned on. Without these singlet VEVs, full mixing of the light Higgs pair is impossible and the Yukawa rank would drop. Thus, also giving VEVs to the $U(1)_2$-charged singlets $S_{32} \in H^1_+(X, L_3 \otimes L_2^*)$ with $h^1_+ = 6$ and $S_{24}, S_{25} \in H^1_+(X, L_2 \otimes L_{4,5}^*)$ with $h^1_+ = 2$ each to preserve $D$-flatness, we obtain a three-constraint $S(U(1)^5)$ $D$-flat cone in the canonical K\"ahler norm $\|\cdot\|_{\cK}$,
\begin{equation}
\begin{aligned}
  \|\langle S_{24}\rangle\|_{\cK}^2 + \|\langle S_{25}\rangle\|_{\cK}^2 &= \|\langle S_{32}\rangle\|_{\cK}^2 = \|\langle S_{43}\rangle\|_{\cK}^2 + \|\langle S_{53}\rangle\|_{\cK}^2\,, \\
  \|\langle S_{43}\rangle\|_{\cK}^2 + \|\langle S_{45}\rangle\|_{\cK}^2 &= \|\langle S_{24}\rangle\|_{\cK}^2 + \|\langle S_{54}\rangle\|_{\cK}^2\,,
\end{aligned}
  \label{eq:full_dflat_cone}
\end{equation}
where the $D$-term for the first $U(1)$ vanishes identically since no singlet VEV carries $U(1)_1$ charge.

Let us turn to the $F$-terms next. The cubic singlet superpotential is 
\begin{equation}
    W_{\mathrm{sing}} = S_{24}^{\mathsf{T}}\kappa^{(4)}(S_{32})\,S_{43} + S_{25}^{\mathsf{T}}\kappa^{(5)}(S_{32})\,S_{53}\,.
\end{equation}
Since there are two singlets $S_{24}$, two $S_{43}$, two $S_{25}$, two $S_{53}$, and six $S_{32}$, the trilinear coupling tensors $\kappa^{(4)}$ and $\kappa^{(5)}$ are $2\times 6\times 2$ tensors. Contracting with the $6$ singlets $S_{32,\alpha}$, $\alpha=1,\ldots,6$, they can be written as $2\times 2$ coupling tensors
\begin{equation}
\kappa^{(4)}(S_{32})=\sum_{\alpha=1}^6 S_{32,\alpha} \kappa^{(4)}_\alpha\,,\qquad  \kappa^{(5)}(S_{32})=\sum_{\alpha=1}^6 S_{32,\alpha} \kappa^{(5)}_\alpha\,.
\end{equation}
Turning on all four of $S_{24,25,43,53}$ would overconstrain $F_{S_{32}} = 0$ unless $\kappa^{(4)}$ and $\kappa^{(5)}$ have aligned kernels. Instead of assuming that, we restrict the VEVs to either chiral branch, e.g.\ $\langle S_{24}\rangle = \langle S_{53}\rangle = 0$ with $\langle S_{32}\rangle, \langle S_{25}\rangle, \langle S_{43}\rangle \neq 0$. This solves $F_{S_{32}} = 0$ identically and reduces $F = 0$ to four equations
\begin{equation}
    F_{S_{24}} = \kappa^{(4)}(S_{32})\,S_{43} = 0\,,\qquad
    F_{S_{53}} = S_{25}^{\mathsf{T}}\kappa^{(5)}(S_{32}) = 0\,,
\end{equation}
on $12$ complex fields (modulo the $(\CC^*)^3$ action from the $D$-terms). Thus, the four $F$-terms and three $D$-terms leave a $(12 - 4 - 3) = 5$ complex-dimensional $D$- and $F$-flat moduli branch at cubic order for generic coupling tensors $\kappa^{(4,5)}_\alpha$. Along $\langle S_{24}\rangle = \langle S_{53}\rangle = 0$, cubic $F$-flatness requires $\det\kappa^{(4)}(S_{32}) = \det\kappa^{(5)}(S_{32}) = 0$, which admits non-trivial solutions for $S_{32} \in \CC^6$. Entry $(3,2)$ of Eq.~\eqref{eq:higgs_mass_matrix_3x3} then turns on via $\langle S_{43}\rangle$, and the dimension-five operator $M_{\mathrm{KK}}^{-1}\langle S_{32}\rangle\langle S_{25}\rangle H_{u,34} H_{d,45}$ populates entry $(1, 1)$. Together with $\langle S_{45,54}\rangle$ satisfying $|\langle S_{54}\rangle|_{\cK}^2 > |\langle S_{45}\rangle|_{\cK}^2$ and a corresponding shift in $\delta C_\perp$ to ensure $\det M^{\mathrm{Higgs}}(\delta C_\perp, \langle S\rangle) = 0$, two heavy doublet pairs decouple while leaving a single light Higgs pair $(H_u, H_d)$. Keeping $\epsilon_S := |\langle S\rangle| / M_{\mathrm{KK}} \ll 10^{-3}$ suppresses non-split-bundle corrections to $Y^u$ and mixings with massive $L_2$ states.\footnote{While $h^\bullet(X, L_2) = (0,0,0,0)$ generically, there are further jumping loci in moduli space where the spectrum changes. At our point in moduli space, these extra matter multiplets are massive.} As in~\cite{Chervonyi:2026yukawa1}, we evaluate the numerical Yukawas on $\cJ_{\mathrm{Higgs}}$ at $\langle S_{ab}\rangle = 0$ and treat $(\hat{v}^u, \hat{v}^d)$ as effective canonical unit Higgs directions.

Projecting the trilinear up-type Yukawa couplings onto the holomorphic light up-Higgs components $w^u_{ab} = \hat{v}^u_{ab}\,\cK_{H_{u,ab}}^{-1/2}$ gives the off-diagonal texture
\begin{equation}
\begin{aligned}
  W^u(C, \hat{v}^u) &=
  \begin{pmatrix}
    0 & w^u_{34}\,\lambda^u_{34} & w^u_{35}\,\lambda^u_{35} \\
    w^u_{34}\,\lambda^u_{43} & 0 & w^u_{45}\,\lambda^u_{45} \\
    w^u_{35}\,\lambda^u_{53} & w^u_{45}\,\lambda^u_{54} & 0
  \end{pmatrix}\,,\\[12pt]
  \det W^u &= w^u_{34} w^u_{35} w^u_{45}\big(\lambda^u_{34}\lambda^u_{45}\lambda^u_{53} + \lambda^u_{35}\lambda^u_{54}\lambda^u_{43}\big)\,,
\end{aligned}
  \label{eq:wu_texture}
\end{equation}
where $\lambda^u_{ab}$ denotes the $Q_a u^c_b H_{u,ab}$ coupling, complementing $Y^d$ and $Y^e$ in Eq.~\eqref{eq:yd_ye_textures}. 

Note that a realistic CKM matrix needs a complex phase, which is supplied in our model by the complex jumping locus $\cJ_{\mathrm{Higgs}}(\CC)$. If we had considered only the real slice $\cJ_{\mathrm{Higgs}}(\RR)$ with real Higgs directions $(\hat{v}^u, \hat{v}^d)$, complex conjugation $z \mapsto \bar{z}$ would map $X \to X$ and commute with $g_{\mathrm{free}}$ and the Koszul differentials. All holomorphic couplings and matter field K\"ahler metrics would then be real, forcing $V_{\mathrm{CKM}} \in O(3)$ and $J_{\mathrm{CKM}} = 0$. Moving $C$ onto $\cJ_{\mathrm{Higgs}}(\CC)$ introduces relative phases in~\eqref{eq:wu_texture}, across the rows of~\eqref{eq:yd_ye_textures}, and in the off-diagonal K\"ahler metric of $L_{12}$, thus generating $J_{\mathrm{CKM}} \neq 0$. Joint complex conjugation $(C, \hat{v}^u, \hat{v}^d) \mapsto (\bar{C}, \overline{\hat{v}^u}, \overline{\hat{v}^d})$ preserves smoothness, all K\"ahler eigenvalues, all masses, and all $|V_{ij}|$, while reversing the sign of $J_{\mathrm{CKM}}$. Thus CP is broken spontaneously, and every CP-violating vacuum comes in a degenerate CP-conjugate pair, so matching the experimental sign $J_{\mathrm{CKM}} > 0$ is automatic once $J_{\mathrm{CKM}} \neq 0$.

\subsection{R-parity and proton decay}
\label{subsec:2544_rparity_proton}

Due to the $(0, 0, 1, 1, 1)$ split of $\mathbf{10}$-plets in the upstairs $SU(5)$ GUT symmetry, the bundle~\eqref{eq:2544_bundles} also strongly constrains baryon- and lepton-number violation and neutrino masses. Since the five charge vectors span a rank-three sublattice, three independent generators of $S(U(1)^5)$ are Green--Schwarz anomalous and acquire heavy St\"uckelberg masses near the compactification scale~\cite{Blumenhagen:2005ga,Anderson:2011ns,Anderson:2012yf}. Among them is the traceless generator
\begin{equation}
  Q_\chi := (-4,\; +1,\; +1,\; +1,\; +1)\,,
  \label{eq:q_chi_def}
\end{equation}
which satisfies $\sum_{a=1}^5 Q_{\chi,a}\,c_1(L_a) = -5\,c_1(L_1) \neq 0$. At the split locus $\langle S_{ab}\rangle = 0$, the unique anomaly-free combination $Q_0 = (-6, +4, +4, -1, -1)$ remains massless, and is then spontaneously broken along~\eqref{eq:full_dflat_cone} since $Q_0(S_{24,25}) = +5$ and $Q_0(S_{43,53}) = -5$, leaving no extra massless gauge bosons below the singlet scale. Perturbatively, $U(1)_\chi$ survives to all orders as a global selection rule under which every chiral matter multiplet carries odd charge, $Q_\chi(\mathbf{10}_{3,4,5}) = +1$ and $Q_\chi(\overline{\mathbf{5}}_{12}) = -3$, every Higgs doublet carries even charge, $Q_\chi(H_{u,ab}) = -2$ and $Q_\chi(H_{d,ab}) = +2$, and all singlets in~\eqref{eq:full_dflat_cone} are neutral. Defining matter R-parity with spacetime spin $s$ as
\begin{equation}
  R_p := (-1)^{Q_\chi + 2s}\,,
\end{equation}
$R_p$ is an exact perturbative symmetry that forbids all dimension-four baryon- and lepton-number-violating operators $\overline{\mathbf{5}}_{12}\overline{\mathbf{5}}_{12}\mathbf{10}_a$ and $L_I H_{u,ab}$, both of which have $Q_\chi = -5$, to all orders in perturbation theory.

Non-perturbatively, Green--Schwarz anomaly cancellation fixes the shift of the complexified K\"ahler moduli $T^r$ under $S(U(1)^5)$.\footnote{Our normalization $T^r = t_r + \ii b_r$ with $b_r \sim b_r + 1$ differs from Anderson et al.~\cite{Anderson:2012yf}, where $T_{\mathrm{Anderson}}^r = 4\pi T^r$.} A gauge transformation with parameters $\alpha^a$ shifts the instanton exponent by $\delta(2\pi T^r) = -\ii\,q_a^r\alpha^a$, so a worldsheet instanton $\exp(-2\pi n_r T^r)$ wrapping a curve class $n_r$ carries $U(1)_\chi$ charge
\begin{equation}
  \Delta Q_\chi = -5\,n_r q_1^r \in 5\ZZ\,.
\end{equation}
Hidden-sector gaugino condensation carries $\Delta Q_\chi = 0$ by four-dimensional Green--Schwarz anomaly cancellation. Even-charge instantons with $n_r q_1^r \in 2\ZZ$ carry $\Delta Q_\chi \in 10\ZZ$ and preserve $R_p$. Odd-degree instantons with $\Delta Q_\chi = \pm 5$ can break $R_p$ non-perturbatively unless their prefactors vanish~\cite{Beasley:2003fx,Buchbinder:2017azb,Buchbinder:2019hyb,Buchbinder:2019eal}, which we assume in the following.

Beyond dimension-four protection, $S(U(1)^5)$ charge conservation also suppresses dimension-five proton decay. Every baryon-number-violating dimension-five operator takes the form $\mathbf{10}_a \mathbf{10}_b \mathbf{10}_c \overline{\mathbf{5}}_{12}$ with weight $e_a + e_b + e_c + e_1 + e_2$, which is gauge-invariant at $\langle S\rangle = 0$ only for $\{a, b, c\} = \{3, 4, 5\}$. Same-generation operators such as $Q_a Q_a Q_b L_I$ are forbidden at tree level, so both the $LLLL$ ($Q_3 Q_4 Q_5 L_I$) and $RRRR$ ($u^c_a u^c_b e^c_c d^c_I$) operators must contain one field from each of the three generations simultaneously. In wino-dressed $p \to K^+\bar{\nu}$ decay, this requires CKM mixing ($|V_{td}|$ or $|V_{ts}V_{us}|$) to convert the mandatory third-generation doublet $Q_3$ into light quarks, alongside light-generation Yukawa suppression and heavy color-triplet decoupling.

\subsection{Neutrino sector: Dirac couplings and Seesaw mechanism}
\label{subsec:2544_neutrinos}

At the split locus $\langle S\rangle = 0$, all three neutrinos are strictly massless at the renormalizable level, mirroring the Standard Model where neutrino masses arise only from higher-dimensional or Majorana extensions: cubic Dirac couplings $S_{pq} L_I H_{u,ab}$ are forbidden by $S(U(1)^5)$, and the dimension-five Weinberg operator has $Q_\chi = -10$ and vanishes to all orders. Evaluating the equivariant Koszul cohomology of all $20$ bundle singlets $S_{ab} \in H^1_+(\hat{X}, L_a \otimes L_b^*)$ ($a \neq b$, Appendix~\ref{app:subsec:massey}) yields only three $R_p$-odd singlet sectors with $Q_\chi \neq 0$: $S_{12} \cong L_3$ with $Q_\chi = -5$ and $h^1_+ = 1$, and $S_{41}, S_{51} \in H^1_+(\hat{X}, L_{4,5} \otimes L_1^*)$ with $Q_\chi = +5$ and $h^1_+ = 2$ each. Along the two $D$- and $F$-flat chiral branches of Eq.~\eqref{eq:full_dflat_cone}, the cubic superpotential coupling
\begin{equation}
  W_{\mathrm{dec}} = \sum_{\alpha=1}^2 \big(\langle S_{24}\rangle^{\mathsf{T}} m^{(4)}_\alpha\big) S_{12}\, S_{41,\alpha}
  + \sum_{\beta=1}^2 \big(\langle S_{25}\rangle^{\mathsf{T}} m^{(5)}_\beta\big) S_{12}\, S_{51,\beta}
  \label{eq:s12_decoupling}
\end{equation}
pairs the single $Q_\chi = -5$ mode $S_{12}$ with one linear combination of $(S_{41}, S_{51})$. Specifically, on Branch~A ($\langle S_{24}\rangle = \langle S_{53}\rangle = 0$, $\langle S_{25}\rangle, \langle S_{43}\rangle \neq 0$) $S_{12}$ pairs with one combination of $S_{51}$, while on Branch~B ($\langle S_{25}\rangle = \langle S_{43}\rangle = 0$, $\langle S_{24}\rangle, \langle S_{53}\rangle \neq 0$) it pairs with one combination of $S_{41}$. Either branch leaves precisely three chiral $R_p$-odd right-handed neutrinos $\nu^c_{1,2,3} \subset (S_{41}, S_{51})$ completing three $SO(10)$ $\mathbf{16}$-plets.

Turning on the six $U(1)_2$-charged singlets $S_{32,m} \in H^1_+(\hat{X}, L_3 \otimes L_2^*)$ ($m = 1, \dots, 6$) that already enter the Higgs decoupling cone~\eqref{eq:full_dflat_cone} generates rank-$3$ quartic Dirac couplings
\begin{equation}
  W_{\mathrm{Dirac}} = \frac{1}{M_{\mathrm{KK}}}\sum_{m=1}^6 S_{32,m} \left(
    \sum_{\alpha=1}^2 \lambda^{(4)}_{m\alpha I}\, S_{41,\alpha}\, L_I\, H_{u,34}
    + \sum_{\beta=1}^2 \lambda^{(5)}_{m\beta I}\, S_{51,\beta}\, L_I\, H_{u,35}
  \right)\,,
  \label{eq:quartic_dirac}
\end{equation}
giving physical Dirac Yukawas $Y^\nu \sim \lambda_{\mathrm{Dir}}\,\epsilon_S$ and Dirac masses $m_D \sim Y^\nu v_u$ whenever both $\hat{v}^u_{34}$ and $\hat{v}^u_{35}$ are non-zero (as required for full up-quark rank). Unlike the quark doublets $Q_{3,4,5}$, all three lepton doublets $L_{1,2,3}$ sit in the single bundle $L_{12}$ with a non-diagonal Hermitian K\"ahler block $\cK_L$, removing Abelian flavor alignment and allowing large PMNS mixing angles.

Non-perturbatively, even-charge worldsheet instantons with $n_r q_1^r = 2$ supply the $\Delta Q_\chi = \pm 10$ charge needed to break $U(1)_\chi \to \ZZ_2^R$ while preserving $R_p$. Since $Q_0(S_{41,51}^2) = +10$ while instantons are $Q_0$-neutral, right-handed Majorana masses $M_R$ also require two $Q_0 = -5$ insertions $\langle S_{43,53}\rangle^2$ together with $Q_0$-neutral singlets $\langle S_{32}\rangle$ and $\langle S_{45,54}\rangle$. Direct instanton Weinberg operators contribute well below $10^{-5}\text{ meV}$, so the neutrino mass matrix in the $(\nu_L, \nu^c)$ basis takes the form
\begin{equation}
  M_\nu = \begin{pmatrix}
    0 & m_D \\
    m_D^{\mathsf{T}} & M_R
  \end{pmatrix}\,.
\end{equation}
This supports two distinct regimes for meV-scale neutrino masses:
\begin{enumerate}[label=(\alph*)]
  \item \emph{Dirac regime ($M_R \ll m_D$).} When Majorana instanton contributions are absent or strongly suppressed, the quartic couplings~\eqref{eq:quartic_dirac} to the bundle moduli $S_{32}$ directly govern the physical neutrino masses and PMNS matrix, with $m_\nu = m_D \sim \lambda_{\mathrm{Dir}}\,\epsilon_S\,v_u \sim 50\text{ meV}$ for $\lambda_{\mathrm{Dir}}\,\epsilon_S \sim 3 \times 10^{-13}$. Just as for the renormalizable Yukawa couplings, all holomorphic quartic coefficients $\lambda^{(4,5)}$ and singlet K\"ahler metrics $\cK_{S_{32}}, \cK_{S_{41}}, \cK_{S_{51}}$ can be computed exactly, and $\epsilon_S \ll 10^{-3}$ keeps the bundle exponentially close to the split locus. Generating the meV neutrino scale purely in this way requires hierarchically small singlet VEVs $\epsilon_S \sim 10^{-10}$. Since $\epsilon_S \sim 10^{-10}$ in Eq.~\eqref{eq:higgs_mass_matrix_3x3} would otherwise bring the second heavy Higgs pair down to intermediate scales and suppress $\hat{v}^u_{45}$ unless higher-order or non-perturbative terms lift entry $(1,1)$, this scale tension also motivates the seesaw regime below.
  \item \emph{Seesaw regime ($M_R \gg m_D$).} Larger singlet VEVs $\epsilon_S \sim 10^{-2}\text{--}5\times 10^{-2}$ are already needed to decouple both heavy Higgs pairs near $M_{\mathrm{GUT}}$ in Eq.~\eqref{eq:higgs_mass_matrix_3x3} while keeping non-split bundle deformations at the percent level. On Branch~A, the leading even-charge worldsheet instantons with $n_r q_1^r = 2$ are $n = (0,2,0,0,0,0,0)$ for $S_{41}^2$ and $n = (0,1,1,0,0,0,0)$ for $S_{51}^2$ (sharing the identical instanton action $e^{-2\pi\lambda(2t_2)} = 2.26 \times 10^{-4}$ at $\lambda = 0.50$, dressed by $S_{43}^2 S_{32}^2 \sim \epsilon_S^4$), together with $n = (0,1,0,1,0,0,0)$ for $S_{41} S_{51}$ ($e^{-2\pi\lambda(t_2+t_4)} = 6.50 \times 10^{-4}$, dressed by $S_{43}^2 S_{32}^3 \sim \epsilon_S^5$). These generate $M_R \sim 10^5\text{--}10^7\text{ GeV}$ and yield $m_\nu \sim m_D^2 / M_R \sim 50\text{ meV}$ directly from the $\cO(10^{-3}\text{--}10^{-2})$ magnitude of our computed Dirac coupling $\lambda_{\mathrm{Dir}}$ in Section~\ref{subsec:2544_neutrinos_results}. While $m_D$ and the exponential scales of $M_R$ are computed explicitly, predicting the exact Majorana matrix $M_R$ requires the moduli-dependent \emph{worldsheet-instanton Pfaffian prefactors}, whose explicit evaluation on general compact Calabi--Yau threefolds remains an open problem beyond Beasley--Witten vanishing and cancellation results~\cite{Beasley:2003fx,Buchbinder:2017azb,Buchbinder:2019hyb,Buchbinder:2019eal} and recent advances for D-instanton and topological-string prefactors in simpler models~\cite{Alexandrov:2022mmy,Kim:2023sfs}. In Section~\ref{subsec:2544_neutrinos_results}, we therefore first evaluate the pure Dirac regime exactly and then test the Type-I seesaw directly using our exact $m_D$ across generic $\cO(1)$ holomorphic Pfaffians at the Higgs-decoupling scale $\epsilon_S \sim 10^{-2}$.
\end{enumerate}

\section{Yukawa Couplings, Fermion Masses, and Flavor Mixing}
\label{sec:results}

We now describe our moduli search on $\cJ_{\mathrm{Higgs}}(\CC)$, summarize the numerical calculation of the CY metric, HYM bundle metrics, and all $28$ harmonic matter, Higgs, and singlet forms, and present the resulting charged-fermion masses, CKM matrix, quartic Dirac neutrino masses, PMNS matrix, and quark and leptonic CP violation at our smooth benchmark point $C_\star \in \cJ_{\mathrm{Higgs}}(\CC)$.

\subsection{Numerical setup}
\label{subsec:2544_numerical}

Following~\cite{Cremmer:1982en,Dixon:1989fj,Candelas:1990pi,Kaplunovsky:1993rd,constantin2024computationquarkmassesstring,Chervonyi:2026yukawa1}, dimensional reduction of ten-dimensional $E_8 \times E_8$ supergravity on $\hat{X} = X/\Gamma$ with $|\Gamma| = 2$ and unified coupling $g_{\mathrm{GUT}}^2 = 4\pi\,\alpha_{\mathrm{GUT}}$ with $\alpha_{\mathrm{GUT}}^{-1} = 24.3$ yields the physical Yukawa couplings at $M_{\mathrm{GUT}}$,
\begin{equation}
  Y_{IJK}(C, t) = \frac{g_{\mathrm{GUT}}}{8\,|\Gamma|^{3/2}\,\sqrt{6\,I_{\Omega}(C)}}
  \Big(\cK^{-1/2}\Big)_I^{I'} \Big(\cK^{-1/2}\Big)_J^{J'} \Big(\cK^{-1/2}\Big)_K^{K'} I_{I'J'K'}(C)\,,
  \label{eq:sugra_yukawa}
\end{equation}
where $I_\Omega(C)$ and $I_{IJK}(C)$ are holomorphic integrals over $X$ and $\cK_{I\bar{J}}(C, t)$ is the matter field K\"ahler metric. We substitute~\eqref{eq:HiggsProjection} into~\eqref{eq:sugra_yukawa} and write 
\begin{equation}
    w^u_{ab} = \hat{v}^u_{ab}\,\cK_{H_{u,ab}}^{-1/2}\,,\qquad
    w^d_{de} = \hat{v}^d_{de}\,\cK_{H_{d,de}}^{-1/2}\,,
\end{equation}
see Appendix~\ref{app:benchmarks} for details. In local complex coordinates $z^a = x^a + \ii y^a$ with $\Omega = \Omega_{123}\,\dd z^1 \wedge \dd z^2 \wedge \dd z^3$ and unit-volume Ricci-flat metric $\hat{g}_{\mathrm{CY}} = \cV_X^{-1/3} g_{\mathrm{CY}}$, we have
\begin{align}
  \begin{split}
  I_\Omega(C) &:= 6 \int_X |\Omega_{123}|^2\,\dd^6 x = \frac{3\ii}{4} \int_X \Omega \wedge \bar{\Omega}\,,\\
  I_{IJK}(C) &:= 6 \int_X \Omega_{123} \det(\nu_I, \nu_J, \nu_K)\,\dd^6 x\,, 
  \end{split}
  \label{eq:hol_ints}
\end{align} 
for the holomorphic integrals and
\begin{align}
  \cK_{I\bar{J}}(C, t) &:= \frac{1}{4\,|\Gamma|\,\cV_X^{2/3}} \int_X H_{U_I}\,g_{\mathrm{CY}}^{a\bar{b}}\,\nu_{I,\bar{b}}\,\overline{\nu_{J,\bar{a}}}\,\dd\mathrm{Vol}_{\mathrm{CY}}
  = \frac{1}{4\,|\Gamma|} \int_X H_{U_I}\,\hat{g}_{\mathrm{CY}}^{a\bar{b}}\,\nu_{I,\bar{b}}\,\overline{\nu_{J,\bar{a}}}\,\dd\mathrm{Vol}_{\hat{g}_{\mathrm{CY}}}\,, \label{eq:kahler_matter}
\end{align}
for the K\"ahler contributions, where $H_{U_I}$ is the HYM metric on $U_I$ and $\nu_I$ are harmonic $(0,1)$-forms. We use the Hermitian metric and volume convention 
\begin{equation}
    \dd s^2 = g_{a\bar{b}}\,\dd z^a \dd\bar{z}^{\bar{b}}\,,\quad 
    J = \frac{\ii}{2} g_{a\bar{b}}\,\dd z^a \wedge \dd\bar{z}^{\bar{b}}\,,\quad
    g_{\mathrm{FS}} = \sum_{r=1}^7 \frac{t_r}{\pi}\,\partial\bar{\partial}\ln\kappa_r\,,
\end{equation}
and 
\begin{equation}
    \dd\mathrm{Vol}_{\mathrm{CY}} = \frac{1}{6}J^3 = \det(g_{a\bar{b}})\,\dd^6 x\,\qquad\text{with}\qquad\dd^6 x = \prod_{a=1}^3 \dd x^a \wedge \dd y^a\,.
\end{equation}
Every Yukawa coupling in $Y^u$, $Y^d$, and $Y^e$ corresponds to a single simply-laced $E_8$ root triple with the same unit group-theory factor~\cite{Chervonyi:2026yukawa1}. Each multiplet block $B \in \{H_u, H_d, Q, U, D, L\}$, with $\cK_E = \cK_U$ since $e^c_a$ and $u^c_a$ share $H^1_+(X, L_a)$, is brought to canonical form via its eigendecomposition 
\begin{equation}
    \cK_B = V_B \Lambda_B V_B^\dagger\,,\qquad
    \cK_B^{-1/2} = V_B \Lambda_B^{-1/2} V_B^\dagger\,.
\end{equation}

By Stokes' theorem on compact $X$, the holomorphic integrals $I_{IJK}(C)$ depend only on the cohomology classes of the reference forms $\nu_I^{\mathrm{ref}}$. As explained in Appendix~\ref{app:koszul}, lifting each class in the Koszul--Dolbeault double complex on $\cA = (\PP^1)^5 \times (\PP^2)^2$ to a total cocycle $\Psi_I$ and integrating the top $(-6, 9)$ component of $\Xi_{IJK} = \Psi_I \star \Psi_J \star \Psi_K$ reduces~\eqref{eq:hol_ints} to an exact rational contraction $C_{\mathrm{rat}}$:
\begin{equation}
  I_{IJK}(C) = -6\pi^3\,C_{\mathrm{rat}}\!\big(\Xi_{IJK}^{(-6,9)}(C)\big)\,.
  \label{eq:exact_residue}
\end{equation}
This evaluates all $24$ non-zero cubic charged-fermion holomorphic couplings ($6$ up-quark, $9$ down-quark, and $9$ charged-lepton channels) as well as all cubic singlet $F$-term and decoupling tensors algebraically to machine precision. As detailed in Appendix~\ref{app:subsec:massey}, lifting the exact homological perturbation to fourth order yields the gauge-invariant Massey products $M^{(4)}_{m\alpha I}(C)$ and $M^{(5)}_{m\beta I}(C)$ for all $72$ holomorphic quartic Dirac neutrino channels.

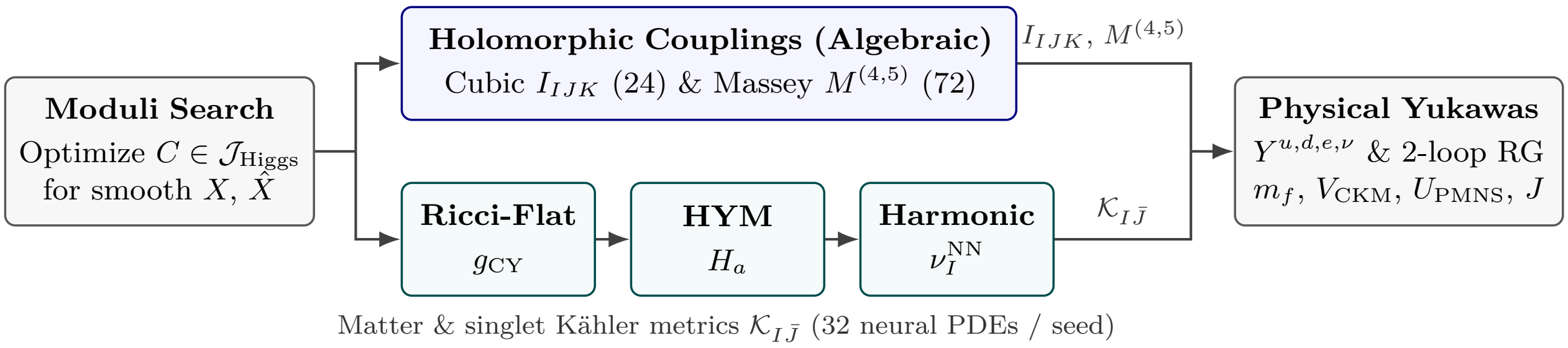
\begin{figure}[t]
\centering
\resizebox{\textwidth}{!}{%
\begin{tikzpicture}[
    font=\footnotesize,
    >=Latex,
    box/.style={
        rounded corners=3pt,
        line width=0.65pt,
        draw=black!65,
        fill=black!3,
        align=center,
        inner xsep=4pt,
        inner ysep=5pt
    },
    algbox/.style={
        box,
        draw=blue!50!black,
        fill=blue!4,
        minimum height=1.18cm
    },
    pdebox/.style={
        box,
        draw=teal!60!black,
        fill=teal!4,
        minimum height=1.18cm
    },
    arrow/.style={->, line width=0.75pt, draw=black!75},
    lineonly/.style={line width=0.75pt, draw=black!75},
    lbl/.style={font=\scriptsize, text=black!80, inner sep=2pt}
]

\node[box, text width=2.95cm, minimum height=1.55cm, anchor=west] (search) at (0, 0) {
    \textbf{Moduli Search}\\[2pt]
    Optimize $C \in \cJ_{\mathrm{Higgs}}$\\
    for smooth $X,\, \hat{X}$
};

\coordinate (split) at (3.68, 0);

\node[algbox, text width=6.15cm, anchor=west] (alg) at (4.15, 0.92) {
    \textbf{Holomorphic Couplings (Algebraic)}\\[2pt]
    Cubic $I_{IJK}$ ($24$) \& Massey $M^{(4,5)}$ ($72$)
};

\node[pdebox, text width=1.74cm, anchor=west] (pde1) at (4.15, -0.92) {
    \textbf{Ricci-Flat}\\[2pt]
    $g_{\mathrm{CY}}$
};

\node[pdebox, text width=1.74cm, anchor=west] (pde2) at (6.55, -0.92) {
    \textbf{HYM}\\[2pt]
    $H_a$
};

\node[pdebox, text width=1.74cm, anchor=west] (pde3) at (8.95, -0.92) {
    \textbf{Harmonic}\\[2pt]
    $\nu_I^{\mathrm{NN}}$
};

\node[lbl, anchor=north] at (7.56, -1.62) {Matter \& singlet K\"ahler metrics $\cK_{I\bar{J}}$ ($32$ neural PDEs / seed)};

\coordinate (topmerge) at (12.42, 0.92);
\coordinate (botmerge) at (12.42, -0.92);
\coordinate (merge) at (12.42, 0);

\node[box, text width=3.15cm, minimum height=1.55cm, anchor=west] (phys) at (12.87, 0) {
    \textbf{Physical Yukawas}\\[2pt]
    $Y^{u,d,e,\nu}$ \& 2-loop RG\\
    $m_f,\, V_{\mathrm{CKM}},\, U_{\mathrm{PMNS}},\, J$
};

\draw[lineonly] (search.east) -- (split);
\draw[arrow] (split) |- (alg.west);
\draw[arrow] (split) |- (pde1.west);

\draw[arrow] (pde1.east) -- (pde2.west);
\draw[arrow] (pde2.east) -- (pde3.west);

\draw[lineonly] (alg.east) -- node[above=2pt, lbl] {$I_{IJK},\, M^{(4,5)}$} (topmerge) -- (merge);
\draw[lineonly] (pde3.east) -- node[above=2pt, lbl] {$\cK_{I\bar{J}}$} (botmerge) -- (merge);
\draw[arrow] (merge) -- (phys.west);

\end{tikzpicture}%
}
\caption{Overview of the calculation of quark, charged-lepton, and Dirac neutrino masses, CKM and PMNS mixing, and CP violation on CICY~2544 / $\ZZ_2$.}
\label{fig:pipeline_schematic}
\end{figure}

As in~\cite{Chervonyi:2026yukawa1}, searching $\cJ_{\mathrm{Higgs}}(\CC)$ directly with full neural network runs is too expensive, so we divide the calculation into three steps illustrated in Figure~\ref{fig:pipeline_schematic}:
\begin{enumerate}
  \item \emph{Moduli search on $\cJ_{\mathrm{Higgs}}$.} To obtain a jumping locus $\cJ_{\mathrm{Higgs}}(\CC)$ in cohomology, we need to require that the $\ZZ_2$-odd Koszul differential maps $D_{H_{u,ab}}(C)$ acquire a non-trivial kernel, $\det D_{H_{u,ab}}(C) = 0$, and we restrict our complex structure coefficient search to this locus. Across the $29$ physically independent continuous real parameters at fixed $t_{\mathrm{SUGRA}}$, we fit $13$ observables: all nine charged-fermion masses, four independent CKM parameters, and $\operatorname{sgn}(J_{\mathrm{CKM}}) = +1$. These $29$ parameters consist of $22$ real complex structure parameters on $\cJ_{\mathrm{Higgs}}(\CC)$, $\tan\beta$, and $6$ physical real parameters in $(\hat{v}^u, \hat{v}^d) \in \PP^2 \times \PP^2$, since two of the four relative Higgs phases are exact diagonal $U(1)^2$ family-rephasing redundancies of $\cK_Q$ and $\cK_U$ that leave all masses, $|V_{ij}|$, $J_{\mathrm{CKM}}$, and two-loop RGEs invariant. During the search we evaluate $I_{IJK}(C)$ via Eq.~\eqref{eq:exact_residue} and calibrate reference K\"ahler norms against smaller neural network runs.
  \item \emph{Smoothness and massive states.} At candidate points, we minimize the smallest singular value $\sigma_6(\dd P)$ of the $6 \times 16$ ambient Jacobian globally over $X$ to verify that the CY is smooth and stays away from conifold walls. We also check that $X$ avoids all 32 $g_{\mathrm{free}}$ ambient space fixed points, see Table~\ref{tab:ext_benchmarks}. In addition, we inspect the distance to other cohomology jumping loci, where vector-like $L_2$ states and color-triplets would become massless. At our benchmark point $C_\star$, the next-lightest vector-like states $\mathbf{10}_2 + \overline{\mathbf{10}}_2$ sit near $10^{14}\text{ GeV}$, while the three color-triplet pairs $(T_{u,ab}, \bar{T}_{d,ab})$ sit around $10^{14}\text{--}10^{15}\text{ GeV}$, see Table~\ref{tab:ext_benchmarks}. 
  
  Starting from pure two-loop MSSM running from $M_Z$ at $M_{\mathrm{SUSY}} = 3\text{ TeV}$, where $\alpha_{1,2,3}^{-1}(M_{\mathrm{GUT}}) \approx 25\text{--}26$, these one-loop thresholds pull $\alpha_{1,2,3}^{-1}(M_{\mathrm{GUT}})$ into the range $22\text{--}24$ (with heavy Higgs doublets below $M_{\mathrm{GUT}}$ partially offsetting the triplet shift in $\alpha_3^{-1} - \alpha_2^{-1}$). This agrees with our benchmark $\alpha_{\mathrm{GUT}}^{-1} = 24.3$ to within $3\%\text{--}6\%$ in $g_{\mathrm{GUT}}$ and slightly tightens the bound of Section~\ref{subsec:2544_kahler} to $\lambda \lesssim 0.56$, still easily satisfied at $\lambda \approx 0.45$. For dimension-five proton decay, because $S(U(1)^5)$ forces all three quark generations into $Q_3 Q_4 Q_5 L_I$, meeting the Super-Kamiokande bound $\tau(p \to K^+\bar{\nu}) > 5.9 \times 10^{33}\text{ yr}$~\cite{Super-Kamiokande:2014otb,PDG:2024} at these triplet scales favors heavy scalar superpartners: $m_{\tilde{q}} \gtrsim 10^2\text{ TeV}$ in a mini-split spectrum with $M_2 \ll m_{\tilde{q}}$ and $\cO(10^{-3})$ triplet Yukawas, rising toward $m_{\tilde{q}} \gtrsim 10^3\text{ TeV}$ for degenerate $M_2 \sim m_{\tilde{q}}$ or larger $\ZZ_2$-even triplet couplings, which sit orthogonal to the $\ZZ_2$-odd light doublets and are not suppressed by small $\hat{v}^{u,d}$ components. Shifting $M_{\mathrm{SUSY}}$ into this range changes two-loop fermion masses by only a few percent; alternatively, nearby points on $\cJ_{\mathrm{Higgs}}$ can have heavier triplets.
  \item \emph{Neural networks and RG running.} At the smooth point $(C_\star, t_{\mathrm{SUGRA}})$, whose physical Yukawas hold identically along $t_{\mathrm{phys}} = \lambda\, t_{\mathrm{SUGRA}}$, we train $32$ neural networks per seed on $10^6$ sampled points, split $90\%$ for training and $10\%$ for validation, using the full ambient monomial basis on every bundle (Appendix~\ref{app:ml_setup}). Stage~1 learns $g_{\mathrm{CY}} = g_{\mathrm{FS}} + \partial\bar{\partial}\phi_{\mathrm{sym}}$. Stage~2 trains three parallel networks for the basis bundles $(L_1, L_3, L_4)$ and builds all ten composite matter, Higgs, and singlet bundle metrics algebraically via Eq.~\eqref{eq:rank3_lattice}, enforcing pointwise bundle-metric neutrality across every cubic and quartic coupling. Stage~3 trains $28$ parallel networks per seed across three random seeds for $\nu_I^{\mathrm{NN}} = \nu_I^{\mathrm{ref}} + \bar{\partial}_X \sigma_I^{\mathrm{NN}}$: $18$ charged matter and Higgs zero modes and $10$ neutrino-sector bundle singlets ($S_{41,1..2}$, $S_{51,1..2}$, $S_{32,1..6}$). We then evaluate all $\cK_{I\bar{J}}$ blocks on an independent $10^6$-point test set, combine them with the exact algebraic cubic and quartic Massey couplings, and evolve $(Y^u, Y^d, Y^e, Y^\nu)$ at two loops to low energies at $M_{\mathrm{SUSY}} = 3\text{ TeV}$, $\alpha_{\mathrm{GUT}}^{-1} = 24.3$, and $\tan\beta \approx 28$ (Appendix~\ref{app:benchmarks}).
\end{enumerate}

\subsection{Charged fermion masses, CKM mixing and CP violation}
\label{subsec:2544_masses}

\begin{table}[t!]
\centering
\footnotesize
\setlength{\tabcolsep}{0pt}
\begin{tabular*}{\textwidth}{@{\extracolsep{\fill}}lccccc@{}}
\toprule
Observable & \thead{Reference\\($\phi\!=\!\beta\!=\!\sigma\!=\!0$)} & \thead{CY metric\\($g_{\mathrm{CY}}, H^{\mathrm{FS}}, \nu^{\mathrm{ref}}$)} & \thead{CY + HYM\\($g_{\mathrm{CY}}, H_I, \nu^{\mathrm{ref}}$)} & \thead{Full PDE\\($3$ seeds)} & \thead{Experiment\\PDG~\cite{PDG:2024}} \\
\midrule
$m_t^{\mathrm{pole}}$ [GeV] & $50.40$ & $83.38$ & $73.96$ & $177.85 \pm 0.21$ & $172.57 \pm 0.29$ \\
$m_c(m_c)$ [GeV] & $0.261$ & $0.660$ & $0.430$ & $1.635 \pm 0.005$ & $1.273 \pm 0.005$ \\
$m_u(2\text{ GeV})$ [MeV] & $0.09$ & $0.19$ & $0.20$ & $2.089 \pm 0.005$ & $2.16 \pm 0.07$ \\
$m_b(m_b)$ [GeV] & $0.045$ & $0.086$ & $0.104$ & $3.30 \pm 0.04$ & $4.183 \pm 0.007$ \\
$m_s(2\text{ GeV})$ [MeV] & $0.91$ & $1.64$ & $2.38$ & $108.2 \pm 1.8$ & $93.5 \pm 0.8$ \\
$m_d(2\text{ GeV})$ [MeV] & $0.030$ & $0.059$ & $0.119$ & $4.40 \pm 0.11$ & $4.70 \pm 0.07$ \\
$m_\tau$ [GeV] & $0.015$ & $0.029$ & $0.035$ & $1.503 \pm 0.028$ & $1.77693 \pm 0.00009$ \\
$m_\mu$ [MeV] & $0.42$ & $0.88$ & $2.37$ & $123.5 \pm 2.6$ & $105.6584$ \\
$m_e$ [MeV] & $0.007$ & $0.012$ & $0.017$ & $0.744 \pm 0.032$ & $0.51100$ \\
\midrule
$\mathrm{RMS}|\ln(m/m_{\mathrm{PDG}})|$ & $4.129$ & $3.521$ & $3.158$ & $0.195$ & -- \\
\bottomrule
\end{tabular*}
\caption{Quark and charged-lepton masses across the sequential approximation stages at $C_\star$, $t_{\mathrm{SUGRA}}$, and $\tan\beta = \valTanBeta$, compared with PDG~2024~\cite{PDG:2024}.}
\label{tab:main_masses}
\end{table}

\begin{figure}[t]
  \centering
  \includegraphics[width=\textwidth]{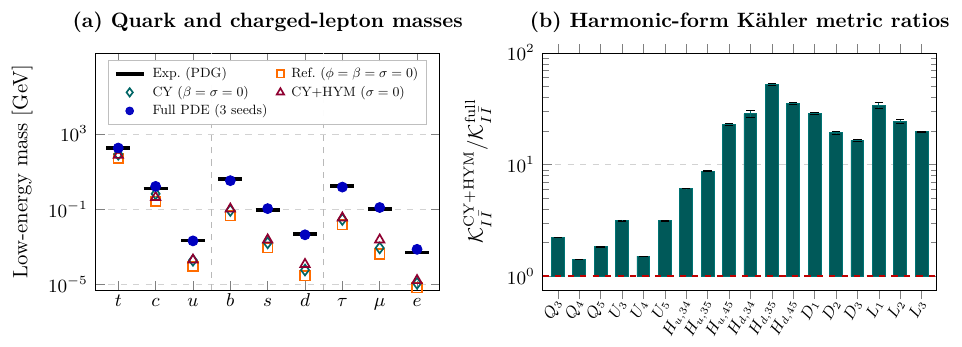}
  \caption{Fermion masses across the sequential approximation stages (a) and Stage~3 K\"ahler metric reduction ratios across all $18$ zero modes (b).}
  \label{fig:fermion_spectrum}
\end{figure}

Table~\ref{tab:main_masses} and Figure~\ref{fig:fermion_spectrum} show the nine charged-fermion masses across the sequential approximation stages, with uncertainties given by the standard deviation across three independent seeds on the $10^6$-point test set. Across the three seeds, the learned CY metric matches the topological volume $\cV_X \approx 208$ to within $0.2\%$. Passing to the learned harmonic forms $\nu_I^{\mathrm{NN}}$ lowers every diagonal K\"ahler entry relative to $(g_{\mathrm{CY}}, H_I)$ as required by Hodge orthogonality~\cite{Chervonyi:2026yukawa1}, reducing the norms by more than an order of magnitude on the $L_{12}$ zero modes and down-type Higgs bundles (Figure~\ref{fig:fermion_spectrum}b and Table~\ref{tab:ext_spectrum}). Both $3 \times 3$ Hermitian blocks $\cK_D$ and $\cK_L$ stay well conditioned with condition numbers around $21\text{--}22$.

Comparing the columns of Table~\ref{tab:main_masses} demonstrates the importance of Stage~3. Evaluating Eq.~\eqref{eq:sugra_yukawa} in the reference basis ($\phi = \beta = \sigma = 0$), with $g_{\mathrm{CY}}$ alone, or with $(g_{\mathrm{CY}}, H_I)$ before harmonic projection gives $\mathrm{RMS}|\ln(m/m_{\mathrm{PDG}})| > 3$. This approximation would result in a top quark mass below $85\text{ GeV}$ and suppresses all six down-type quarks and charged leptons by more than an order of magnitude because of large $\bar{\partial}_X$-exact components in the reference forms. Including $\nu_I^{\mathrm{NN}}$ removes these exact components and reduces the RMS log-mass error to $0.20$, comparable to omitted $\cO(\alpha')$ and supersymmetric threshold corrections. The top mass $m_t^{\mathrm{pole}} \approx 178\text{ GeV}$ is close to experiment, and the spread across seeds stays below $5\%$ for all nine fermions alongside roughly $0.3\%$ Monte Carlo error. This seed spread measures initialization variance and provides a tight variational upper bound on $\cK_{D_1}$ and $\cK_{L_1}$. At $\tan\beta \approx 28$, standard one-loop $\tan\beta$-enhanced supersymmetric threshold corrections $\Delta_b$~\cite{Hall:1993gn}, omitted here before fixing the soft-breaking spectrum, typically shift $m_b$ by $15\%\text{--}30\%$, covering the remaining gap between our $m_b(m_b) \approx 3.3\text{ GeV}$ and the experimental $4.2\text{ GeV}$.

Two geometric effects drive the mass hierarchies. In the up-quark sector, the large holomorphic residue hierarchy between the two $H_{u,34}$ channels in Table~\ref{tab:ext_repro} already creates the top--charm splitting within the dominant $H_{u,34}$ alignment ($\hat{v}^u_{34} \approx 1$). In the down-quark and charged-lepton sectors, the opposite $\ZZ_2$ parities of $d^c_I \in H^1_+(X, L_{12})$ and $L_I \in H^1_-(X, L_{12})$ give GUT-scale Yukawa ratios $Y_b / Y_\tau \approx 0.67$, $Y_s / Y_\mu \approx 0.23$, and $Y_d / Y_e \approx 1.6$, reproducing the Georgi--Jarlskog pattern~\cite{Georgi:1979df} ($m_s < m_\mu$ alongside $m_d > m_e$) directly from equivariant cohomology.

\begin{table}[t!]
\centering
\scriptsize
\renewcommand{\arraystretch}{1.15}
\setlength{\tabcolsep}{0pt}
\begin{tabular*}{\textwidth}{@{\extracolsep{\fill}}lcc@{\hspace{14pt}}lcc@{}}
\toprule
\multicolumn{3}{c}{\textbf{Quark sector: $V_{\mathrm{CKM}}(M_Z)$}} & \multicolumn{3}{c}{\textbf{Lepton sector: $U_{\mathrm{PMNS}}(M_Z)$ (Branch A, NO)}} \\
\cmidrule(r{14pt}){1-3} \cmidrule{4-6}
Observable & Full PDE ($3$ seeds) & PDG~2024~\cite{PDG:2024} & Observable & Full PDE ($3$ seeds) & NuFIT~6.0 ($3\sigma$)~\cite{Esteban:2024eli} \\
\midrule
$|V_{ud}|$ & $0.97564 \pm 0.00063$ & $0.97435 \pm 0.00016$ & $|U_{e1}|$ & $0.8225 \pm 0.0043$ & $0.801\text{--}0.842$ \\
$|V_{us}|$ & $0.2193 \pm 0.0028$ & $0.22501 \pm 0.00068$ & $|U_{e2}|$ & $0.5489 \pm 0.0056$ & $0.519\text{--}0.580$ \\
$|V_{ub}|$ & $0.00447 \pm 0.00019$ & $0.003732^{+0.000090}_{-0.000085}$ & $|U_{e3}|$ & $0.1488 \pm 0.0027$ & $0.142\text{--}0.155$ \\
$|V_{cd}|$ & $0.2193 \pm 0.0028$ & $0.22487 \pm 0.00068$ & $|U_{\mu 1}|$ & $0.3246 \pm 0.0094$ & $0.252\text{--}0.501$ \\
$|V_{cs}|$ & $0.9749 \pm 0.0006$ & $0.97349 \pm 0.00016$ & $|U_{\mu 2}|$ & $0.6598 \pm 0.0064$ & $0.496\text{--}0.680$ \\
$|V_{cb}|$ & $0.0381 \pm 0.0008$ & $0.04183^{+0.00079}_{-0.00069}$ & $|U_{\mu 3}|$ & $0.6776 \pm 0.0108$ & $0.652\text{--}0.756$ \\
$|V_{td}|$ & $0.00712 \pm 0.00019$ & $0.00858^{+0.00019}_{-0.00017}$ & $|U_{\tau 1}|$ & $0.4669 \pm 0.0013$ & $0.276\text{--}0.518$ \\
$|V_{ts}|$ & $0.0377 \pm 0.0008$ & $0.04111^{+0.00077}_{-0.00068}$ & $|U_{\tau 2}|$ & $0.5131 \pm 0.0143$ & $0.485\text{--}0.673$ \\
$|V_{tb}|$ & $0.99927 \pm 0.00003$ & $0.999118^{+0.000029}_{-0.000034}$ & $|U_{\tau 3}|$ & $0.7201 \pm 0.0095$ & $0.637\text{--}0.743$ \\
$J_{\mathrm{CKM}}$ [$10^{-5}$] & $+3.10 \pm 0.20$ & $+3.12^{+0.13}_{-0.12}$ & $J_{\mathrm{PMNS}}$ [$10^{-2}$] & $-1.03 \pm 0.04$ & $-1.8^{+2.3}_{-1.1}$ \\
\bottomrule
\end{tabular*}
\caption{Quark CKM moduli and $J_{\mathrm{CKM}}$ (left) alongside Dirac neutrino PMNS moduli and $J_{\mathrm{PMNS}}$ on Branch~A with normal ordering (right), both evolved at two loops to $M_Z$ and compared with PDG~2024~\cite{PDG:2024} and NuFIT~6.0 (IC24+SK)~\cite{Esteban:2024eli} ($3\sigma$ intervals for $|U_{\alpha i}|$ and $1\sigma$ range for $J_{\mathrm{PMNS}}$ from $\delta_{\mathrm{CP}} = 212^\circ{}^{+26^\circ}_{-41^\circ}$).}
\label{tab:main_flavor}
\end{table}

\begin{figure}[t]
  \centering
  \includegraphics[width=\textwidth]{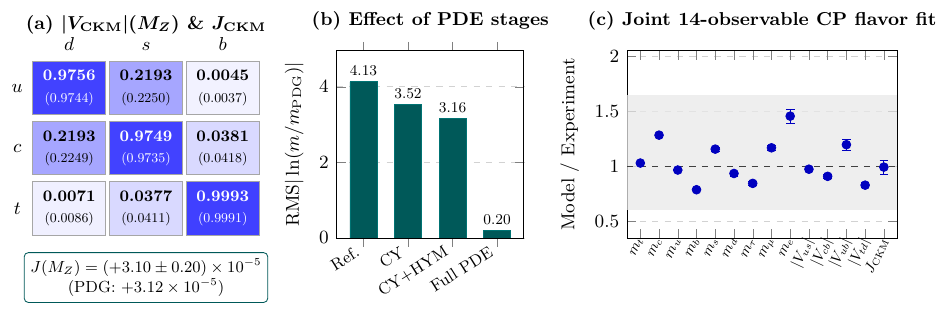}
  \caption{CKM matrix and $J_{\mathrm{CKM}}$ (a), nine-fermion RMS error across stages (b), and predicted-to-PDG ratios (c) at $C_\star$.}
  \label{fig:ckm_flavor}
\end{figure}

Table~\ref{tab:main_flavor} (left) and Figure~\ref{fig:ckm_flavor} present the CKM mixing matrix and the quark Jarlskog invariant at $C_\star$. The complex jumping locus $\cJ_{\mathrm{Higgs}}(\CC)$, with $\max_k |\operatorname{Im} C_k| / \|C_\star\|_2 \approx 0.02$, reproduces all nine CKM moduli together with $J_{\mathrm{CKM}}(M_Z) \approx 3.1 \times 10^{-5}$, matching the PDG~2024 global fit~\cite{PDG:2024} within one standard deviation. If we replaced $(\hat{v}^u, \hat{v}^d)$ by their real moduli $(|\hat{v}^u|, |\hat{v}^d|)$, we would retain $98\%$ of $J_{\mathrm{CKM}}(M_{\mathrm{GUT}})$ across the three seeds, showing that CP violation at $C_\star$ originates from $\operatorname{Im} C_k$.

\subsection{Neutrino couplings, PMNS mixing, and Type-I seesaw}
\label{subsec:2544_neutrinos_results}

At the renormalizable level ($\langle S\rangle = 0$), the nine charged-fermion masses, CKM matrix, and $J_{\mathrm{CKM}}$ above are obtained with strictly massless neutrinos, mirroring the Standard Model where neutrino masses require higher-dimensional or Majorana extensions. We evaluate the higher-order neutrino couplings at the exact same benchmark point $(C_\star, t_{\mathrm{SUGRA}})$ and light Higgs alignment $(\hat{v}^u, \hat{v}^d)$ of Table~\ref{tab:ext_benchmarks}, without retuning any complex structure, K\"ahler, or Higgs parameter. As established in Section~\ref{subsec:2544_neutrinos}, turning on the six $U(1)_2$-charged bundle singlets $S_{32,m} \in H^1_+(\hat{X}, L_3 \otimes L_2^*)$ ($m = 1, \dots, 6$) along the Higgs-decoupling $D$-flat cone~\eqref{eq:full_dflat_cone} generates the quartic Dirac superpotential couplings~\eqref{eq:quartic_dirac} to the right-handed neutrino candidates $S_{41,\alpha}$ ($\alpha = 1, 2$) and $S_{51,\beta}$ ($\beta = 1, 2$). Factoring out the overall canonical singlet scale $\epsilon_S := \|\langle S_{32}\rangle\|_{\cK} / M_{\mathrm{KK}}$ and writing the canonically normalized $S_{32}$ direction as $\hat{s}_{32} = \cK_{S_{32}}^{1/2} s_{32}$ with $\|\hat{s}_{32}\|_2 = 1$, the holomorphic quartic Dirac coupling matrices in the two $H_u$ channels read
\begin{equation}
\begin{aligned}
  \big(Y^{\nu,(4)}_{\mathrm{hol}}(s_{32})\big)_{I\alpha} &= g_{\mathrm{GUT}}\,c_\Omega\,\hat{v}^u_{34}\,\cK_{H_{u,34}}^{-1/2} \sum_{m=1}^6 s_{32,m}\, M^{(4)}_{m\alpha I}(C_\star)\,, \\
  \big(Y^{\nu,(5)}_{\mathrm{hol}}(s_{32})\big)_{I\beta} &= g_{\mathrm{GUT}}\,c_\Omega\,\hat{v}^u_{35}\,\cK_{H_{u,35}}^{-1/2} \sum_{m=1}^6 s_{32,m}\, M^{(5)}_{m\beta I}(C_\star)\,,
\end{aligned}
  \label{eq:ynu_hol_explicit}
\end{equation}
where $M^{(4)}_{m\alpha I}(C_\star)$ and $M^{(5)}_{m\beta I}(C_\star)$ are the exact gauge-invariant amplitudes of Appendix~\ref{app:subsec:massey}, and 
\begin{equation}
    c_\Omega := \frac{g_{\mathrm{GUT}}}{8\,|\Gamma|^{3/2}\sqrt{6\,I_\Omega(C)}}
\end{equation}
is the supergravity prefactor in~\eqref{eq:sugra_yukawa}.

Cubic singlet $F$-flatness along either chiral branch of Eq.~\eqref{eq:full_dflat_cone} constrains the six-component VEV direction $s_{32} \in \CC^6$ to lie on the complex quartic determinantal locus
\begin{equation}
  \det \kappa^{(4)}(s_{32}) = \det\!\left(\sum_{m=1}^6 s_{32,m}\,\kappa^{(4)}_m\right) = 0\,, \qquad
  \det \kappa^{(5)}(s_{32}) = \det\!\left(\sum_{m=1}^6 s_{32,m}\,\kappa^{(5)}_m\right) = 0\,.
  \label{eq:s32_fflat}
\end{equation}
On Branch~A ($\langle S_{24}\rangle = \langle S_{53}\rangle = 0$), the null vector $\langle S_{25}\rangle^{\mathsf{T}} \kappa^{(5)}(s_{32}) = 0$ fixes the heavy combination of $S_{51}$ that pairs with $S_{12}$ via Eq.~\eqref{eq:s12_decoupling}, projecting onto the orthogonal canonical unit vector $\hat{u}^{(5)}_{\mathrm{light}} \in \CC^2$ and leaving the three light right-handed neutrinos $\nu^c_{1,2,3} = (\hat{S}_{41,1}, \hat{S}_{41,2}, \hat{u}^{(5)}_{\mathrm{light}} \cdot \hat{S}_{51})$. On Branch~B ($\langle S_{25}\rangle = \langle S_{43}\rangle = 0$), the roles of $S_{41}$ and $S_{51}$ interchange, projecting out one combination of $S_{41}$ and leaving $\nu^c_{1,2,3} = (\hat{u}^{(4)}_{\mathrm{light}} \cdot \hat{S}_{41}, \hat{S}_{51,1}, \hat{S}_{51,2})$. Canonically normalizing $L_{1..3}$, $S_{41}$, and $S_{51}$ with the learned harmonic K\"ahler metrics yields the $3 \times 3$ GUT-scale physical Dirac Yukawa coupling 
\begin{equation}
  \Lambda_{\mathrm{Dir}}^{(A)}(s_{32}) = \cK_L^{-1/2}\Big[\,Y^{\nu,(4)}_{\mathrm{hol}}(s_{32})\,\big(\cK_{S_{41}}^{-1/2}\big)^{\mathsf{T}},\;\;
  Y^{\nu,(5)}_{\mathrm{hol}}(s_{32})\,\big(\cK_{S_{51}}^{-1/2}\big)^{\mathsf{T}}\hat{u}^{(5)}_{\mathrm{light}}\,\Big]\,,
  \label{eq:lambda_dir_phys}
\end{equation}
in units of $\epsilon_S$, with $Y^\nu(M_{\mathrm{GUT}}) = \epsilon_S\,\Lambda_{\mathrm{Dir}}(s_{32})$ and the analogous expression for Branch~B. Modulo overall phase and scale $\epsilon_S$, the two complex $F$-flatness conditions~\eqref{eq:s32_fflat} leave $6$ real dimensionless parameters in $[s_{32}] \in \PP^5$ for the four well-measured oscillation observables $(\sin^2\theta_{12}, \sin^2\theta_{23}, \sin^2\theta_{13}, r_{\Delta m^2})$ and the Dirac CP phase $\delta_{\mathrm{CP}}$. Because $\delta_{\mathrm{CP}}$ is not yet pinned down experimentally in normal ordering and sweeps $[0^\circ, 360^\circ)$ continuously along this $F$-flat locus, we evaluate our benchmark at the NuFIT~6.0 (IC24+SK) global best fit~\cite{Esteban:2024eli} ($\delta_{\mathrm{CP}} = 212^\circ{}^{+26^\circ}_{-41^\circ}$), see Appendix~\ref{app:subsec:rg_matching} for details.

\begin{table}[t!]
\centering
\scriptsize
\renewcommand{\arraystretch}{1.14}
\setlength{\tabcolsep}{0pt}
\begin{tabular*}{\textwidth}{@{\extracolsep{\fill}}lccccccccc@{}}
\toprule
Stage / Branch & $\chi^2_4$ & $\sin^2\theta_{12}$ & $\sin^2\theta_{23}$ & $\sin^2\theta_{13}$ & $r_{\Delta m^2}$ & \thead{$J_{\mathrm{PMNS}}$\\$[\times 10^{-2}]$} & \thead{$\sum m_\nu$\\$[\text{meV}]$} & $\lambda_{\mathrm{Dir}}(M_{\mathrm{GUT}})$ & $\epsilon_S$ \\
\midrule
\multicolumn{10}{@{}l}{\textit{Four-stage PDE ablation at fixed learned $F$-flat $\langle S_{32}\rangle$ (Branch~A, NO)}} \\
Ref.\ ($\phi=\beta=\sigma=0$) & $2{,}327$ & $0.4037$ & $0.0464$ & $0.01523$ & $0.00081$ & $-1.19$ & $51.6$ & $5.50 \times 10^{-6}$ & $3.87 \times 10^{-8}$ \\
CY ($g_{\mathrm{CY}}, H^{\mathrm{FS}}, \nu^{\mathrm{ref}}$) & $2{,}085$ & $0.3920$ & $0.0626$ & $0.02164$ & $0.00103$ & $-1.45$ & $51.8$ & $1.10 \times 10^{-5}$ & $1.99 \times 10^{-8}$ \\
CY+HYM ($g_{\mathrm{CY}}, H_I, \nu^{\mathrm{ref}}$) & $2{,}501$ & $0.2924$ & $0.1928$ & $0.04321$ & $0.00728$ & $-2.13$ & $54.5$ & $7.69 \times 10^{-6}$ & $2.82 \times 10^{-8}$ \\
\textbf{Full PDE (Branch~A, NO)} & $2.27$ & $0.3081$ & $0.4696$ & $0.02214$ & $0.02978$ & $-1.03$ & $59.3$ & $2.36 \times 10^{-3}$ & $1.28 \times 10^{-10}$ \\
\midrule
\multicolumn{10}{@{}l}{\textit{Full PDE across $F$-flat chiral branches and mass orderings}} \\
Branch~A, IO (RG/seed-sens.) & $26.1$ & $0.3054$ & $0.5649$ & $0.02239$ & $0.03062$ & $-0.71$ & $99.0$ & $1.66 \times 10^{-3}$ & $1.80 \times 10^{-10}$ \\
\textbf{Branch~B, NO} & $2.68$ & $0.3075$ & $0.4684$ & $0.02215$ & $0.02984$ & $-2.69$ & $59.2$ & $3.44 \times 10^{-4}$ & $8.75 \times 10^{-10}$ \\
Branch~B, IO ($>16\sigma$ excl.) & $257$ & $0.3045$ & $0.7335$ & $0.02436$ & $0.02994$ & $+0.62$ & $114.2$ & $7.22 \times 10^{-5}$ & $4.27 \times 10^{-9}$ \\
\midrule
NuFIT~6.0 (NO)~\cite{Esteban:2024eli} & -- & $0.308(12)$ & $0.470^{+17}_{-13}$ & $0.0222(6)$ & $0.0298(8)$ & $-1.8^{+2.3}_{-1.1}$ & $< 72$~\cite{DESI:2024mwx} & -- & -- \\
\bottomrule
\end{tabular*}
\caption{Dirac neutrino observables, $\lambda_{\mathrm{Dir}}(M_{\mathrm{GUT}})$, and $\epsilon_S$ at $M_Z$ across PDE stages, chiral branches, and mass orderings, compared with NuFIT~6.0~\cite{Esteban:2024eli} and DESI+CMB~\cite{DESI:2024mwx}. The viable normal-ordered Full PDE solutions are highlighted in bold.}
\label{tab:main_neutrino}
\end{table}

\begin{figure}[t]
  \centering
  \includegraphics[width=\textwidth]{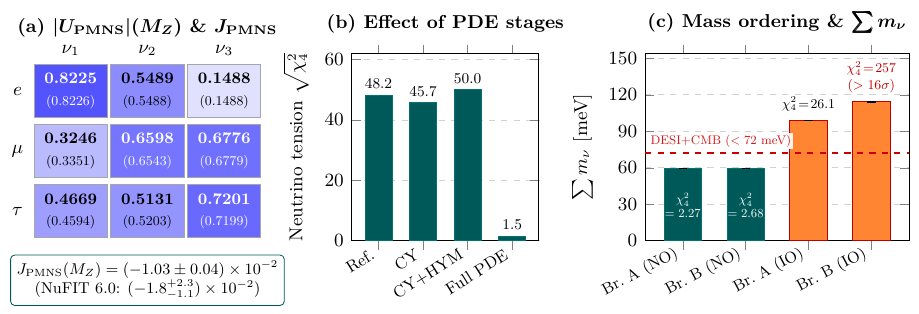}
  \caption{PMNS matrix and $J_{\mathrm{PMNS}}$ at $M_Z$ on Branch~A (a), neutrino oscillation tension $\sqrt{\chi^2_4}$ across PDE stages at fixed $F$-flat $\langle S_{32}\rangle$ (b), and neutrino mass sum $\sum m_\nu$ across chiral branches and mass orderings compared with the DESI+CMB upper bound~\cite{DESI:2024mwx} (c).}
  \label{fig:pmns_flavor}
\end{figure}

Table~\ref{tab:main_flavor} (right), Table~\ref{tab:main_neutrino}, and Figure~\ref{fig:pmns_flavor} summarize the exact pure-Dirac neutrino masses, PMNS mixing matrix, and leptonic Jarlskog invariant $J_{\mathrm{PMNS}}(M_Z) = \operatorname{Im}(U_{e2} U_{\mu 3} U_{e3}^* U_{\mu 2}^*)$ compared consistently with NuFIT~6.0 (IC24+SK)~\cite{Esteban:2024eli}, followed by the Type-I seesaw analysis across generic $\cO(1)$ instanton Pfaffians. We quantify agreement with NuFIT~6.0~\cite{Esteban:2024eli} via the four-observable chi-squared 
\begin{equation}
    \chi^2_4 := \sum_O (O - O_{\mathrm{exp}})^2 / \sigma_O^2\,,\qquad O \in \{\sin^2\theta_{12}, \sin^2\theta_{23}, \sin^2\theta_{13}, r_{\Delta m^2}:= \Delta m^2_{21} / |\Delta m^2_{3\ell}|\}\,.
\end{equation}
Four main physical conclusions emerge:
\begin{enumerate}[label=(\roman*)]
  \item \emph{Exact quartic Dirac realization of PMNS mixing and leptonic CP phase.} Along the $F$-flat locus~\eqref{eq:s32_fflat}, both chiral branches reproduce all four well-measured neutrino oscillation observables ($\sin^2\theta_{12}$, $\sin^2\theta_{23}$, $\sin^2\theta_{13}$, and $r_{\Delta m^2} := \Delta m^2_{21} / |\Delta m^2_{3\ell}|$) for normal ordering (NO): at a single shared $F$-flat direction across all three neural-network seeds, the three-seed mean observables match NuFIT~6.0 (IC24+SK)~\cite{Esteban:2024eli} to $\chi^2_4 = \valNuChiSqAMean$ on Branch~A ($\valNuChiSqBMean$ on Branch~B), while the per-seed average $\chi^2_4 = \valNuChiSqA$ ($\valNuChiSqB$ on Branch~B) reflects the $1.8\%\text{--}2.9\%$ neural-network seed variance of $\cK_{S_{41}}, \cK_{S_{51}}, \cK_{S_{32}}$. All nine PMNS moduli $|U_{\alpha i}|(M_Z)$ and the benchmark CP invariant $J_{\mathrm{PMNS}}(M_Z) = \valNuJpmnsA$ ($\delta_{\mathrm{CP}} \approx \valNuDeltaA^\circ$) sit right at the global best fit. Whereas diagonal $\cK_Q$ enforces small CKM angles in the quark sector, the non-diagonal $3 \times 3$ Hermitian block $\cK_L$ on $L_{12}$ together with the six-dimensional $S_{32}$ coupling space naturally generates large PMNS mixing and $\cO(1)$ leptonic CP phases.
  \item \emph{Normal ordering favored over inverted ordering.} Even with the same six real $F$-flat parameters, inverted ordering (IO) on Branch~B is excluded at more than $\valNuSigBIOFloor\sigma$ purely from the four well-measured oscillation parameters ($\chi^2_4 = \valNuChiSqBIO$, $\sin^2\theta_{23} = \valNuSsqTwThBIO$, $\sum m_\nu = \valNuSumBIO\text{ meV}$) because the single surviving $S_{41}$ right-handed neutrino column carries the dominant $H_{u,34}$ coupling ($\hat{v}^u_{34} \approx 1 \gg |\hat{v}^u_{35}| \approx 0.015$), forcing a single heavy mass eigenstate $m_3 \gg m_{1,2}$ rather than two quasi-degenerate heavy states. On Branch~A, two $S_{41}$ states survive so IO can be tuned, yet normal ordering is strongly favored on three independent grounds: (a) $\valNuRandNoPct$ of random $F$-flat draws on Branch~A yield mass ratios closer to NO than IO; (b) NO sits at the minimal cosmological mass sum $\sum m_\nu = \valNuSumA\text{ meV}$ ($(m_1, m_2, m_3) = (\valNuMOneA, \valNuMTwoA, \valNuMThreeA)\text{ meV}$), comfortably below cosmological bounds such as $\sum m_\nu < 72\text{ meV}$ from DESI+CMB~\cite{DESI:2024mwx}, whereas Branch~A IO requires $\sum m_\nu = \valNuSumAIO\text{ meV}$ (Figure~\ref{fig:pmns_flavor}c); and (c) NO is stable under both neural-network seed variations ($\chi^2_4(M_Z) = \valNuChiSqA$) and two-loop RG evolution ($\chi^2_4(M_{\mathrm{GUT}}) = \valNuChiSqAGUT$), whereas at a fixed $F$-flat direction across the three seeds the quasi-degenerate IO spectrum exhibits strong sensitivity to both $\sim 2\%$ K\"ahler-metric perturbations ($\chi^2_4(M_Z) = \valNuChiSqAIO$) and two-loop RG running ($\chi^2_4(M_{\mathrm{GUT}}) = \valNuChiSqAIOGUT$).
  \item \emph{Essential role of Stage~3 harmonic projection on singlets.} Just as $L_{12}$ and $H_d$ carry large $\bar{\partial}_X$-exact pieces in the Koszul reference basis (Table~\ref{tab:ext_spectrum}), the ten singlet reference forms (in particular $S_{32} = \cO_X(-2,-1,-1,-3,-2,3,3)$, which shares the $M_I = 14{,}400$ ambient complexity of $L_{12}$) undergo $\valNuDropRange$ K\"ahler norm reductions under Stage~3. Projecting out these exact pieces lifts the canonical Dirac coupling $\lambda_{\mathrm{Dir}} := \sigma_{\max}(\Lambda_{\mathrm{Dir}})$ by more than two orders of magnitude, from $\valNuLamCYHYM$ at CY+HYM to $\lambda_{\mathrm{Dir}}(M_{\mathrm{GUT}}) = \valNuLamA$ on Branch~A (random $F$-flat median $\valNuLamMedA$), and rotates the lepton and neutrino bases by $\cO(1)$ angles, reducing $\chi^2_4$ at fixed $s_{32}$ from $\valNuChiSqCYHYM$ to $\valNuChiSqA$ (Table~\ref{tab:main_neutrino} and Figure~\ref{fig:pmns_flavor}b). In the pure Dirac regime, matching $\Delta m^2_{31}$ requires hierarchically small singlet VEVs $\epsilon_S = \valNuEpsA$ on Branch~A ($\valNuEpsB$ on Branch~B).
  \item \emph{Type-I seesaw at the Higgs-decoupling scale with generic $\cO(1)$ instanton Pfaffians.} While the pure Dirac calculation above uses no $\cO(1)$ prefactor assumptions, its small scale $\epsilon_S \sim 10^{-10}$ sits well below the singlet VEVs $\epsilon_S \sim 10^{-2}$ needed to decouple both heavy Higgs pairs near $M_{\mathrm{GUT}}$ in Eq.~\eqref{eq:higgs_mass_matrix_3x3}. To test the Type-I seesaw directly using our exact Dirac Yukawa matrix $m_D = \epsilon_S\,\Lambda_{\mathrm{Dir}}(s_{32})\,v_u$ without knowing the exact worldsheet-instanton Pfaffians, we form the effective Majorana neutrino mass matrix $M_\nu^{\mathrm{eff}} = -m_D M_R^{-1} m_D^{\mathsf{T}}$ using the leading even-charge instanton scalings of Section~\ref{subsec:2544_neutrinos} ($e^{-2\pi\lambda(2t_2)}\epsilon_S^4 M_{\mathrm{KK}}$ on the $S_{41}^2$ and $S_{51}^2$ blocks and $e^{-2\pi\lambda(t_2+t_4)}\epsilon_S^5 M_{\mathrm{KK}}$ on $S_{41} S_{51}$ at $\lambda = 0.50$) multiplied by random $\cO(1)$ complex symmetric holomorphic Pfaffian matrices ($\cC\cN(0,1)$ entries). Crucially, when $S_{41}$ is integrated out in $M_\nu^{\mathrm{eff}}$, its K\"ahler metric $\cK_{S_{41}}$ cancels identically, leaving only the exact holomorphic Massey amplitudes, the light-field K\"ahler metrics, and the holomorphic Pfaffians. Across $50$ random $\cO(1)$ Pfaffian matrices, adjusting only the $F$-flat direction $s_{32}$ and the singlet scale $\epsilon_S$ reproduces all four NuFIT~6.0 oscillation parameters to $\chi^2_4 < 1$ in $90\%$ of draws on Branch~A and $80\%$ on Branch~B for normal ordering, with $\sum m_\nu \approx 59\text{ meV}$, full leptonic CP coverage, and stability across neural-network seeds. On Branch~A, the required singlet scale is $\epsilon_S \approx 0.01$, precisely where both heavy Higgs pairs decouple near $M_{\mathrm{GUT}}$ while non-split bundle deformations remain at the percent level. By contrast, inverted ordering remains excluded across all $50$ draws on Branch~B and exceeds cosmological mass bounds with strong seed sensitivity on Branch~A. Thus, although individual Pfaffians shift the PMNS observables at a fixed $s_{32}$, realistic normal-ordered neutrino masses and mixing emerge naturally from our exact Dirac couplings for generic $\cO(1)$ Pfaffians.
\end{enumerate}

\section{Conclusions}
\label{sec:conclusions}

In this paper, we extended our study of tree-level fermion mass hierarchies in smooth $E_8 \times E_8$ heterotic line bundle models~\cite{Chervonyi:2026yukawa1} from the $h^{1,1}(X) \le 6$ databases to all $138$ free quotients across $103$ CICYs up to $h^{1,1}(X) = 7$. The $S(U(1)^5)$ selection rules restricted every split model at $h^{1,1}(X) \le 6$ with $\rk Y^u = 3$ to $\rk Y^d \le 1$, and we found that no model up to $h^{1,1}(X) = 7$ supports three triplet-free Higgs pairs at generic complex structure. Requiring simultaneously $\rk Y^u = \rk Y^d = \rk Y^e = 3$ with minimal Higgs content, individually $\Gamma$-equivariant line bundles, bounded charges, and no vector-like exotics singles out a unique smooth compactification up to ambient $\PP^1$ permutations: a freely acting $\ZZ_2$ quotient of CICY~2544 in $(\PP^1)^5 \times (\PP^2)^2$.

In addition to full tree-level Yukawa rank, the line bundle choice on CICY~2544 / $\ZZ_2$ has four notable phenomenological consequences. First, separating the quark doublets $Q_{3,4,5}$ across three bundles keeps $\cK_Q$ diagonal and allows $Y^u$ and $Y^d$ to align, resulting in small CKM mixings. In contrast, having all three lepton doublets arise from the same bundle $L_{12}$ avoids this alignment and permits large leptonic mixing. Second, the Green--Schwarz anomalous symmetry $U(1)_\chi$ acquires a heavy St\"uckelberg mass and survives perturbatively as an exact matter R-parity. This symmetry forbids all dimension-four baryon- and lepton-number-violating operators and keeps neutrinos perturbatively massless at the split locus; built-in right-handed neutrinos then generate meV-scale masses either directly via quartic Dirac couplings or via a seesaw mechanism driven by even-charge worldsheet instantons, provided odd-degree instanton prefactors vanish. Third, $S(U(1)^5)$ invariance suppresses dimension-five proton decay by forcing all three quark generations into the leading operator. Fourth, the $\ZZ_2$ hypercharge Wilson line places $d^c_I$ and $L_I$ in opposite parity eigenspaces of $H^1(X, L_{12})$, breaking tree-level $SU(5)$ down-lepton relations across all three generations. 

Combining exact algebraic integration of the holomorphic cubic and quartic superpotential couplings on the complexified Higgs locus $\cJ_{\mathrm{Higgs}}(\CC)$ with multi-seed neural network solutions for the Ricci-flat CY metric, slope-zero HYM bundle metrics, and all $28$ harmonic $(0,1)$-forms ($18$ charged/Higgs modes and $10$ neutrino-sector singlets) along a slope-zero K\"ahler ray in the weakly coupled supergravity regime, we compute the physical GUT-scale Yukawa matrices and run them to low energies at two loops. At the renormalizable level, without assuming any $\cO(1)$ prefactors, this reproduces all nine charged-fermion masses with an RMS log-mass error of $\valRmsNN$, realistic CKM mixing, and quark CP violation $J_{\mathrm{CKM}} \approx 3.1 \times 10^{-5}$, while keeping all three neutrinos strictly massless as in the Standard Model. Evaluating the quartic couplings to the six $S_{32}$ bundle moduli exactly yields rank-three Dirac neutrino Yukawas that reproduce normal-ordered neutrino masses with $\sum m_\nu \approx \valNuSumA\text{ meV}$, well within cosmological bounds~\cite{DESI:2024mwx}, the full PMNS matrix, and leptonic CP violation, though requiring hierarchically small singlet VEVs $\epsilon_S \sim 10^{-10}$. Finally, combining these exact Dirac couplings with generic $\cO(1)$ holomorphic Pfaffian prefactors for the even-charge worldsheet-instanton Majorana masses realizes a Type-I seesaw at the natural Higgs-decoupling scale $\epsilon_S \approx 0.01$ (where both heavy Higgs pairs decouple near $M_{\mathrm{GUT}}$ and non-split bundle corrections remain at the percent level), reproducing NuFIT~6.0 normal-ordered neutrino oscillations and $\sum m_\nu \approx 58.8\text{ meV}$ without tuning.

Forty years after the seminal paper~\cite{candelas1985vacuum}, this provides the first quantitative, first-principles demonstration that the full fermion flavor sector of the MSSM, from the three-generation chiral spectrum to all twelve fermion mass hierarchies, CKM and PMNS mixing, and quark and leptonic CP violation, can be realized directly from a smooth heterotic Calabi--Yau string compactification.

\section*{Outlook}
Several directions remain open toward a fully stabilized heterotic Standard Model vacuum. First, as in~\cite{Chervonyi:2026yukawa1}, we selected scalar VEVs, i.e., the complex structure moduli $C_\star$, the K\"ahler moduli $\lambda\,t_{\mathrm{SUGRA}}$, the light Higgs directions $(\hat{v}^u, \hat{v}^d)$, and the bundle moduli direction $\langle S_{32}\rangle$ phenomenologically. Embedding them into dynamical moduli stabilization combining holomorphic Chern--Simons and bundle-singlet $F$-terms along the $D$-flat cone~\eqref{eq:full_dflat_cone} with hidden-sector gaugino condensation~\cite{Anderson:2010,Anderson:2011,Cicoli:2013,Ashmore:2018} is an important next step. Second, while we have computed the quartic Dirac neutrino couplings exactly and verified that typical $\cO(1)$ Pfaffians yield realistic Type-I seesaw spectra in $90\%$ of random draws at $\epsilon_S \sim 10^{-2}$, obtaining an exact first-principles seesaw prediction requires computing the moduli-dependent worldsheet-instanton Pfaffian prefactors entering $M_R$, which remain unknown on general compact Calabi--Yau threefolds beyond Beasley--Witten vanishing analyses~\cite{Beasley:2003fx,Buchbinder:2017azb,Buchbinder:2019hyb,Buchbinder:2019eal} and D-instanton/topological-string calculations~\cite{Alexandrov:2022mmy,Kim:2023sfs}. Third, determining the soft supersymmetry-breaking spectrum would fix the finite threshold corrections $\Delta_{b,\tau}$~\cite{Hall:1993gn} and the superpartner masses controlling dimension-five proton decay from first principles.

\section*{Acknowledgments}
Throughout this work, we used internal versions of Gemini~\cite{geminiteam2023gemini,geminiteam2024gemini15,geminiteam2025gemini25}, including Gemini~4 Carbon~\cite{gemini4carbon2026} and Neon~\cite{gemini4neon2026}, paired with Google Antigravity~\cite{antigravity2026} and compute resources on Google Cloud. We thank Alex Davies, who motivated Yuri Chervonyi to write a proposal for this project and connected him with Fabian Ruehle and Nenad Tomasev. We thank Quoc Le and Thang Luong for support during this work. We thank Johannes Bausch, Ray Jiang, Sergei Gukov, Pushmeet Kohli, and Demis Hassabis for useful discussions and comments at the early stages of the project. We thank Zigmars Rasscevskis and Nenad Tomasev for comments at the final stages of this work.

\appendix
\section{Koszul Cohomology and Exact Integration}
\label{app:koszul}

This appendix summarizes the Koszul spectral-sequence origins of the $18$ charged matter and Higgs zero modes and $10$ neutrino-sector bundle singlets on CICY~2544 / $\ZZ_2$, the exact residue integration for the cubic Yukawa couplings $I_{IJK}(C)$, and the Koszul--Dolbeault Massey product construction for the quartic Dirac neutrino couplings.

\subsection{Zero-mode cohomology}
\label{app:subsec:koszul_origins}

On $\cA = (\PP^1)^5 \times (\PP^2)^2$ with codimension $K = 6$ and ambient dimension $D = 9$, let $\cN = \bigoplus_{A=1}^6 \cO_{\cA}(P_A)$ be the normal bundle of $X \subset \cA$. For any line bundle $U_I \to \cA$, the Koszul resolution induces the double complex $K^{-r,q}(U_I) = \Omega^{0,q}\!\bigl(\cA, \bigwedge^r \cN^* \otimes U_I\bigr)$ with differentials $\bar{\partial}_{\cA}$ and $d_K$, where $d_K$ contracts with the defining polynomials $P_A$. Taking $\bar{\partial}_{\cA}$-cohomology yields the first page 
\begin{equation}
    E_1^{-p,q}(U_I) = H^q(\cA, \bigwedge^p \cN^* \otimes U_I)
\end{equation}
via Bott's formula and K\"unneth's theorem, with induced differentials $d_r : E_r^{-p,q} \to E_r^{-p+r,q-r+1}$. For the sectors in Table~\ref{tab:2544_spectrum}, the cohomology arises as follows:
\begin{enumerate}[label=(\roman*)]
  \item \emph{Chiral $\mathbf{10}$ families $(Q_a, U_a) \in H^1_\mp(X, L_a)$ ($a = 3, 4, 5$).} Each $L_a$ has $E_1$ cohomology concentrated at $E_1^{-2,3}(L_a) \cong \CC_+ \oplus \CC_-$. All differentials vanish identically, so $E_\infty = E_1$ and $(h^1_+, h^1_-) = (1, 1)$ everywhere in moduli space.
  \item \emph{Chiral $\overline{\mathbf{5}}$ families $(D_I, L_I) \in H^1_\pm(X, L_{12})$ ($I = 1, 2, 3$).} On $L_{12} = \cO_X(1, 2, 2, 3, 1, -3, -3)$, $E_1^{-p,q}(L_{12})$ vanishes for all $q \neq 4$ and forms the single horizontal $q = 4$ complex
  \[0 \to E_1^{-4,4}(198_\pm) \xrightarrow{d_1} E_1^{-3,4}(1020_\pm) \xrightarrow{d_1} E_1^{-2,4}(1317_\pm) \xrightarrow{d_1} E_1^{-1,4}(570_\pm) \xrightarrow{d_1} E_1^{0,4}(72_\pm) \to 0\,,\]
  with alternating sum $-3$ in each parity sector. Its $d_1$-cohomology $E_2^{-3,4}(L_{12}) = \ker d_1 / \im d_1$ directly gives $(h^1_+, h^1_-) = (3, 3)$, while all higher differentials $d_r$ ($r \ge 2$) vanish identically so $E_\infty(L_{12}) = E_2(L_{12})$. This produces the three down-type anti-quarks $D_{1,2,3}$ ($\eta = +1$) and three lepton doublets $L_{1,2,3}$ ($\eta = -1$).
  \item \emph{Up-type Higgs doublets $H_{u,34}, H_{u,35}, H_{u,45}$ ($\eta = -1$).} On $L_{H_{u,34}}$ and $L_{H_{u,35}}$, $E_1$ support in total degree $1$ enters at $E_2^{-4,5}$, where the $\ZZ_2$-odd effective differential is 
  \begin{equation}
      D_{H_{u,ab}}(C) = d_2 : (E_2^{-4,5})_- \to (E_2^{-2,4})_-
  \end{equation}
  and drops rank by one on $\cJ_{\mathrm{Higgs}}$. On $L_{H_{u,45}} = \cO_X(0, 2, 2, 2, 0, -2, -2)$, $d_1 : E_1^{-4,5} \to E_1^{-3,5}$ is injective on $\cJ_{\mathrm{Higgs}}$, so $E_2^{-4,5}(L_{H_{u,45}}) = 0$. The massless doublet $H_{u,45}$ therefore comes from $E_2^{-5,6}(L_{H_{u,45}})$ as the kernel of the transfer map 
  \begin{equation}
  D_{H_{u,45}}(C) = p\,d_K(\mathrm{id} + h\,d_K)^{-1}\iota\,,
  \end{equation}
  which reduces to $d_2 \oplus d_3$ into $(E_2^{-3,5})_- \oplus (E_2^{-2,4})_-$.
  \item \emph{Down-type Higgs doublets $H_{d,34}, H_{d,35}, H_{d,45}$ ($\eta = -1$).} By Serre duality, $H_{d,34}$ and $H_{d,35}$ arise from $E_2^{-4,5}$, while $H_{d,45}$ sits in $E_2^{-3,4} \oplus E_2^{-4,5}$.
\end{enumerate}

\subsection{Exact integration}
\label{app:subsec:residue_contractions}

Following Section~2.5 and Appendix~A of~\cite{Chervonyi:2026yukawa1}, we lift each $\ZZ_2$-equivariant class $[\nu_I^{\mathrm{ref}}] \in H^1_\pm(X, U_I)$ to a total cocycle $\Psi_I = \sum_{r=0}^5 \Psi_I^{(-r, r+1)} \in \bigoplus_r K^{-r, r+1}(U_I)$ closed under $\mathcal{D} = \bar{\partial}_{\cA} + (-1)^r d_K$. Each descent term is obtained iteratively via $(\mathrm{id} + h\,d_K)^{-1}$ using the Fubini--Study Green's operator $h = \bar{\partial}_{\cA}^\dagger \Delta_{\bar{\partial}}^{-1}$. Letting $\star$ denote the graded wedge product on $K^{\bullet,\bullet}$ combining exterior multiplication of forms with wedge products of $\bigwedge^r \cN^*$, evaluating $\Xi_{IJK} = \Psi_I \star \Psi_J \star \Psi_K$ at top bidegree $(-6, 9)$ requires the conormal indices to partition $\{1, \dots, 6\}$ and the anti-holomorphic form degrees to saturate $(1, 1, 1, 1, 1, 2, 2)$ on $(\PP^1)^5 \times (\PP^2)^2$.

Integrating over each ambient $\PP^1$ factor with the Fubini--Study Beta-function identity
\begin{equation}
  -\frac{1}{2\pi\ii} \int_{\PP^1} \theta \wedge \frac{x_0^{a_0} x_1^{a_1} \bar{x}_0^{b_0} \bar{x}_1^{b_1}}{\kappa^{b_0 + b_1 + 2}}\,\bar{\theta}
  = \delta_{a_0,b_0}\,\delta_{a_1,b_1}\,\frac{a_0!\,a_1!}{(a_0 + a_1 + 1)!}\,,
\end{equation}
where $\theta = x_0 \dd x_1 - x_1 \dd x_0$ and $\kappa = |x_0|^2 + |x_1|^2$, together with its $\PP^2$ analog combines the nine factors of $\pi$ from $D = 9$ with $(2\pi\ii)^{-6}$ from the $K = 6$ residues into $\pi^{D-K} = \pi^3$ in Eq.~\eqref{eq:exact_residue}. Here $C_{\mathrm{rat}}$ is a finite rational contraction of polynomial and syzygy coefficients. Aligning the $\bar{\partial}_X$-cohomology projection of $\Psi_I^{(0,1)}|_X$ with $\nu_I^{\mathrm{ref}}$ fixes their relative normalization, which we cross-checked against direct Monte Carlo integration to machine precision.

\subsection{Quartic couplings and bundle singlets}
\label{app:subsec:massey}

Evaluating the equivariant Koszul cohomology $H^1_+(X, L_a \otimes L_b^*)$ across all $20$ ordered bundle-singlet pairs $a \neq b \in \{1,\dots,5\}$ at $C_\star$ yields exactly ten non-vanishing singlet sectors and ten vanishing ones:
\begin{equation}
\begin{aligned}
  h^1_+(S_{12}) &= 1\,, &\qquad
  h^1_+(S_{41}) &= h^1_+(S_{51}) = 2\,, &\qquad
  h^1_+(S_{32}) &= 6\,, \\
  h^1_+(S_{45}) &= h^1_+(S_{54}) = 1\,, &\qquad
  h^1_+(S_{24}) &= h^1_+(S_{25}) = 2\,, &\qquad
  h^1_+(S_{43}) &= h^1_+(S_{53}) = 2\,,
\end{aligned}
  \label{eq:app_singlet_census}
\end{equation}
with $h^1_+(S_{ab}) = 0$ for all remaining $10$ ordered pairs.
All cubic singlet $F$-term couplings $\kappa^{(4)} \in \CC^{6\times 2\times 2}$ ($S_{32} S_{24} S_{43}$) and $\kappa^{(5)} \in \CC^{6\times 2\times 2}$ ($S_{32} S_{25} S_{53}$), as well as the $S_{12}$ decoupling matrices $m^{(4)} \in \CC^{2\times 2}$ ($S_{24} S_{12} S_{41}$) and $m^{(5)} \in \CC^{2\times 2}$ ($S_{25} S_{12} S_{51}$), are evaluated directly by the exact cubic residue formula~\eqref{eq:exact_residue}.

For the quartic Dirac operators~\eqref{eq:quartic_dirac}, the two channels $S_{32,m}\, S_{41,\alpha}\, L_I\, H_{u,34}$ and $S_{32,m}\, S_{51,\beta}\, L_I\, H_{u,35}$ correspond to fourth-order Massey products $\mu_3$ in the holomorphic Chern--Simons $A_\infty$/$L_\infty$ algebra~\cite{Ashmore:2018}. In the Koszul--Dolbeault total complex $(K^{\bullet,\bullet}, \cD)$ with $\cD = \bar{\partial}_{\cA} + (-1)^r d_K$, the pairwise products along the two adjacent contractions vanish in cohomology by 
\begin{align}
    H^2(X, L_3 \otimes L_2^* \otimes L_{12}) &= H^2(X, L_1 \otimes L_3) = 0\,,\\
    H^2(X, L_{12} \otimes L_{4,5} \otimes L_1^*) &= H^2(X, L_2 \otimes L_{4,5}) = 0\,,
\end{align}
and likewise for the Higgs contractions. Given total $\cD$-cocycles 
\begin{equation}
    (\Psi_1, \Psi_2, \Psi_3, \Psi_4) = (\Psi_{S_{32,m}}, \Psi_{L_I}, \Psi_{S_{41,\alpha}}, \Psi_{H_{u,34}})
\end{equation}
(or $\Psi_{S_{51,\beta}}, \Psi_{H_{u,35}}$), we solve the exact intermediate coboundary equations
\begin{equation}
  \cD\,\eta_{12} = \Psi_1 \star \Psi_2\,, \qquad
  \cD\,\eta_{23} = \Psi_2 \star \Psi_3\,,
  \label{eq:app_massey_coboundaries}
\end{equation}
via homological perturbation with the Fubini--Study contracting homotopy $h = \bar{\partial}_{\cA}^\dagger \Delta_{\bar{\partial}}^{-1}$. The resulting gauge-invariant quartic Massey amplitude is the exact ambient residue integral
\begin{equation}
  M^{(4)}_{m\alpha I}(C)
  = -6\pi^3\,C_{\mathrm{rat}}\!\Bigl(\big(\eta_{12} \star \Psi_3 - \Psi_1 \star \eta_{23}\big) \star \Psi_4\Bigr)^{(-6,9)}\,,
  \label{eq:app_massey_integral}
\end{equation}
and analogously for $M^{(5)}_{m\beta I}(C)$. Because the graded product $\star$ is strictly associative on the ambient Koszul--Dolbeault complex whereas the induced product on \v{C}ech cochains is only homotopy-commutative, ordering the four cocycles into an associative chain so that both $\eta_{12}$ and $\eta_{23}$ appear with opposite signs in~\eqref{eq:app_massey_integral} is essential to cancel all coboundary ambiguities $\eta_{ij} \mapsto \eta_{ij} + \cD\chi_{ij}$ and cocycle shifts $\Psi_k \mapsto \Psi_k + \cD\alpha_k$. At $C_\star$, replacing $\Psi_k \mapsto \Psi_k + \cD\alpha_k$ changes $M^{(4,5)}$ by at most $2.1 \times 10^{-15}$ (machine precision), and evaluating the reversed associative chain $(\Psi_4, \Psi_3, \Psi_2, \Psi_1)$ agrees with~\eqref{eq:app_massey_integral} to a relative difference of $\valMasseyRevDiff$, confirming exact cohomological gauge invariance across all $72$ quartic channels.

The ten singlet harmonic forms entering the Dirac Yukawa normalization sit in three bundle blocks: $S_{41} = L_4 \otimes L_1^* = \cO_X(0,-3,-1,-2,0,2,2)$ and $S_{51} = L_5 \otimes L_1^* = \cO_X(0,-1,-3,-2,0,2,2)$ (both arising at $E_2^{-3,4}$ with ambient section dimension $M_I = 864$ and $\eta_I = +1$), and $S_{32} = L_3 \otimes L_2^* = \cO_X(-2,-1,-1,-3,-2,3,3)$ (arising at $E_2^{-3,4}$ with $M_I = 14{,}400$ and $\eta_I = +1$). By Eq.~\eqref{eq:rank3_lattice}, their HYM bundle metrics follow algebraically from the three basis networks $(H_{L_1}, H_{L_3}, H_{L_4})$ via $H_{S_{41}} = H_{L_4} H_{L_1}^{-1}$, $H_{S_{51}} = H_{L_1}^{-3} H_{L_4}^{-1}$, and $H_{S_{32}} = H_{L_3}^2 H_{L_1}^{-1}$, enforcing exact pointwise bundle-metric neutrality
\begin{equation}
  H_{S_{32}}(p)\,H_{S_{41}}(p)\,H_{L_{12}}(p)\,H_{H_{u,34}}(p) =
  H_{S_{32}}(p)\,H_{S_{51}}(p)\,H_{L_{12}}(p)\,H_{H_{u,35}}(p) = 1
\end{equation}
at every point $p \in X$.

\section{Benchmark Data and RG Running}
\label{app:benchmarks}

This appendix records the $\ZZ_2$-equivariant defining polynomials $P_1, \dots, P_6$ of CICY~2544, the benchmark coefficients and Yukawa data at $C_\star \in \cJ_{\mathrm{Higgs}}(\CC)$, and our two-loop RG running conventions.

\subsection{Defining polynomials}
\label{app:subsec:defining_polys}

Packing the $30$ complex coefficients $\{C_1, \dots, C_{30}\}$, normalized to $\|C_\star\|_2^2 = 30$, in row-major order into $A^{(1)} \in \CC^{2 \times 3}$ ($C_1, \dots, C_6$), $A^{(2)} \in \CC^{4 \times 3}$ ($C_7, \dots, C_{18}$), and $A^{(3)} \in \CC^{4 \times 3}$ ($C_{19}, \dots, C_{30}$), the six defining polynomials obeying $P_2 = g_{\mathrm{free}}(P_1)$, $P_5 = g_{\mathrm{free}}(P_3)$, and $P_6 = g_{\mathrm{free}}(P_4)$ under~\eqref{eq:g_free_2544} read
{\small
\begin{equation}
\begin{aligned}
  P_1(x_1, z_6) &= \sum_{i=0}^1 \sum_{k=0}^2 A^{(1)}_{i+1,k+1}\,x_{1,i}z_{6,k}\,, &
  P_2(x_1, z_7) &= \sum_{i=0}^1 \sum_{k=0}^2 (-1)^{i+1} A^{(1)}_{i+1,k+1}\,x_{1,i}z_{7,k}\,, \\
  P_3(x_2, x_3, z_6) &= \sum_{i,j=0}^1 \sum_{k=0}^2 A^{(2)}_{2i+j+1,k+1}\,x_{2,i}x_{3,j}z_{6,k}\,, &
  P_5(x_2, x_3, z_7) &= \sum_{i,j=0}^1 \sum_{k=0}^2 (-1)^{i+j} A^{(2)}_{2i+j+1,k+1}\,x_{2,i}x_{3,j}z_{7,k}\,, \\
  P_4(x_4, x_5, z_7) &= \sum_{i,j=0}^1 \sum_{k=0}^2 A^{(3)}_{2i+j+1,k+1}\,x_{4,i}x_{5,j}z_{7,k}\,, &
  P_6(x_4, x_5, z_6) &= \sum_{i,j=0}^1 \sum_{k=0}^2 (-1)^{i+j} A^{(3)}_{2i+j+1,k+1}\,x_{4,i}x_{5,j}z_{6,k}\,.
\end{aligned}
  \label{eq:methods_polys}
\end{equation}%
}

Writing this as
\begin{equation}
\begin{aligned}
  P_1 &= \vec{\mu}_1(x_1)\cdot z_6\,, &\qquad
  P_3 &= \vec{\mu}_2(x_2, x_3)\cdot z_6\,, &\qquad
  P_6 &= \vec{\mu}_3(x_4, x_5)\cdot z_6\,, \\
  P_2 &= \vec{\nu}_1\cdot z_7\,, &\qquad
  P_5 &= \vec{\nu}_2\cdot z_7\,, &\qquad
  P_4 &= \vec{\nu}_3\cdot z_7\,,
\end{aligned}
\end{equation}
a base point $x \in (\PP^1)^5$ lifts to $X$ if and only if $\det(\vec{\mu}_1, \vec{\mu}_2, \vec{\mu}_3) = \det(\vec{\nu}_1, \vec{\nu}_2, \vec{\nu}_3) = 0$. At each of the $32$ coordinate vertices $x_r \in \{[1:0], [0:1]\}$ supporting $\mathrm{Fix}(g_{\mathrm{free}}) = \bigsqcup_{v=1}^{32} \PP^2_{\mathrm{diag}}$, we have $\vec{\nu}_m = \pm \vec{\mu}_m$, so $X$ avoids $\mathrm{Fix}(g_{\mathrm{free}})$ globally if and only if the $3 \times 3$ matrix $M_{\ZZ_2}(v) := (\vec{\mu}_1, \vec{\mu}_2, \vec{\mu}_3)(v)$ is non-singular at every vertex $v$.

\subsection{Benchmark point}
\label{app:subsec:benchmark_tables}

Tables~\ref{tab:ext_benchmarks}--\ref{tab:ext_repro} contain all data needed to reproduce the GUT-scale Yukawa matrices and low-energy observables at $(C_\star, t_{\mathrm{SUGRA}})$ without retraining any neural networks. Table~\ref{tab:ext_benchmarks} lists the $30$ coefficients of $C_\star$, the unit Higgs directions $\hat{v}^u = (\hat{v}^u_{34}, \hat{v}^u_{35}, \hat{v}^u_{45})$ and $\hat{v}^d = (\hat{v}^d_{45}, \hat{v}^d_{35}, \hat{v}^d_{34})$ defined by projecting onto the light Higgs pair via $\hat{H}_{u,ab} = \hat{v}^u_{ab}\,\hat{H}_u$ and $\hat{H}_{d,de} = \hat{v}^d_{de}\,\hat{H}_d$, the matched $\tan\beta$, and the smoothness and Koszul singular-value checks. At $C_\star$, the non-zero holomorphic singlet--Higgs couplings entering Eq.~\eqref{eq:higgs_mass_matrix_3x3} are
\begin{equation}
\begin{aligned}
  \lambda_{45,35} &= (-0.07396 + 0.16567\ii,\; -0.02522 + 0.05970\ii)\,, &
  \lambda_{34,35} &= -0.02358 - 0.02761\ii\,, \\
  \lambda_{45,34} &= (+0.09861 + 0.36271\ii,\; -0.03132 + 0.18698\ii)\,, &
  \lambda_{35,34} &= +0.00472 - 0.09342\ii\,.
\end{aligned}
\end{equation}
These are the unnormalized integrals $I_{S H_u H_d}(C_\star)$ from Eq.~\eqref{eq:exact_residue}, evaluated using the Higgs cocycles of Table~\ref{tab:ext_repro} and Euclidean-orthonormal $\ZZ_2$-even $E_2$ singlet representatives in the ambient $E_1$ basis. Physical couplings follow from Eq.~\eqref{eq:sugra_yukawa} after multiplying by the supergravity prefactor 
\begin{equation}
\label{eq:SugraPrefactor}
    c_\Omega := g_{\mathrm{GUT}} / (8|\Gamma|^{3/2}\sqrt{6 I_\Omega})
\end{equation}
and the canonical K\"ahler factors $\cK_S^{-1/2}\cK_{H_u}^{-1/2}\cK_{H_d}^{-1/2}$.

Table~\ref{tab:ext_spectrum} lists the Koszul $E_2$ origins, ambient section counts $M_I$, K\"ahler norm reductions, and validation co-closedness errors across all $18$ zero modes. Every mode satisfies $\cK_{I\bar{I}}^{\mathrm{CY+HYM}} / \cK_{I\bar{I}}^{\mathrm{full}} \ge 1$ on validation and strictly exceeds unity on the test set, with $(D_{1..3}, L_{1..3})$ achieving validation co-closedness errors around $0.06\text{--}0.13$ and order-of-magnitude K\"ahler norm reductions.

Table~\ref{tab:ext_repro} lists all $24$ non-zero algebraic couplings $I_{IJK}(C_\star)$, where $I_{H_{u,45} Q_5 U_4} = -I_{H_{u,45} Q_4 U_5}$ holds identically from 
\begin{equation}
    L_{4,5} = \cO_{\PP^1_{2,3}}(-2) \otimes \cO_X(0,0,0,-1,0,1,1)\,.
\end{equation}
It also lists $I_\Omega(C_\star)$, $c_\Omega$ in~\eqref{eq:SugraPrefactor} with $\alpha_{\mathrm{GUT}}^{-1} = 24.3$, all $18$ diagonal K\"ahler entries, and the $6$ independent off-diagonal entries ($\cK_{ba} = \overline{\cK_{ab}}$) of $\cK_D$ and $\cK_L$. Each tabulated K\"ahler entry directly records the dimensionless $\cK_{I\bar{J}}$ of Eq.~\eqref{eq:kahler_matter} with $\cV_X^{-2/3}$ already included, so Table~\ref{tab:ext_repro} enters Eq.~\eqref{eq:sugra_yukawa} without further volume rescaling. Substituting $\hat{v}^{u,d}$ from Table~\ref{tab:ext_benchmarks} (without complex conjugation) and the Higgs K\"ahler entries from Table~\ref{tab:ext_repro} yields the holomorphic Yukawa matrices prior to quark and lepton canonical normalization:
\begin{equation}
\begin{aligned}
  (Y^u_{\mathrm{hol}})_{ab} &= c_\Omega \sum_{cd \in \{34,35,45\}} \hat{v}^u_{cd}\,\cK_{H_{u,cd}}^{-1/2}\,I_{H_{u,cd} Q_a U_b}\,, \\[4pt]
  (Y^d_{\mathrm{hol}})_{aI} &= c_\Omega \hat{v}^d_{de}\,\cK_{H_{d,de}}^{-1/2}\,I_{H_{d,de} Q_a D_I}\,,  \\[4pt]
  (Y^e_{\mathrm{hol}})_{Ib} &= c_\Omega \hat{v}^d_{de}\,\cK_{H_{d,de}}^{-1/2}\,I_{H_{d,de} L_I U_b}\,,
\end{aligned}
  \label{eq:yhol_explicit}
\end{equation}
where $a, b \in \{3,4,5\}$, $I \in \{1,2,3\}$, and $de$ is fixed by Eq.~\eqref{eq:down_selection_rule} as $(a, de) \in \{(3, 45), (4, 35), (5, 34)\}$. Since Eq.~\eqref{eq:kahler_matter} puts $\nu_I$ in the row index, canonical normalization $\Phi_I = (\cK^{-1/2})_{jI}\hat{\Phi}_j$ in the kinetic terms of the Lagrangian $\cL_{\mathrm{kin}} = (\partial_\mu\Phi)^\dagger \cK^{\mathsf{T}}(\partial_\mu\Phi)$ gives 
\begin{equation}
    Y^u = \cK_Q^{-1/2} Y^u_{\mathrm{hol}} \cK_U^{-1/2}\,,\qquad 
    Y^d = \cK_Q^{-1/2} Y^d_{\mathrm{hol}} (\cK_D^{-1/2})^{\mathsf{T}}\,,\qquad
    Y^e = \cK_L^{-1/2} Y^e_{\mathrm{hol}} \cK_U^{-1/2}\,.
\end{equation}

\begin{table}[!ht]
\centering
\scriptsize
\setlength{\tabcolsep}{0pt}
\begin{tabular*}{\textwidth}{@{}l@{\hspace{6pt}}r@{\hspace{6pt}}r@{\extracolsep{\fill}}l@{\extracolsep{0pt}\hspace{6pt}}r@{\hspace{6pt}}r@{}}
\toprule
Coeff. & $\operatorname{Re}(C_k)$ & $\operatorname{Im}(C_k)$ & Coeff. & $\operatorname{Re}(C_k)$ & $\operatorname{Im}(C_k)$ \\
\midrule
$C_{1}$ & $-0.114177688086$ & $-0.127593298058$ & $C_{16}$ & $-0.689016564110$ & $-0.002066992985$ \\
$C_{2}$ & $+1.296867988766$ & $-0.028636742599$ & $C_{17}$ & $+0.217268673421$ & $+0.043476997965$ \\
$C_{3}$ & $-0.317920596996$ & $-0.070345117633$ & $C_{18}$ & $+2.423049157191$ & $+0.006172970507$ \\
$C_{4}$ & $+1.265875001332$ & $-0.065778421659$ & $C_{19}$ & $-0.305836974085$ & $-0.049229976954$ \\
$C_{5}$ & $-1.962440153589$ & $-0.042220241948$ & $C_{20}$ & $+0.010880740089$ & $-0.030243711592$ \\
$C_{6}$ & $+0.163854320678$ & $-0.011948930672$ & $C_{21}$ & $+0.698787049039$ & $+0.004315953905$ \\
$C_{7}$ & $-2.041624610785$ & $-0.079035769455$ & $C_{22}$ & $-1.411696915068$ & $+0.076850503805$ \\
$C_{8}$ & $-0.367642964292$ & $+0.068428702915$ & $C_{23}$ & $-0.291320187886$ & $-0.049111446737$ \\
$C_{9}$ & $-1.827239164601$ & $+0.065503795200$ & $C_{24}$ & $-0.870882652048$ & $-0.075572787290$ \\
$C_{10}$ & $+0.577658656271$ & $-0.001940258742$ & $C_{25}$ & $-0.563161098220$ & $-0.012484627911$ \\
$C_{11}$ & $-0.090021676851$ & $+0.026376203630$ & $C_{26}$ & $-1.376187195779$ & $+0.020836599385$ \\
$C_{12}$ & $-1.239794709956$ & $+0.006165850119$ & $C_{27}$ & $+0.138863780052$ & $+0.037430865422$ \\
$C_{13}$ & $+0.448698971737$ & $+0.049310928793$ & $C_{28}$ & $+0.564554928063$ & $+0.008041726533$ \\
$C_{14}$ & $+0.403562129116$ & $-0.067908327512$ & $C_{29}$ & $-0.596995794644$ & $-0.068251386664$ \\
$C_{15}$ & $-0.192992307638$ & $-0.009612847841$ & $C_{30}$ & $+0.080485208175$ & $-0.020572897656$ \\
\midrule
$(\hat{v}^u_{34},\;\hat{v}^u_{35},\;\hat{v}^u_{45})$ & \multicolumn{5}{l@{}}{$(+0.999894,\; +0.01411-0.00370\mathrm{i},\; +0.000068+0.000306\mathrm{i})$} \\
$(\hat{v}^d_{45},\;\hat{v}^d_{35},\;\hat{v}^d_{34})$ & \multicolumn{5}{l@{}}{$(+0.855697,\; +0.50991+0.08103\mathrm{i},\; +0.03457-0.00309\mathrm{i})$} \\
$\tan\beta$ (three-seed) & \multicolumn{2}{l@{}}{$27.557584$} & $\max_{ab} \sigma_{\min}^-(D_{H_{u,ab}})$ & \multicolumn{2}{l@{}}{$3.94 \times 10^{-15}$} \\
$\min_X \sigma_6(\dd P)$ (glob./samp.) & $0.018655$ & $0.187917$ & $\min_{\mathrm{Fix}} |\det M_{\ZZ_2}|$ & \multicolumn{2}{l@{}}{$0.065737$} \\
$\sigma_{\min}(d_1(L_2)_{+,-})$ & $0.000868$ & $0.003186$ & $\sigma_{\min}^+(D_{H_{u,34,35,45}})$ & \multicolumn{2}{l@{}}{$0.001789,\; 0.001448,\; 0.001943$} \\
\bottomrule
\end{tabular*}
\caption{Complex structure coefficients, unit Higgs directions, $\tan\beta$, smoothness, and Koszul singular values at $C_\star$.}
\label{tab:ext_benchmarks}
\end{table}

\begin{table}[!ht]
\centering
\scriptsize
\setlength{\tabcolsep}{3.5pt}
\begin{tabular*}{\textwidth}{@{\extracolsep{\fill}}llcccccc@{}}
\toprule
Field & Ambient multidegree $q$ & $\eta_I$ & Koszul $E_2$ & $M_I$ & $\cK_{I\bar{I}}^{\mathrm{CY+HYM}} / \cK_{I\bar{I}}^{\mathrm{full}}$ & $\cK_{I\bar{I}}^{\mathrm{ref}} / \cK_{I\bar{I}}^{\mathrm{full}}$ & Val.\ co-closedness \\
 & & & origin & & & & \\
\midrule
$Q_3$ & $(-1,0,0,-1,-1,1,1)$ & $-1$ & $E_1^{-2,3}$ & $72$ & $2.24 \pm 0.01$ & $2.21 \pm 0.01$ & $0.031 \pm 0.004$ \\
$Q_4$ & $(0,-2,0,-1,0,1,1)$ & $-1$ & $E_1^{-2,3}$ & $54$ & $1.42 \pm 0.00$ & $0.92 \pm 0.01$ & $0.043 \pm 0.002$ \\
$Q_5$ & $(0,0,-2,-1,0,1,1)$ & $-1$ & $E_1^{-2,3}$ & $54$ & $1.84 \pm 0.01$ & $0.79 \pm 0.01$ & $0.034 \pm 0.002$ \\
$U_3$ & $(-1,0,0,-1,-1,1,1)$ & $+1$ & $E_1^{-2,3}$ & $72$ & $3.16 \pm 0.04$ & $5.24 \pm 0.09$ & $0.024 \pm 0.004$ \\
$U_4$ & $(0,-2,0,-1,0,1,1)$ & $+1$ & $E_1^{-2,3}$ & $54$ & $1.52 \pm 0.00$ & $1.50 \pm 0.01$ & $0.048 \pm 0.005$ \\
$U_5$ & $(0,0,-2,-1,0,1,1)$ & $+1$ & $E_1^{-2,3}$ & $54$ & $3.14 \pm 0.02$ & $1.83 \pm 0.03$ & $0.037 \pm 0.005$ \\
$H_{u,34}$ & $(1,2,0,2,1,-2,-2)$ & $-1$ & $E_2^{-4,5}$ & $1{,}296$ & $6.09 \pm 0.01$ & $15.61 \pm 0.50$ & $0.043 \pm 0.002$ \\
$H_{u,35}$ & $(1,0,2,2,1,-2,-2)$ & $-1$ & $E_2^{-4,5}$ & $1{,}296$ & $8.74 \pm 0.07$ & $33.54 \pm 1.14$ & $0.060 \pm 0.004$ \\
$H_{u,45}$ & $(0,2,2,2,0,-2,-2)$ & $-1$ & $E_2^{-5,6}$ & $972$ & $22.92 \pm 0.44$ & $298.38 \pm 19.01$ & $0.064 \pm 0.007$ \\
$H_{d,34}$ & $(-1,-2,0,-2,-1,2,2)$ & $-1$ & $E_2^{-4,5}$ & $1{,}296$ & $28.47 \pm 1.88$ & $40.01 \pm 3.21$ & $0.015 \pm 0.001$ \\
$H_{d,35}$ & $(-1,0,-2,-2,-1,2,2)$ & $-1$ & $E_2^{-4,5}$ & $1{,}296$ & $52.32 \pm 1.43$ & $112.42 \pm 5.23$ & $0.022 \pm 0.001$ \\
$H_{d,45}$ & $(0,-2,-2,-2,0,2,2)$ & $-1$ & $E_2^{-3,4}\!\oplus\!E_2^{-4,5}$ & $972$ & $35.52 \pm 0.74$ & $40.01 \pm 1.26$ & $0.023 \pm 0.002$ \\
$D_1$ & $(1,2,2,3,1,-3,-3)$ & $+1$ & $E_2^{-3,4}$ & $14{,}400$ & $28.62 \pm 0.42$ & $849.51 \pm 53.03$ & $0.127 \pm 0.013$ \\
$D_2$ & $(1,2,2,3,1,-3,-3)$ & $+1$ & $E_2^{-3,4}$ & $14{,}400$ & $19.31 \pm 0.53$ & $92.19 \pm 3.16$ & $0.081 \pm 0.018$ \\
$D_3$ & $(1,2,2,3,1,-3,-3)$ & $+1$ & $E_2^{-3,4}$ & $14{,}400$ & $16.49 \pm 0.48$ & $68.22 \pm 1.61$ & $0.075 \pm 0.009$ \\
$L_1$ & $(1,2,2,3,1,-3,-3)$ & $-1$ & $E_2^{-3,4}$ & $14{,}400$ & $33.83 \pm 2.00$ & $940.89 \pm 59.96$ & $0.129 \pm 0.009$ \\
$L_2$ & $(1,2,2,3,1,-3,-3)$ & $-1$ & $E_2^{-3,4}$ & $14{,}400$ & $24.36 \pm 1.08$ & $153.37 \pm 5.19$ & $0.085 \pm 0.003$ \\
$L_3$ & $(1,2,2,3,1,-3,-3)$ & $-1$ & $E_2^{-3,4}$ & $14{,}400$ & $19.71 \pm 0.16$ & $33.38 \pm 0.98$ & $0.062 \pm 0.015$ \\
\bottomrule
\end{tabular*}
\caption{Zero-mode bundles, section counts $M_I$, K\"ahler norm reductions, and validation co-closedness across all $18$ zero modes.}
\label{tab:ext_spectrum}
\end{table}

\begin{table}[!ht]
\centering
\scriptsize
\setlength{\tabcolsep}{0pt}
\begin{tabular*}{\textwidth}{@{}l@{\hspace{12pt}}r@{\extracolsep{\fill}}l@{\extracolsep{0pt}\hspace{12pt}}r@{}}
\toprule
Holomorphic channel & $I_{IJK}(C_\star)$ & Dimensionless K\"ahler entry & Three-seed mean \\
\midrule
$H_{u,34} Q_3 U_4$ & $+44.63120 -2.04231\mathrm{i}$ & $Q_3$ & $0.35414 \pm 0.00364$ \\
$H_{u,34} Q_4 U_3$ & $+0.04469 +0.10865\mathrm{i}$ & $Q_4$ & $0.69705 \pm 0.00468$ \\
$H_{u,35} Q_3 U_5$ & $-7.77065 +2.26615\mathrm{i}$ & $Q_5$ & $0.93231 \pm 0.00789$ \\
$H_{u,35} Q_5 U_3$ & $+1.56622 +1.74537\mathrm{i}$ & $U_3$ & $0.06750 \pm 0.00120$ \\
$H_{u,45} Q_4 U_5$ & $+0.56606 +1.10164\mathrm{i}$ & $U_4$ & $0.23938 \pm 0.00163$ \\
$H_{u,45} Q_5 U_4$ & $-0.56606 -1.10164\mathrm{i}$ & $U_5$ & $0.20335 \pm 0.00349$ \\
$H_{d,45} Q_3 D_1$ & $+0.08131 +0.09238\mathrm{i}$ & $H_{u,34}$ & $0.55400 \pm 0.01496$ \\
$H_{d,45} Q_3 D_2$ & $-0.03570 +0.17821\mathrm{i}$ & $H_{u,35}$ & $0.30622 \pm 0.00677$ \\
$H_{d,45} Q_3 D_3$ & $-0.12206 +0.64078\mathrm{i}$ & $H_{u,45}$ & $0.10290 \pm 0.00383$ \\
$H_{d,35} Q_4 D_1$ & $-0.00153 -0.00495\mathrm{i}$ & $H_{d,34}$ & $0.007902 \pm 0.000682$ \\
$H_{d,35} Q_4 D_2$ & $+0.00451 -0.01540\mathrm{i}$ & $H_{d,35}$ & $0.005504 \pm 0.000273$ \\
$H_{d,35} Q_4 D_3$ & $+0.01193 -0.01497\mathrm{i}$ & $H_{d,45}$ & $0.02702 \pm 0.00105$ \\
$H_{d,34} Q_5 D_1$ & $-0.01754 -0.04302\mathrm{i}$ & $D_1$ & $0.001607 \pm 0.000076$ \\
$H_{d,34} Q_5 D_2$ & $+0.06706 -0.10314\mathrm{i}$ & $D_2$ & $0.01352 \pm 0.00032$ \\
$H_{d,34} Q_5 D_3$ & $+0.07874 -0.15010\mathrm{i}$ & $D_3$ & $0.01888 \pm 0.00044$ \\
$H_{d,45} L_1 U_3$ & $-0.06910 -0.03880\mathrm{i}$ & $L_1$ & $0.001424 \pm 0.000072$ \\
$H_{d,45} L_2 U_3$ & $+0.16705 +0.02975\mathrm{i}$ & $L_2$ & $0.008980 \pm 0.000278$ \\
$H_{d,45} L_3 U_3$ & $-0.30873 +0.15163\mathrm{i}$ & $L_3$ & $0.02135 \pm 0.00062$ \\
$H_{d,35} L_1 U_4$ & $-0.00268 -0.00849\mathrm{i}$ & $\cK_{D_1 \bar{D}_2}$ & $(-0.00147-0.00033\mathrm{i}) \pm (0.00007,\,0.00007\mathrm{i})$ \\
$H_{d,35} L_2 U_4$ & $+0.03492 +0.00748\mathrm{i}$ & $\cK_{D_1 \bar{D}_3}$ & $(+0.00160-0.00093\mathrm{i}) \pm (0.00002,\,0.00002\mathrm{i})$ \\
$H_{d,35} L_3 U_4$ & $-0.09049 +0.02046\mathrm{i}$ & $\cK_{D_2 \bar{D}_3}$ & $(+0.00352-0.00333\mathrm{i}) \pm (0.00017,\,0.00003\mathrm{i})$ \\
$H_{d,34} L_1 U_5$ & $-0.00075 -0.01128\mathrm{i}$ & $\cK_{L_1 \bar{L}_2}$ & $(-0.00158-0.00094\mathrm{i}) \pm (0.00004,\,0.00005\mathrm{i})$ \\
$H_{d,34} L_2 U_5$ & $+0.05193 +0.02783\mathrm{i}$ & $\cK_{L_1 \bar{L}_3}$ & $(+0.00034+0.00001\mathrm{i}) \pm (0.00003,\,0.00002\mathrm{i})$ \\
$H_{d,34} L_3 U_5$ & $-0.14265 -0.02340\mathrm{i}$ & $\cK_{L_2 \bar{L}_3}$ & $(-0.00019+0.00130\mathrm{i}) \pm (0.00005,\,0.00003\mathrm{i})$ \\
\midrule
$I_\Omega(C_\star)$ & $24.0023 \pm 0.1435$ & Prefactor $c_\Omega$ & $(2.64831 \pm 0.00792) \times 10^{-3}$ \\
\bottomrule
\end{tabular*}
\caption{Algebraic holomorphic couplings $I_{IJK}(C_\star)$ (left) and matter field K\"ahler metric entries $\cK_{I\bar{J}}$ (right).}
\label{tab:ext_repro}
\end{table}

\begin{table}[!ht]
\centering
\scriptsize
\setlength{\tabcolsep}{3.5pt}
\begin{tabular*}{\textwidth}{@{\extracolsep{\fill}}llcccccc@{}}
\toprule
Singlet & Ambient multidegree $q$ & $\eta_I$ & $M_I$ & $\cK_{I\bar{I}}^{\mathrm{CY+HYM}} / \cK_{I\bar{I}}^{\mathrm{full}}$ & $\cK_{I\bar{I}}^{\mathrm{ref}} / \cK_{I\bar{I}}^{\mathrm{full}}$ & $\cK_{I\bar{I}}^{\mathrm{full}}$ & Val.\ co-closedness \\
\midrule
$S_{41,1}$ & $(0,-3,-1,-2,0,2,2)$ & $+1$ & $864$ & $20.74 \pm 0.24$ & $16.91 \pm 0.44$ & $0.05675 \pm 0.00200$ & $0.020 \pm 0.001$ \\
$S_{41,2}$ & $(0,-3,-1,-2,0,2,2)$ & $+1$ & $864$ & $2.85 \pm 0.00$ & $1.19 \pm 0.02$ & $2.16109 \pm 0.05495$ & $0.027 \pm 0.002$ \\
$S_{51,1}$ & $(0,-1,-3,-2,0,2,2)$ & $+1$ & $864$ & $79.25 \pm 0.93$ & $44.34 \pm 1.14$ & $0.05604 \pm 0.00174$ & $0.019 \pm 0.002$ \\
$S_{51,2}$ & $(0,-1,-3,-2,0,2,2)$ & $+1$ & $864$ & $9.15 \pm 0.03$ & $2.64 \pm 0.09$ & $1.21201 \pm 0.04105$ & $0.025 \pm 0.003$ \\
$S_{32,1}$ & $(-2,-1,-1,-3,-2,3,3)$ & $+1$ & $14{,}400$ & $46.18 \pm 0.59$ & $18.13 \pm 0.72$ & $0.05462 \pm 0.00240$ & $0.034 \pm 0.003$ \\
$S_{32,2}$ & $(-2,-1,-1,-3,-2,3,3)$ & $+1$ & $14{,}400$ & $84.45 \pm 5.32$ & $60.17 \pm 4.74$ & $0.01533 \pm 0.00149$ & $0.039 \pm 0.002$ \\
$S_{32,3}$ & $(-2,-1,-1,-3,-2,3,3)$ & $+1$ & $14{,}400$ & $53.27 \pm 2.81$ & $171.30 \pm 15.54$ & $0.00821 \pm 0.00084$ & $0.049 \pm 0.001$ \\
$S_{32,4}$ & $(-2,-1,-1,-3,-2,3,3)$ & $+1$ & $14{,}400$ & $77.01 \pm 2.87$ & $21.67 \pm 0.36$ & $0.12257 \pm 0.00235$ & $0.022 \pm 0.001$ \\
$S_{32,5}$ & $(-2,-1,-1,-3,-2,3,3)$ & $+1$ & $14{,}400$ & $62.67 \pm 1.40$ & $39.74 \pm 2.71$ & $0.03674 \pm 0.00281$ & $0.037 \pm 0.002$ \\
$S_{32,6}$ & $(-2,-1,-1,-3,-2,3,3)$ & $+1$ & $14{,}400$ & $91.18 \pm 2.90$ & $39.44 \pm 0.76$ & $0.04877 \pm 0.00101$ & $0.030 \pm 0.002$ \\
\midrule
\multicolumn{8}{@{}l@{}}{Eigenvalues of $\cK_{S_{41}}$ (cond.\ $66.3$): $[0.03299, 2.18485]$} \\
\multicolumn{8}{@{}l@{}}{Eigenvalues of $\cK_{S_{51}}$ (cond.\ $50.7$): $[0.02454, 1.24352]$} \\
\multicolumn{8}{@{}l@{}}{Eigenvalues of $\cK_{S_{32}}$ (cond.\ $37.8$): $[0.00415, 0.00939, 0.01526, 0.03259, 0.06911, 0.15572]$} \\
\midrule
\multicolumn{8}{@{}p{\textwidth}@{}}{Branch~A (NO) $F$-flat Euclidean-unit representative $s_{32,\mathrm{opt}} = (+0.14859-0.14042\mathrm{i},\; +0.20273-0.43087\mathrm{i},\; -0.10471-0.28880\mathrm{i},\; -0.14180+0.22113\mathrm{i},\; -0.21083+0.51475\mathrm{i},\; -0.27851+0.42556\mathrm{i})$ (canonicalized via $\hat{s}_{32} = \cK_{S_{32}}^{1/2} s_{32} / \|\cK_{S_{32}}^{1/2} s_{32}\|_2$ in Eq.~\eqref{eq:lambda_dir_phys}; $\max(|\det\kappa^{(4)}|, |\det\kappa^{(5)}|) = 8.8 \times 10^{-14}$).} \\
\multicolumn{8}{@{}p{\textwidth}@{}}{\vspace{2pt}Three-seed mean GUT-scale Dirac matrix in the charged-lepton mass eigenbasis $(e,\mu,\tau)$:\par\smallskip\centering $(U_L^{e\dagger}\Lambda_{\mathrm{Dir}}^{(A)})(M_{\mathrm{GUT}}) = 10^{-3}\begin{pmatrix} -0.0035-0.1198\mathrm{i} & +0.2089+0.3363\mathrm{i} & -0.0263-0.0050\mathrm{i} \\ -1.1420+0.5624\mathrm{i} & +0.9885-0.0493\mathrm{i} & -0.0306+0.0170\mathrm{i} \\ +0.9048+0.6223\mathrm{i} & -1.0726-0.7685\mathrm{i} & +0.0217+0.0095\mathrm{i} \end{pmatrix}$.} \\
\bottomrule
\end{tabular*}
\caption{Neutrino-sector bundle singlets ($E_2^{-3,4}$, $\eta_I = +1$): ambient section counts $M_I$, Stage~3 K\"ahler norm reductions, dimensionless learned diagonal entries $\cK_{I\bar{I}}^{\mathrm{full}}$ (with $\cV_X^{-2/3}$ included as in Table~\ref{tab:ext_repro}), validation co-closedness errors, Hermitian block eigenvalues, and the Branch~A $F$-flat benchmark direction ($3$ seeds).}
\label{tab:ext_singlets}
\end{table}

\subsection{RG evolution}
\label{app:subsec:rg_matching}

To compare the GUT-scale Yukawa matrices from Eq.~\eqref{eq:sugra_yukawa} at $M_{\mathrm{GUT}} = 2 \times 10^{16}\text{ GeV}$ with PDG~2024~\cite{PDG:2024} and NuFIT~6.0~\cite{Esteban:2024eli}, we use the two-loop RG evolution of~\cite{Martin:1993zk,Ross:2007az,Xing:2007fb,Antusch:2013jca,Chetyrkin:1997un} as in Appendix~B.3 of~\cite{Chervonyi:2026yukawa1}, extended to the full $3 \times 3$ quark, charged-lepton, and Dirac neutrino Yukawa matrices. Assuming that two heavy Higgs pairs decouple near $M_{\mathrm{GUT}}$, we run $(Y^u, Y^d, Y^e, Y^\nu)$ down to $M_{\mathrm{SUSY}} = 3\text{ TeV}$ with the two-loop MSSM $\overline{\mathrm{DR}}$ beta functions and $SU(5)$-normalized gauge couplings matched at $M_Z = 91.2\text{ GeV}$. At $M_{\mathrm{SUSY}}$, we match to the Standard Model via $y^{u,\nu}_{\mathrm{SM}} = Y^{u,\nu} \sin\beta$ and $y^{d,e}_{\mathrm{SM}} = Y^{d,e} \cos\beta$ with $v = 174.1\text{ GeV}$, convert from $\overline{\mathrm{DR}}$ to $\overline{\mathrm{MS}}$, and run $(y^u_{\mathrm{SM}}, y^d_{\mathrm{SM}}, y^e_{\mathrm{SM}}, y^\nu_{\mathrm{SM}})$ at two loops to $M_Z$.

Singular-value decompositions $U_L^{u\dagger} y^u_{\mathrm{SM}} U_R^u = \diag(y_u, y_c, y_t)$ and $U_L^{d\dagger} y^d_{\mathrm{SM}} U_R^d = \diag(y_d, y_s, y_b)$ at $M_Z$ give $V_{\mathrm{CKM}}(M_Z) = U_L^{u\dagger} U_L^d$ and the quark Jarlskog invariant~\cite{Jarlskog:1985ht}
\begin{equation}
  J_{\mathrm{CKM}}(M_Z) = \operatorname{Im}\!\big(V_{us}\,V_{cb}\,V_{ub}^*\,V_{cs}^*\big)\,.
\end{equation}
In the pure Dirac neutrino regime where $Y^\nu \sim 10^{-13}$, $\cO(Y^\nu Y^{\nu\dagger})$ feedback is negligible, so $U_L^e$ is RG-invariant and the exact two-loop evolution of $Y^\nu$ in the charged-lepton mass eigenbasis reduces to
\begin{equation}
  \big(U_L^{e\dagger} Y^\nu\big)(M_Z) = R_{\mathrm{univ}}\,\diag\!\big(1,\; 1,\; e^{-\eta_\tau}\big)\,\big(U_L^{e\dagger} Y^\nu\big)(M_{\mathrm{GUT}})\,,
\end{equation}
with $R_{\mathrm{univ}} = \valNuRuniv$ and $\eta_\tau = \valNuEtaTau$ along our $\tan\beta = \valTanBeta$ benchmark trajectory. Singular-value decomposition $U_{\mathrm{PMNS}}^\dagger (U_L^{e\dagger} y^\nu_{\mathrm{SM}}) U_R^\nu = \diag(y_{\nu_1}, y_{\nu_2}, y_{\nu_3})$ at $M_Z$ then yields the physical neutrino masses $m_{\nu_i} = y_{\nu_i} v$, the PMNS matrix $U_{\mathrm{PMNS}}(M_Z)$, and $J_{\mathrm{PMNS}}(M_Z) = \operatorname{Im}(U_{e2}\,U_{\mu 3}\,U_{e3}^*\,U_{\mu 2}^*)$. Switching from this holomorphic convention ($y_{\mathrm{SM}} \propto Y_{\mathrm{hol}}$) to the conjugate left-handed Weyl convention ($M_{\mathrm{Dirac}} = Y_{\mathrm{hol}}^*$) conjugates $U_L^{u,d,e,\nu}$ and flips $\operatorname{sgn}(J_{\mathrm{CKM}})$ and $\operatorname{sgn}(J_{\mathrm{PMNS}})$, which is absorbed by $(C, \hat{v}^u, \hat{v}^d, s_{32}) \mapsto (\bar{C}, \overline{\hat{v}^u}, \overline{\hat{v}^d}, \overline{s_{32}})$. Below $M_Z$, we convert the top Yukawa to $m_t^{\mathrm{pole}}$ at three loops in QCD~\cite{Chetyrkin:1997un}, run the lighter quarks with three- and four-loop QCD plus one-loop QED across heavy-flavor thresholds to $m_b(m_b)$, $m_c(m_c)$, and $(m_s, m_d, m_u)(2\text{ GeV})$, and convert the charged-lepton couplings at $M_Z$ via one-loop QED matching to pole masses.

\section{Neural Network Setup}
\label{app:ml_setup}

This appendix summarizes our point sampling, loss functions, network architectures, and training convergence for $(g_{\mathrm{CY}}, H_I, \nu_I^{\mathrm{NN}})$ on CICY~2544 / $\ZZ_2$.

\subsection{Sampling and loss functions}
\label{app:subsec:ml_losses}

At $(C_\star, t_{\mathrm{SUGRA}})$, we sample points on $X$ via $10$-partition $(\PP^1)^3$ intersections~\cite{Douglas:2006rr,larfors2022numericalmetricscompleteintersection} symmetrized across $g_{\mathrm{free}}$-orbits using importance resampling without replacement. We generate $N = 10^6$ points, split $90\%$ for training and $10\%$ for validation, plus an independent $10^6$-point test set whose effective sample size turns out to be 
\begin{equation}
    N_{\mathrm{eff}} = \Bigl(\sum_p w_p\Bigr)^2 \Big/ \sum_p w_p^2 \approx 1.1 \times 10^5\,,
\end{equation}
where $w_p = |\Omega(p)|^2 / \dd\mu_{\mathrm{sample}}(p)$ are the integration weights and $\langle f \rangle_w := \sum_p w_p f(p) / \sum_p w_p$, which allows us to perform the Monte Carlo integrals in~\eqref{eq:kahler_matter}. Across the three seeds on the test set, $g_{\mathrm{CY}}$ gives $\cV_X^{\mathrm{NN}} = 207.8 \pm 1.3$ alongside $\cV_X^{\mathrm{FS}} = 208.2 \pm 0.1$, matching the exact volume $\cV_X \approx 208.2$ within~$0.2\%$.

Following Appendix~C of~\cite{Chervonyi:2026yukawa1}, we solve the differential equations in three stages:
\begin{enumerate}
  \item \emph{Stage 1: CY metric.} One $\ZZ_2$-invariant network learns $g_{\mathrm{CY}}(p) = g_{\mathrm{FS}}(t_{\mathrm{SUGRA}})(p) + \partial\bar{\partial}\phi_{\mathrm{sym}}(p)$ via a smooth potential $\phi_{\mathrm{sym}}$ by minimizing the Monge--Amp\`ere $L^1$ loss
  \begin{equation}
    \cL_{\mathrm{MA}}(\phi) = \left\langle \left| 1 - \frac{\det g_{\mathrm{pos}}(p)}{\kappa\,|\Omega(p)|^2} \right| \right\rangle_w\,,
  \end{equation}
  where $\det g_{\mathrm{pos}}(p) := \prod_{k=1}^3 \varepsilon\ln\!\big(1 + e^{\lambda_k(p)/\varepsilon}\big)$ ($\varepsilon = 10^{-7}$) projects the eigenvalues $\lambda_k(p)$ of $g_{\mathrm{CY}}(p)$ onto the positive cone and $\kappa = \langle \det g_{\mathrm{FS}}|_{TX} / |\Omega|^2 \rangle_w$ fixes the volume normalization, supplemented by positivity and volume penalties during training. On the validation set, $\sigma_{\mathrm{MA}}^{\mathrm{val}}$ in Table~\ref{tab:app_ml_hyperparams} is the weighted $L^1$ measure
  \begin{equation}
      \sigma_{\mathrm{MA}}^{\mathrm{val}} = \left\langle \left| 1 - \frac{\det g_{\mathrm{CY}}/|\Omega|^2}{\langle \det g_{\mathrm{CY}}/|\Omega|^2 \rangle_w} \right| \right\rangle_w\,.
  \end{equation}
  \item \emph{Stage 2: HYM bundle metrics.} With $g_{\mathrm{CY}}$ fixed, three parallel $\ZZ_2$-invariant networks learn zero-mean shifts $\hat{\beta}_a(p) = \beta_a(p) - \langle \beta_a \rangle_w$ and bundle metrics $H_a(p) = H_a^{\mathrm{FS}}(p)\,e^{\hat{\beta}_a(p)}$ on $(L_1, L_3, L_4)$ by minimizing the weighted $L^1$ HYM loss
  \begin{equation}
    \cL_{\mathrm{HYM}}(\beta_a) = \left\langle \left| g_{\mathrm{CY}}^{i\bar{\jmath}}\,\partial_i\partial_{\bar{\jmath}}\big(\ln H_a^{\mathrm{FS}} + \beta_a\big) \right| \right\rangle_w\,.
  \end{equation}
  The validation error $\|\mu_{\mathrm{HYM}}\|/\|\mu_{\mathrm{FS}}\|$ in Table~\ref{tab:app_ml_hyperparams} is the weighted $L^1$ ratio $\cL_{\mathrm{HYM}}(\beta_a) / \cL_{\mathrm{HYM}}(0)$. The remaining ten matter, Higgs, and singlet bundle metrics ($L_2$, $L_5$, $L_{12}$, $L_{H_{u,ab}}$, $L_{H_{d,ab}}$, $S_{41}$, $S_{51}$, and $S_{32}$) follow algebraically from~\eqref{eq:rank3_lattice}, enforcing pointwise bundle-metric neutrality across all $24$ cubic and $72$ quartic couplings.
  \item \emph{Stage 3: Harmonic $(0,1)$-forms.} With $(g_{\mathrm{CY}}, H_I)$ fixed, $28$ parallel networks ($18$ charged matter and Higgs modes plus $10$ neutrino-sector singlets) parameterize $\nu_I^{\mathrm{NN}}(p) = \nu_I^{\mathrm{ref}}(p) + \bar{\partial}_X \sigma_I^{\mathrm{NN}}(p)$. On a K\"ahler manifold, the co-differential is proportional to $H_I^{-1} g_{\mathrm{CY}}^{\bar{b}a}\partial_a(H_I \nu_{I,\bar{b}})$. Training minimizes the weighted $L^1$ co-closedness loss
  \begin{equation}
      \cL_{\mathrm{co\text{-}closed}} = \langle |g_{\mathrm{CY}}^{\bar{b}a}\partial_a(H_I \nu_{I,\bar{b}}^{\mathrm{NN}})| \rangle_w + 0.5\,\cE_{\mathrm{Dir}}(\sigma_I) + \big|\langle \sigma_I^{\mathrm{NN}} \rangle_w\big|^2\,,
  \end{equation}
  where the second term is the normalized Dirichlet energy
  \begin{equation}
    \cE_{\mathrm{Dir}}(\sigma_I) = \frac{\|\nu_I^{\mathrm{NN}}\|^2_{g_{\mathrm{CY}}, H_I}}{\|\nu_I^{\mathrm{ref}}\|^2_{g_{\mathrm{CY}}, H_I}}
  \end{equation}
  (requiring $\cE_{\mathrm{Dir}}^{\mathrm{val}}(\sigma_I) \le 1$ on validation) and the third term is a unit-weighted zero-mean penalty evaluated in the sampled affine-patch gauge where the largest-modulus coordinate of each projective factor is set to $1$. Note that all bundles have $h^0(X, U_I) = 0$ due to slope stability, so there are no non-zero $\bar{\partial}_X$-closed sections on $X$. This means that this zero-mean penalty simply regularizes redundant ambient frame decompositions $\sum_\alpha c_{I,\alpha} s_{I,\alpha} = 0$. It vanishes in expectation on $\ZZ_2$-odd modes by orbit symmetrization and stays below $0.5\%$ of the final loss across $\ZZ_2$-even modes, avoiding bias on the harmonic solution $\sigma_I^*$. The normalized co-closedness errors $\|\bar{\partial}^\dagger \nu^{\mathrm{NN}}\|/\|\bar{\partial}^\dagger \nu^{\mathrm{ref}}\|$ in Tables~\ref{tab:ext_spectrum}, \ref{tab:ext_singlets}, and~\ref{tab:app_ml_hyperparams} and Figures~\ref{fig:learning_curves_quarks}c and~\ref{fig:learning_curves_leptons}a are unweighted $L^1$ sample-mean ratios of $|g_{\mathrm{CY}}^{\bar{b}a}\partial_a(H_I \nu_{I,\bar{b}})|$; the corresponding weighted $L^1$ ratios lie in the similar range $0.02\text{--}0.16$.
\end{enumerate}

\subsection{Network architecture}
\label{app:subsec:ml_arch}

To maintain projective invariance across coordinate patches, all networks take the real degree-zero bihomogeneous coordinate combinations~\cite{Berglund:2022gvm,constantin2024computationquarkmassesstring,Lust:2026warped} of $\cA = (\PP^1)^5 \times (\PP^2)^2$ as inputs, giving input dimension $d_{\mathrm{in}} = 5(2^2) + 2(3^2) = 38$. For Stage~3, each smooth section $\sigma_I^{\mathrm{NN}} \in \Omega^{0,0}(\hat{X}, U_I)$ of parity $\eta_I \in \{\pm 1\}$ is expanded in the full global ambient monomial frame $\{s_{I,\alpha}(z, \bar{z})\}_{\alpha=1}^{M_I}$ of $U_I = \cO_X(q_I^1, \dots, q_I^7)$ as 
\begin{equation}
    \sigma_I^{\mathrm{NN}}(p) = \sum_{\alpha=1}^{M_I} c_{I,\alpha}^{\mathrm{sym}}(p)\,s_{I,\alpha}(z, \bar{z})\,,
\end{equation}
with $\ZZ_2$-equivariant coefficient functions $c_{I,\alpha}^{\mathrm{sym}}$. On CICY~2544 / $\ZZ_2$, the full basis sizes 
\begin{equation}
    M_I = \prod_{r=1}^7 \binom{|q_I^r| + n_r}{n_r}
\end{equation}
are $72$ for $(Q_3, U_3)$, $54$ for $(Q_{4,5}, U_{4,5})$, $864$ for $(S_{41}, S_{51})$, $972$ for $(H_{u,45}, H_{d,45})$, $1{,}296$ for $H_{u,34,35}$ and $H_{d,34,35}$, and $14{,}400$ ($7{,}200$ even and $7{,}200$ odd modes) for both $L_{12}$ and $S_{32}$.

\subsection{Training and convergence}
\label{app:subsec:ml_training}

\begin{table}[t]
\centering
\footnotesize
\resizebox{\textwidth}{!}{%
\begin{tabular}{@{}llll@{}}
\toprule
Component & Stage 1 ($g_{\mathrm{CY}}$) & Stage 2 ($H_{L_1, L_3, L_4}$) & Stage 3 ($\nu_I^{\mathrm{NN}}$, $28$ modes) \\
\midrule
Networks / seed & $1$ & $3$ (parallel) & $18$ matter/Higgs + $10$ singlets (parallel) \\
MLP architecture & $38 \to [128 \times 4] \to 1$ & $38 \to [128 \times 3] \to 1$ & $38 \to [128 \times 3] \to 2M_I$ \\
Hidden / output & GELU / linear & GELU / bias-free linear & GELU / bias-free linear \\
$\Gamma$-equivariance & $\phi_{\mathrm{sym}}$ ($\eta = +1$) & $\hat{\beta}_a$ ($\eta = +1$) & $c_{I,\alpha}^{\mathrm{sym}}$ ($\eta_I \in \{\pm 1\}$) \\
Batch / epochs / clip & $4{,}096$ / $300$ / none & $4{,}096$ / $300$ / $5.0$ & $4{,}096$ / $250$ / $5.0$ \\
Val error & $\sigma_{\mathrm{MA}}^{\mathrm{val}} = 0.064$ & $\|\mu_{\mathrm{HYM}}\|/\|\mu_{\mathrm{FS}}\| = 0.063\text{--}0.077$ & $\|\bar{\partial}^\dagger \nu^{\mathrm{NN}}\|/\|\bar{\partial}^\dagger \nu^{\mathrm{ref}}\| = 0.015\text{--}0.129$ \\
\midrule
Train / val / test & \multicolumn{3}{c}{$9 \times 10^5$ / $10^5$ / $10^6$ ($N_{\mathrm{eff}} \approx \valEssEval$)} \\
Optimizer \& schedule & \multicolumn{3}{c}{AdamW ($\mathrm{lr}_{\max} = 10^{-3}$, weight decay $10^{-4}$, $5\%$ warmup + cosine decay to $10^{-6}$)} \\
\bottomrule
\end{tabular}%
}
\caption{Neural network architectures, hyperparameters, and validation errors across all $32$ networks per seed at $(C_\star, t_{\mathrm{SUGRA}})$.}
\label{tab:app_ml_hyperparams}
\end{table}

\begin{figure}[!t]
  \centering
  \includegraphics[width=\textwidth]{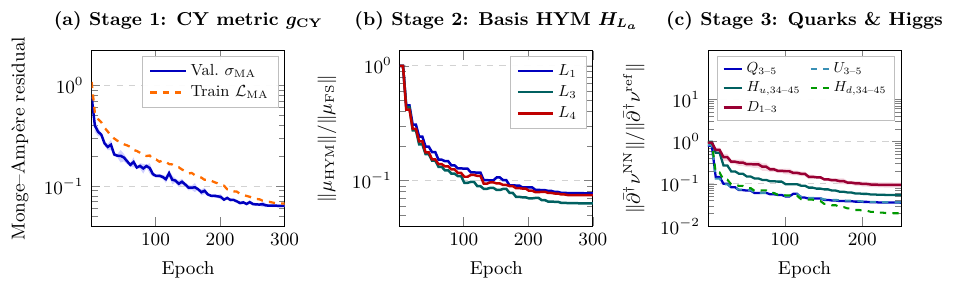}
  \caption{Training and validation convergence for the quark and Higgs sector: CY metric $g_{\mathrm{CY}}$ (a), basis HYM bundle metrics $H_{L_1, L_3, L_4}$ (b), and the $15$ quark and Higgs harmonic $(0,1)$-forms (c).}
  \label{fig:learning_curves_quarks}
\end{figure}

\begin{figure}[!t]
  \centering
  \includegraphics[width=\textwidth]{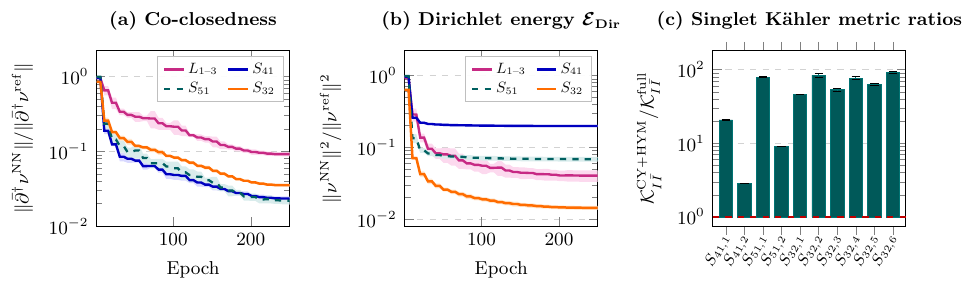}
  \caption{Training and validation convergence for the lepton and neutrino-singlet sector: co-closedness residuals for $L_{1..3}$ and the $10$ singlets $S_{41}, S_{51}, S_{32}$ (a), Dirichlet energy ratio $\cE_{\mathrm{Dir}}$ reduction during Stage~3 (b), and Stage~3 K\"ahler norm reduction ratios $\cK_{I\bar{I}}^{\mathrm{CY+HYM}} / \cK_{I\bar{I}}^{\mathrm{full}}$ across all $10$ singlet modes (c).}
  \label{fig:learning_curves_leptons}
\end{figure}

Table~\ref{tab:app_ml_hyperparams} and Figures~\ref{fig:learning_curves_quarks} and~\ref{fig:learning_curves_leptons} summarize the architectures, hyperparameters, and learning curves across all $32$ networks per seed at $(C_\star, t_{\mathrm{SUGRA}})$. All networks are implemented in JAX/Equinox and trained on NVIDIA B200 and H100 GPUs with AdamW, linear warmup, and cosine decay: Stage~1 first, then the three HYM networks in parallel, and finally the $28$ harmonic-form networks ($18$ charged/Higgs and $10$ singlet modes) in parallel. Across all sectors, the Monge--Amp\`ere, HYM, co-closedness, and Dirichlet energy curves converge smoothly to well-conditioned harmonic solutions.

\bibliographystyle{JHEP}
\bibliography{references}

\end{document}